\documentclass[12pt]{article}
\usepackage{afterpage}
\usepackage[normalem]{ulem}
\usepackage[a4paper]{geometry}
\usepackage{graphicx}	
\usepackage{verbatim} 
\usepackage{enumitem}
\usepackage{lmodern}
\usepackage[dvipsnames]{xcolor}
\usepackage{tikz}
\usetikzlibrary{decorations.pathmorphing}
\newcommand\ignore[1]{}			
\usepackage{amsmath}
\usepackage{amssymb}
\usepackage{amsthm}
\usepackage{array}
\usepackage{amsmath,amssymb}
\usepackage{bm}         
\usepackage{longtable}
\usepackage{booktabs}
\usepackage{array}
\definecolor{DarkGreen}{RGB}{1,100,62}
\usepackage[urlcolor=black,colorlinks=true,linkcolor = black,citecolor=DarkGreen]{hyperref}
\usepackage{mathtools}
\usepackage{float}
\usepackage{fullpage}
\usepackage{braket}
\usepackage{url}

\usepackage{tabularx}

\usepackage[section]{placeins}

\usepackage{cite}
\usepackage{subcaption}
\usepackage{upgreek}
\usepackage{outlines}
\usepackage{braket}
\usepackage{appendix}
\def\0{{(0)}}
\def\1{{(1)}}
\usepackage{xspace}

\usepackage{mathrsfs} 
\usepackage{dsfont}

\DeclareSymbolFontAlphabet{\mathbb}{AMSb}

\definecolor{caribbeangreen}{rgb}{0.0, 0.8, 0.6}

\begin{document}

\hypersetup{pageanchor=false}

\pagestyle{plain}

\makeatletter
\@addtoreset{equation}{section}
\makeatother
\renewcommand{\theequation}{\thesection.\arabic{equation}}
\pagestyle{empty}

	\begin{flushright}
        \text{}
        \end{flushright}

\begin{center}
\phantom{a}\\
\vspace{0.8cm}

\scalebox{0.90}[0.90]{{
\fontsize{20.74}{30}\selectfont\bfseries
\shortstack{D-brane actions at order $(\alpha')^2$ from M-theory}
}}
\end{center}

\vspace{0.4cm}
\begin{center}
\scalebox{0.95}[0.95]{{\fontsize{14.4}{30}Federico Compagnin$^{a}$, Manki Kim$^{b}$, Andreas Schachner$^{a,c}$, Simon Schreyer$^{d}$}}
\end{center}

\begin{center}
\vspace{0.25 cm}

\textsl{$^{a}$Department of Physics, Cornell University, Ithaca, NY 14853, USA}\\
\textsl{$^{b}$Stanford Institute for Theoretical Physics,
Stanford University, Stanford, CA 94305}\\
\textsl{$^{c}$Institute for Theoretical Physics, Heidelberg University, Philosophenweg 19, 69120~Heidelberg, Germany}\\
\textsl{$^{d}$ASC for Theoretical Physics, LMU Munich, 80333 Munich, Germany}\\

	 \vspace{1.1cm}
	\normalsize{\bf Abstract} \\[8mm]
\end{center}
\begin{center}
	\begin{minipage}[h]{15.0cm}
        
        We derive the bosonic effective action at order $(\alpha')^2$ for bulk Type IIB states scattering off a D3-brane from a one-loop computation in M-theory. Describing the D3-brane as an M5-brane wrapped on a two-torus, we obtain a universal Schwinger proper-time representation of the corresponding amplitudes.
        The sum over Kaluza--Klein modes determines the modular coefficient functions, including their perturbative and D-instanton contributions, while the fermionic zero modes determine the kinematic tensors in light-cone gauge. 
        We organise the resulting interactions by their $\mathrm{U}(1)_{\mathrm{R}}$ charge and derive the modular functions previously inferred from duality and supersymmetry. For the maximally $\mathrm{U}(1)_{\mathrm{R}}$-violating interactions $RG_3^2$, $(\nabla F_5)G_3^2$ and $G_3^4$, we further obtain their covariant on-shell expressions, including both CP-even and CP-odd contributions.

 	\end{minipage}
\end{center}
\vfill
\today
\newpage

\setcounter{page}{1}
\hypersetup{pageanchor=true}
\pagestyle{plain}
\renewcommand{\thefootnote}{\arabic{footnote}}
\setcounter{footnote}{0}
%
%
\setcounter{tocdepth}{2}

\tableofcontents

\newpage

\section{Introduction}

Higher-derivative corrections to effective actions provide one of the clearest windows into genuinely stringy physics. They control the first deviations from the supergravity limit, organise protected interactions under dualities, and often encode information that is inaccessible in a purely low-energy treatment. Determining such corrections is already a non-trivial task in the bulk theory, but it becomes significantly more difficult in the presence of D-branes. There, the reduced supersymmetry, together with the coupling of localised worldvolume fields to bulk background fields, greatly enlarges the space of possible interactions and makes a systematic derivation of higher-order $\alpha'$ terms considerably more challenging.

In string theory, the basic ingredients needed for determining $\alpha'$ corrections were established already in the early studies of D-brane scattering amplitudes. In particular, the disk amplitudes for massless closed-string scattering off D-branes and the extraction of the corresponding worldvolume couplings were worked out in a series of foundational papers \cite{Klebanov:1995ni,Gubser:1996wt,Garousi:1996ad,Hashimoto:1996kf, Hashimoto:1996bf,Garousi:1998fg}. These works clarified how the low-energy D-brane interactions are reproduced by the Born--Infeld and Chern--Simons couplings, and used string scattering as a direct route to the derivative expansion of D-brane effective actions. Later developments, such as the analysis of one-loop corrections to the D3-brane action in \cite{Shmakova:1999ai} and the study of $(\alpha')^4$ corrections to the supersymmetric Born--Infeld action in \cite{DeGiovanni:1999hr}, further illustrated how higher-derivative terms arise on the worldvolume. Disk amplitudes involving one RR and two NSNS states were studied in \cite{Becker:2010ij,BabaeiVelni:2016lpf}. More recently, closed-string disk amplitudes have been formulated in the pure spinor formalism \cite{Bischof:2020tnf}, and the scattering of three closed strings off a D$p$-brane was computed in this framework in \cite{Bischof:2023uor}.

Part of the motivation for the present work comes from a sequence of earlier developments, both in the bulk and on D-branes. On the bulk side, the four-graviton amplitude in Type II superstring theory was analysed in detail in \cite{Green:1997as,Russo:1997mk,Green:1997me,Green:1999by}, where its low-energy expansion was obtained from one-loop amplitudes in eleven-dimensional supergravity compactified on a torus. The same eleven-dimensional superparticle was later used to derive the maximally $\mathrm{U}(1)_{\mathrm{R}}$-violating (MUV) couplings of the bulk Type IIB theory \cite{Green:2019rhz,Liu:2022bfg}.
In particular, considerable progress has been made in determining the eight-derivative corrections to the bulk Type~II effective action involving the NSNS three-form \cite{Liu:2013dna,Liu:2019ses}, the complex three-form $G_3$ \cite{Liu:2022bfg} and the axio-dilaton \cite{Liu:2025uqu}.\footnote{For related computations of the eight-derivative corrections to the bulk Type~IIA action from eleven-dimensional supergravity at one loop, see \cite{Herderschee:2026ygp,Herderschee:2026completion}. The latter also determines the complete bosonic corrections in Type~IIB at tree level from string scattering amplitudes.} These results highlight both the power of the M-theory description and the additional information required to determine the non-linear completion of the effective action.

On the D-brane side, Bachas, Bain and Green \cite{Bachas:1999um} extended this perspective to D-branes and derived the curvature-squared terms in D-brane effective actions at order $(\alpha')^2$. In the special case of the D3-brane with trivial normal bundle, they further argued that $\mathrm{SL}(2,\mathbb Z)$ invariance requires a non-perturbative completion of the $R^2$ couplings, and showed that the parity-even part of this action is obtained from a one-loop computation on the M5-brane wrapped on a two-torus. 

The analysis was then broadened in \cite{Green:2000ke}, where Green and Gutperle considered D-instanton-induced corrections to higher-derivative interactions on the D3-brane, including terms of schematic form $(\partial F)^4$ and $(\partial^2\varphi)^4$ (for the BI field strength $F$ and D3-brane normal coordinates $\varphi$), together with related couplings involving bulk fields. A central idea of \cite{Green:2000ke} concerned the dependence on the Type IIB axio-dilaton which should be organised by modular functions.
The authors of \cite{Green:2000ke} proposed the quantity
\begin{equation}\label{eq:defh0}
    h(\tau,\bar\tau)=\log\left|\tau_2 \eta(\tau)^4\right|\, ,
\end{equation}
and related forms obtained from it by modular-covariant differentiation, that is,
\begin{equation}\label{eq:h12}
    h_1(\tau,\bar\tau) = D_0h(\tau,\bar\tau)\, ,\quad h_2(\tau,\bar\tau) = D_1h_1(\tau,\bar\tau)= D_1D_0h(\tau,\bar\tau)\, ,
\end{equation}
with covariant derivatives
\begin{equation}
    D_w \coloneqq \mathrm{i}\left(\tau_2 \partial_\tau - \mathrm{i}\frac{w}{2}\right).
\end{equation}
Subsequent work sharpened this picture from several complementary directions. Using perturbative disk and annulus amplitudes together with supersymmetry and duality, Basu \cite{Basu:2008gt} argued that certain D3-brane interactions of the form $D^{2k}R^2$ should be protected for sufficiently small $k$ and proposed modular coefficient functions for these couplings. A major conceptual advance was then achieved in \cite{Lin:2015ixa}, where brane-bulk superamplitudes were used to derive non-renormalisation theorems for theories with sixteen supersymmetries. In particular, this framework determines the $\tau$-dependence of several D3-brane couplings exactly, and shows that the $R^2$ coefficient is fixed by supersymmetry, modularity and its asymptotic expansion, thereby shedding new light on the Green-Gutperle  conjecture \cite{Green:2000ke}.

Most recently, the D-instanton analysis of D3-brane interactions has been revisited from the viewpoint of open-closed string field theory~\cite{Sen:2020cef,Sen:2021tpp,Sen:2021jbr} in \cite{Scheinpflug:2026vaw}. That work studies the unprotected $(\partial F)^{4}$ interaction and finds that, while the leading one-instanton contribution agrees with the earlier Green--Gutperle proposal, the multi-instanton sector does not. Hence, modular completion by itself is not sufficient for generic unprotected couplings, while the protected sector at order $(\alpha')^2$ is tightly constrained by supersymmetry \cite{Bachas:1999um,Basu:2008gt,Lin:2015ixa}.

In this paper, we derive the protected couplings of bulk Type~IIB fields to a D3-brane at order $(\alpha')^2$ from a one-loop computation in M-theory, following \cite{Bachas:1999um}. We consider an M5-brane wrapped on a two-torus~\cite{Berman:1998va}. The Kaluza--Klein modes of its worldvolume multiplet propagate in the loop, while the bulk supergravity fields enter as external backgrounds through the vertex operators of the eleven-dimensional superparticle. In the limit of vanishing torus volume, the wrapped M5-brane becomes a D3-brane and the complex structure of the torus is identified with the Type~IIB axio-dilaton $\tau$. The sum over quantised torus momenta thus determines the dependence of the couplings on $\tau$. Their tensor contractions, on the other hand, are initially obtained only for the external polarisations retained by the light-cone vertex operators.

The result is naturally organised by the total $\mathrm{U}(1)_{\mathrm{R}}$ charge of the external Type~IIB fields. For example, the curvature $R$ carries no charge, whereas the complex three-form $G_3$ carries one unit of charge. The interactions $R^2$, $RG_3^2$ and $G_3^4$ therefore have charge zero, two and four, respectively. For $R^2$ we recover the modular coefficient of \cite{Bachas:1999um}. For $RG_3^2$ and $G_3^4$ the same lattice sum gives its weight-one and weight-two descendants. 
In this way we derive the functions $h$, $h_1$ and $h_2$ proposed in \cite{Green:2000ke} (cf.~\eqref{eq:defh0} and \eqref{eq:h12}) directly in M-theory. 
At three and four fields there are also neutral contributions for which the torus momenta occur in conjugate pairs. After subtraction of the local ultraviolet term, their coefficients are independent of $\tau$ and have the string-coupling dependence of an annulus contribution.

It remains to determine which tensor contractions these light-cone amplitudes fix for general D3-brane kinematics. The eight fermionic zero modes of the wrapped M5-brane imply that the charge of a protected $P$-field interaction obeys $|Q_{\mathrm{D}3}|\leq 2(P-2)$. We call interactions saturating this bound maximally $\mathrm{U}(1)_{\mathrm{R}}$-violating (MUV). The three examples above $R^2$, $RG_3^2$ and $G_3^4$ saturate it at two, three and four fields, respectively. For these MUV couplings as well as $(\nabla F_5)G_3^2$ we construct covariant expressions by imposing the spinor projection of the oriented D3-brane on the vertices before contracting them. This incorporates contractions with the brane volume form that cannot be recovered merely by extending the range of the light-cone indices, and distinguishes the CP-even and CP-odd contributions. For the remaining interactions, different covariant contractions can agree on the restricted polarisations, and the non-linear field equations relate terms at different orders in the fields. In the companion paper \cite{Compagnin:2026V1}, we therefore supplement the M-theory results with T-duality and disk amplitudes to determine the couplings in a common choice of fields.

The paper is organised as follows. In \S\ref{sec:introsch}, we review the eleven-dimensional superparticle, its coupling to background supergravity fields, and the normalisation of the corresponding vertex operators. In \S\ref{sec:redT2}, we reduce these vertex operators on the auxiliary two-torus and relate them to the Type IIB fields. In \S\ref{sec:introM5}, we place the superparticle in the M5-brane background relevant for the D3-brane. In \S\ref{sec:M5amp}, we derive the low-energy master formula for protected worldvolume amplitudes, and their general modular and kinematic structure. In particular, we illustrate the formalism with the examples of the neutral $R^2$ coupling and the charged $G_3^4$ interaction in \S\ref{sec:examples}. In \S\ref{sec:D3couplings}, we collect the protected light-cone couplings through four bulk fields, organised by $\mathrm{U}(1)_{\mathrm{R}}$ charge. Finally, in \S\ref{sec:covariant_MUV}, we give the covariant on-shell contractions for $RG_3^2$, $(\nabla F_5)G_3^2$ and $G_3^4$, and distinguish their contributions to the DBI and Wess--Zumino actions. The appendices collect technical details: Our conventions and the gamma-matrix identities used in the fermionic zero-mode integrals in App.~\ref{app:conventions}, the normalisation of the vertex operators in App.~\ref{app:VO} and of the superparticle amplitudes relative to the string amplitudes in App.~\ref{app:normstramp}, the double Poisson resummation of the Schwinger integrals in App.~\ref{app:poissonresum} and the light-cone tensor decompositions in App.~\ref{app:decompLC}.

\section{Schwinger proper time}\label{sec:introsch}

We briefly review the Schwinger proper-time representation \cite{Schwinger:1951nm} and its worldline reformulation.\footnote{For reviews see, for example, \cite{Bern:1992ad,Strassler:1992zr,Schubert:2001he}. The original string-inspired organisation of one-loop amplitudes is due to Z.~Bern and D.~A.~Kosower \cite{Bern:1990cu,Bern:1990ux,Bern:1991aq}.} Our main purpose is to set up notation and isolate those features that will later generalise to the one-loop effective action of extended objects in supergravity.

\subsection{Review of Schwinger proper time}

The proper-time method provides a convenient representation of higher-loop effective actions. For simplicity, let us consider a complex scalar field $\phi$ in a background gauge field $A_\mu$, with Euclidean action
\begin{equation}
    \mathcal{L} =  \phi^\dagger (-D^2 + m^2)\phi, \qquad D_\mu \coloneqq  \partial_\mu + g A_\mu\, .
\end{equation}
Integrating out the scalar field yields
\begin{equation}
     Z[A] = \int \mathcal{D}\phi \,\mathcal{D}\phi^\dagger \,
    \mathrm{e}^{-S_E[\phi,A]}
    = \frac{1}{\det(-D^2+m^2)} \, ,
\end{equation}
so that the one-loop effective action is
\begin{equation}\label{eq:scalar-det}
    \Gamma[A] \equiv  \log Z[A] = -\mathrm{Tr}\log(-D^2+m^2) \, .
\end{equation}
The proper-time identity
\begin{equation}
    \int_0^\infty \dfrac{\mathrm{d}T}{T} \mathrm{e}^{-\lambda T} = -\log(\lambda) + \text{const.}\, ,
\end{equation}
allows us to rewrite \eqref{eq:scalar-det} as
\begin{equation}
    \Gamma[A]=  \int_0^\infty \frac{\mathrm{d}T}{T}\,
    \mathrm{Tr}\bigl [\, \mathrm{e}^{-T(-D^2+m^2)}\bigl ] \, ,
    \label{eq:proper-time-trace}
\end{equation}
where we dropped the additive constant since it is field-independent. 
Equation \eqref{eq:proper-time-trace} is the Schwinger proper-time representation.
The parameter $T$ has dimension of length squared and plays the role of the intrinsic length of the loop in the worldline picture.

It is often useful to reinterpret the trace in \eqref{eq:proper-time-trace} as the Euclidean quantum mechanics of a relativistic point particle moving in the background $A_\mu$. 
The corresponding worldline action can be written in phase-space form as
\begin{equation}
    S_E[x,p,e;A]
    = \int_0^T \mathrm{d}\tau \left[-\mathrm{i}
     p_\mu \dot x^\mu
    + \frac{e}{2}\big((p-\mathrm{i}gA)^2+m^2\big)
    \right] \, ,
\end{equation}
where $e(\tau)$ is the einbein. Eliminating the momentum $p_\mu$ gives the configuration-space form
\begin{equation}
    S_E[x,e;A]
    = \int_0^T \mathrm{d}\tau \left[
    \frac{\dot x^2}{2e}
    + \frac{e}{2}m^2
    +  g \dot x^\mu A_\mu(x)
    \right] \, .
    \label{eq:worldline-action}
\end{equation}
Gauge-fixing the einbein to a constant, $e(\tau)=2$ on $\tau \in [0,T]$, one obtains the standard proper-time path integral
\begin{equation}
    \Gamma[A]
    =  \int_0^\infty \frac{\mathrm{d}T}{T}\, \mathrm{e}^{-m^2T}
    \int_{x(0)=x(T)} \mathcal{D}x \,
    \exp\!\left[
      - S[x]
      - g \oint \mathrm{d}x^\mu A_\mu(x)
    \right] \; , 
    \label{eq:worldline-gamma}
\end{equation}
in terms of 
\begin{equation}
    S[x] =\frac{1}{4} \int_0^T \mathrm{d}\tau \,
      \dot x^2\, .
\end{equation}
The periodic boundary condition $x(0)=x(T)$ implements the trace over one-particle states, i.e., the closed worldline describing a one-loop diagram. For a non-abelian background, the coupling to $A_\mu=A_\mu^a T^a$ must be path-ordered, or rather time-ordered along the loop. Then \eqref{eq:worldline-gamma} becomes
\begin{equation}\label{eq:wilson-loop}
    \begin{split}
        \Gamma[A] &=  \int_0^\infty \frac{\mathrm{d}T}{T}\, \mathrm{e}^{-m^2T}
        \int_{x(0)=x(T)} \mathcal{D}x \,
        \mathrm{e}^{- S[x]} \, \mathrm{Tr}_{\mathcal R}\,\biggl\{ \mathcal{T} \exp\left[ -g \oint \mathrm{d}x^\mu A_\mu(x) \right]\biggl\}\\[1.em]     
        &=\int_0^\infty \frac{\mathrm{d}T}{T}\, \mathrm{e}^{-m^2T}
        \biggl \langle\mathrm{Tr}_{\mathcal R}\,\biggl\{ \mathcal{T} \exp\left[ -g \oint \mathrm{d}x^\mu A_\mu(x) \right]\biggl\} \biggl \rangle\, , 
    \end{split}
\end{equation}
where $\mathrm{Tr}_{\mathcal R}$ denotes the trace in the representation $\mathcal R$ of the scalar field. Thus the background-field dependence is encoded in a Wilson loop insertion.

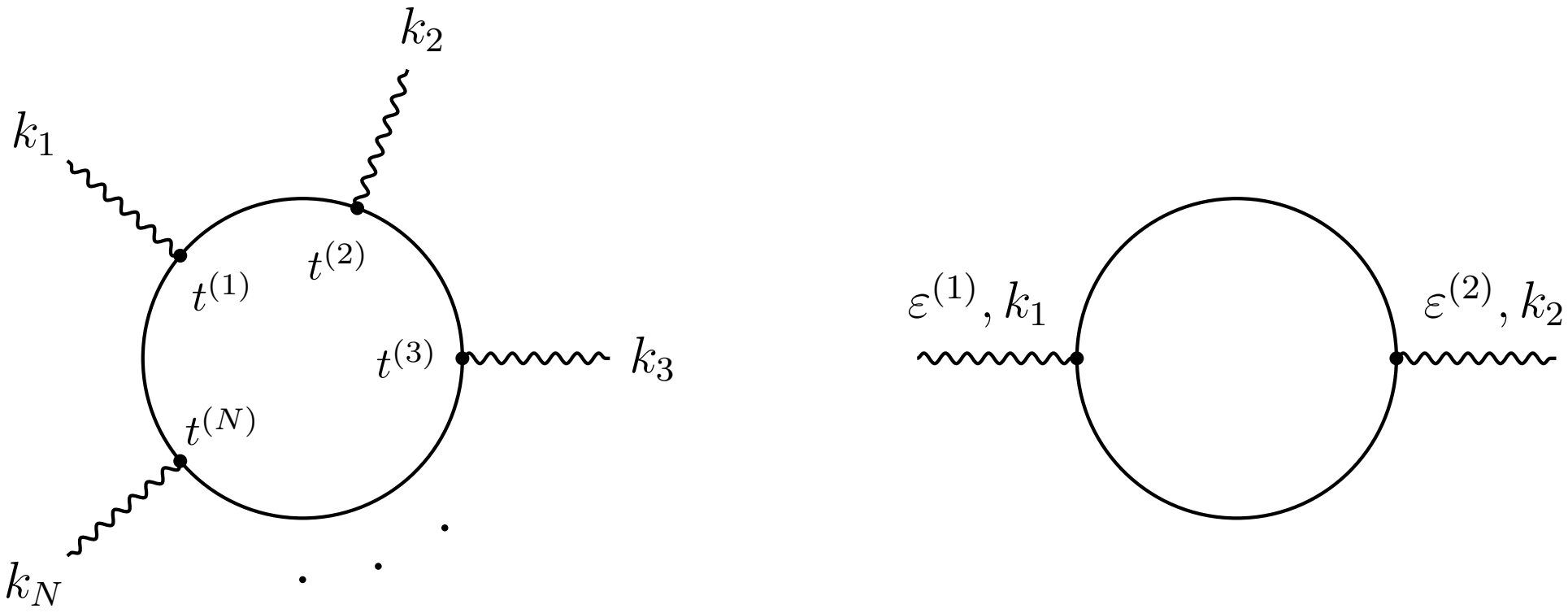
\begin{figure}[t]
\centering
\begin{tikzpicture}[thick, photon/.style={decorate, decoration={snake, amplitude=1.2pt, segment length=5pt}}]
  \draw (0,0) circle (1.3);
  \foreach \ang/\lab/\tlab in {140/k_1/t^{(1)}, 70/k_2/t^{(2)}, 0/k_3/t^{(3)}, -140/k_N/t^{(N)}}{
    \draw[photon] (\ang:1.3) -- (\ang:2.5);
    \fill (\ang:1.3) circle (1.6pt);
    \node at (\ang:2.85) {$\lab$};
    \node at (\ang:0.85) {\footnotesize $\tlab$};
  }
  \foreach \ang in {-50,-70,-90}{ \fill (\ang:1.8) circle (0.8pt); }
  \node at (0,-0.35) {};
  \begin{scope}[xshift=7.6cm]
    \draw (0,0) circle (1.3);
    \draw[photon] (-2.6,0) -- (-1.3,0);
    \draw[photon] (1.3,0) -- (2.6,0);
    \fill (-1.3,0) circle (1.6pt);
    \fill (1.3,0) circle (1.6pt);
    \node[above] at (-2.1,0.1) {$\varepsilon^{(1)},k_1$};
    \node[above] at (2.1,0.1) {$\varepsilon^{(2)},k_2$};
    \node at (0,0) {};
  \end{scope}
\end{tikzpicture}
\caption{\emph{Left:} The $N$-point contribution $\Gamma_N$ to the one-loop effective action in the worldline representation. The particle propagates along a closed trajectory of proper length $T$, and the background field is inserted through vertex operators at proper times $t^{(r)}$. \emph{Right:} The two-point contribution $\Gamma_2$, i.e. the vacuum polarisation.}\label{fig:worldline}
\end{figure}

Expanding the Wilson loop generates the standard one-loop $N$-point amplitudes with a scalar running in the loop, shown on the left of Fig.~\ref{fig:worldline}. 
For plane-wave insertions of a background field $A_\mu$ with polarisation $\varepsilon^{i}_\mu$ and momentum $k_i$,
\begin{equation}
    A_\mu = \sum_{i=1}^{N} T^{a} \varepsilon^{i}_{a,\mu} \mathrm{e}^{\mathrm{i}k_i\cdot x}\,,
\end{equation}
in terms of generators $T^{a_i}$ of the non-abelian algebra,
the integrated vertex operator is
\begin{equation}
    V_A^{(r)}
    = T^a\int_0^T \mathrm{d} t^{(r)}\,
    \varepsilon_a^{(r)}\!\cdot \dot x(t^{(r)})\,
    \mathrm{e}^{\mathrm{i} k_r\cdot x(t^{(r)})}\, .
\end{equation}
Picking a fixed cyclic ordering along the loop, one finds
\begin{equation}\label{eq:ordered-N-point}
    \begin{split}
        \Gamma_N[A] &={(-g)^N}\int_0^\infty \frac{\mathrm{d}T}{T}\, \mathrm{e}^{-m^2T}
        \biggl \langle \mathrm{Tr}_{\mathcal R}\,\biggl\{\mathcal{T} \prod_{r=1}^N\, V_{A}^{(r)} \biggl\} \biggl \rangle\\[1em]
        &= 
     {(-g)^N}\mathrm{Tr}_{\mathcal R}(T^{a_1}...T^{a_N})\int_0^\infty  \dfrac{\mathrm{d}T}{T}\mathrm{e}^{-m^2T} \bigg\langle \prod_{r=1}^N \int_0^{t^{(r+1)}}\mathrm{d}t^{(r)} \varepsilon_{a_r}^{(r)}\cdot \dot{x}\;\mathrm{e}^{ik_r\cdot x(t^{(r)})}\bigg\rangle \, ,
    \end{split}
\end{equation}
where we suppress the sum over inequivalent cyclic orderings. This is the starting point of the Bern--Kosower/worldline organisation of one-loop amplitudes \cite{Bern:1990cu,Bern:1990ux,Bern:1991aq}.

As a simple check, one can e.g. show that $\Gamma_0$ reduces to the vacuum energy of a free complex scalar. For $m=0$ this has the familiar UV divergence from the region $T\to 0$, which is the expected short-distance divergence of the one-loop determinant. 
For $N=1$, the term linear in the background field vanishes due to gauge invariance, $\Gamma_1=0$,
whereas $\Gamma_2$ is the first non-trivial contribution and gives the quadratic correction to the effective action,
\begin{equation}
    \Gamma_2[A] = \frac{g^2}{2} T(\mathcal R)\delta^{a_1a_2}\,
    \varepsilon^{(1)}_\mu \varepsilon^{(2)}_\nu \,
    \Pi^{\mu\nu}(k_1)\,
    (2\pi)^d \delta^{(d)}(k_1+k_2)\, ,
\end{equation}
with $T(\mathcal R)$ the Dynkin index and $\Pi^{\mu\nu}(k)$ the one-loop vacuum-polarisation tensor induced by the particle running in the loop satisfying the Ward identity $k_\mu \Pi^{\mu\nu}(k)=0$.

A few comments are in order.
First, the proper-time integral is generically divergent at small $T$ corresponding to ultraviolet divergences of the underlying field theory. These divergences are treated with standard regularisation and renormalisation schemes, such as a proper-time cutoff, dimensional regularisation, or zeta-function regularisation. The choice of scheme affects local counterterms but not the general structure of the formalism.
Second, the proper-time representation makes transparent which ingredients will generalise later: A one-loop effective action is represented as an integral over closed trajectories of the objects running in the loop, with background fields entering through appropriate worldline couplings, as illustrated in Fig.~\ref{fig:worldline}.
For point particles this yields Wilson-loop insertions as above.\footnote{For extended objects, the analogous construction leads to higher-dimensional generalisations of these couplings, see e.g. \cite{Dasgupta:2000df,Plefka:2000gv,Berkovits:2002uc,Anguelova:2004pg}.}

\subsection{Schwinger time formalism for the 11D superparticle}\label{sec:sp11D}

The discussion above was phrased in terms of an ordinary point particle running in a one-loop diagram. For our purposes, however, we are ultimately interested in one-loop effects in M-theory compactifications, where the states propagating in the loop belong to the eleven-dimensional supergravity multiplet and, more generally, may include wrapped extended objects. The proper-time formalism is well suited to this problem because it organises the one-loop effective action as a first-quantised path integral over the worldline of the propagating object, with insertions of appropriate vertex operators for the external background fields. In this sense, the worldline description reviewed above provides the natural starting point for the eleven-dimensional setting.

At the level of the point-particle sector, the relevant first-quantised object is the eleven-dimensional superparticle. In eleven dimensions, its physical Hilbert space describes the $256$ on-shell states of the supergraviton multiplet. Upon compactification, one also obtains towers of Kaluza--Klein excitations, but the underlying worldline description is the same. Guided by the point-particle discussion above, we therefore write the contribution with $P$ insertions of a background operator $\mathcal{O}$ as\footnote{The factor of $(-1)^P$ arises from the fact that the vertex operators presented below are perturbations of the light-cone Hamiltonian, and the expansion of $e^{-T(H_0+\delta H)}$ gives one factor of $(-1)$ per insertion, as $(-g)^N$ in \eqref{eq:ordered-N-point}.}
\begin{equation}\label{eq:effact}
    \Gamma_P[\mathcal{O}] = \int_0^\infty \frac{\mathrm{d}T}{T}
    \int \mathcal{D}X\,\mathcal{D}\Theta\, (-1)^P\mathrm{e}^{-S[X,\Theta]}
    \biggl( \,\prod_{r=1}^P \int_0^T \mathrm{d}t^{(r)}\, V_{\Phi^{(r)}}(t^{(r)})
    \biggr)\, .
\end{equation}
This formula should be viewed as the direct analogue of the worldline expression in \eqref{eq:ordered-N-point}, now with the point particle replaced by the eleven-dimensional superparticle.
As in the worldline representation of ordinary field theory, all the dynamical information is encoded in the choice of worldline action $S[X,\Theta]$ and of the vertex operators $V_{\Phi^{(r)}}$.
The latter are associated with background fields $\Phi^{(r)}$ belonging to the eleven-dimensional supergravity multiplet, $\Phi^{(r)} \in \{h_{IJ},\, C_3,\, \psi_I\}$, namely the metric fluctuation $h_{IJ}$, the three-form potential $C_3$, and the gravitino $\psi_I$.
In this notation, the composite operator $\mathcal{O}$ is simply the ordered product of the external background insertions $\Phi^{(r)}$ from the vertex operators,
\begin{equation}
    \mathcal{O} = \prod_{r=1}^P \Phi^{(r)} \, .
\end{equation}
Accordingly, $\Gamma_P[\mathcal{O}]$ computes the contribution to the effective action generated by a one-loop superparticle diagram with $P$ insertions of the corresponding background fields, up to the symmetry factor $1/\prod_i m_i!$, when the field $\Phi_i$ occurs $m_i$ times in $\mathcal{O}$.

Our starting point is the Brink-Schwarz superparticle in eleven dimensions \cite{Brink:1981nb,Brink:1981rt}. Its covariant action is
\begin{equation}\label{eq:actsp}
    S[X,\Theta,e]  = \frac{1}{2}\int \mathrm{d}\tau\, e^{-1}\,\Pi^M \Pi_M \, ,
\end{equation}
with
\begin{equation}
    \Pi^M = \dot X^M - \mathrm{i} \bar\Theta \Gamma^M \dot\Theta \, .
\end{equation}
Here $X^M$, with $M=0,\dots,10$, are the bosonic embedding coordinates, while $\Theta$ is a $32$-component Majorana spinor of $\mathrm{SO}(1,10)$. The action is invariant under global super-Poincar\'e transformations, worldline reparametrisations and local $\kappa$-symmetry. These gauge symmetries remove the unphysical fermionic degrees of freedom and ensure that the quantised theory reproduces the on-shell supergravity multiplet, see e.g. \cite{Green:2012oqa}.

For practical computations, one usually works in light-cone gauge.\footnote{For covariant approaches to quantising superparticles, see for example \cite{Berkovits:2001rb}.} Introducing the light-cone coordinates
\begin{equation}
    X^\pm = \frac{1}{\sqrt{2}}(X^0 \pm X^1) \, ,
\end{equation}
and denoting the transverse coordinates by $X^I$, $I=2,\dots,10$, one fixes reparametrisation invariance and $\kappa$-symmetry by imposing
\begin{equation}
    X^+ = x^+ + p^+ \tau \, , \qquad \Gamma^+ \Theta = 0 \, .
\end{equation}
The second condition halves the fermionic degrees of freedom, leaving $16$ real physical fermions where
\begin{equation}
    \Gamma^\pm = \frac{1}{\sqrt{2}}\bigl(\Gamma^0 \pm \Gamma^1\bigr)\, .
\end{equation}

After gauge fixing, the manifest Lorentz symmetry is reduced to the transverse $\mathrm{SO}(9)$ acting on the coordinates $X^I$. In this gauge the action becomes free,
\begin{equation}\label{eq:spaction}
    S[X,\Theta] = \int_0^T \mathrm{d}\tau \, \biggl[ \frac{1}{2} \dot X^I \dot X_I - \mathrm{i} \Theta^A \dot\Theta_A \biggr] \, ,
\end{equation}
where $A=1,\dots,16$ labels the physical fermions. The corresponding conjugate momenta are
\begin{equation}
    p_I = \dot X_I \, , \qquad \pi_{\Theta\,A} = - \mathrm{i} \Theta_A \, ,
\end{equation}
so the bosonic Hamiltonian is simply
\begin{equation}
    H = \frac{1}{2} p_I p^I \, .
\end{equation}
Thus, at the level of the worldline kinetic term, the superparticle is governed by the same proper-time Hamiltonian as the ordinary relativistic particle, while the fermionic zero modes encode the supersymmetric multiplet circulating in the loop.

A comment is in order concerning the appearance of only the transverse coordinates in light-cone gauge. Since
\begin{equation}
    \dot X_M \dot X^M
    = \dot X_I \dot X^I - 2 \dot X^+ \dot X^- \, ,
\end{equation}
and $\dot X^+=p^+$ is fixed, the longitudinal contribution is a total derivative and does not affect the gauge-fixed worldline action. Nevertheless, when the superparticle is used to describe states in a compactified background, one often wishes to keep track of the full eleven-dimensional momentum carried by the state, for instance in order to organise Kaluza--Klein sums in a manifestly covariant way. In practice, this means that after performing the light-cone gauge fixing one reinstates the dependence on the complete momentum vector in the final proper-time representation, with the understanding that the gauge-fixed dynamics itself is still governed by the transverse action above. This is the sense in which one may effectively replace $(\dot X^I)^2$ by $(\dot X^M)^2$ in the Gaussian part of the amplitude when reconstructing the full momentum dependence.

To use \eqref{eq:effact}, we next specify the couplings of the superparticle to the external eleven-dimensional supergravity fields. As in the point-particle discussion above, these couplings are encoded in vertex operators inserted along the worldline. In the present case, the relevant vertex operators describe the emission of on-shell states of the eleven-dimensional supergravity multiplet, and their structure is constrained by the residual transverse symmetry in light-cone gauge. In particular, the fermionic degrees of freedom enter through the worldline realisation of the transverse rotation generators \cite{Green:1999by}
\begin{equation}\label{eq:R}
    \mathcal{R}^{IJ}= \frac{1}{4}\,\Theta^A \bigl(\Gamma^{IJ}\bigr)_{AB}\Theta^B\, ,
    \qquad
    \mathcal{R}^{IJK} = \frac{1}{12}\,\Theta^A \bigl(\Gamma^{IJK}\bigr)_{AB}\Theta^B\, ,
\end{equation}
with $I,J,K=2,\dots,10$ and where
\begin{equation}\label{eq:defR23g}
\Gamma^{IJ}\equiv \Gamma^{[I}\Gamma^{J]}
    =\frac12[\Gamma^I,\Gamma^J]\; ,
    \qquad
    \Gamma^{IJK}\equiv \Gamma^{[I}\Gamma^J\Gamma^{K]}
    =\frac12\{\Gamma^{IJ},\Gamma^K\}\, ,
\end{equation}
in terms of $\mathrm{SO}(9)$ $\Gamma$-matrices defined in App.~\ref{app:conventions}.
These bilinears encode the spin dependence of the superparticle and will appear repeatedly in the couplings below. The vertex operator for the emission of a generic on-shell field $\mathcal{O}$ with momentum $k_M$ takes the form
\begin{equation}
    V_{\mathcal{O}}= U_{\mathcal{O}} \, \mathrm{e}^{-\mathrm{i}k_M X^M}
    = U_{\mathcal{O}} \, \mathrm{e}^{-\mathrm{i}k_I X^I}\,\mathrm{e}^{\mathrm{i}k^- p^+ \tau}\, ,
\end{equation}
where $U_\mathcal{O}$ is a field-dependent prefactor and the exponential factor represents the plane-wave dependence along the worldline. In the second equality we have used the light-cone gauge choice $X^+=x^++p^+\tau$ and $k^+=0$, suppressing the constant phase $\mathrm e^{\mathrm i k^-x^+}$.

For the fields of eleven-dimensional supergravity, the prefactors $U_\mathcal{O}$ are known explicitly \cite{Green:1999by}. Particular care is required in fixing the correct normalisation of each individual vertex operator, since these overall factors play an essential role in matching the string amplitude to the corresponding terms in the effective action. For completeness, and to keep the main discussion uncluttered, we present a systematic derivation of these normalisations in App.~\ref{app:VO}.
For the graviton one finds
\begin{equation}\label{eq:UR11D}
    \begin{split}
        U_R & = h_{IK}\big(\dot X^I \dot X^K -2 \dot X^I \mathcal{R}^{KL}k_L + 2 \mathcal{R}^{IJ}\mathcal{R}^{KL}k_Jk_L\big)\, ,\\
        U_{R^-} & = - h^-_Ip^+\big(\dot X^I - \mathcal{R}^{IJ}k_J\big)\, ,\\
        U_{R^{--}} & = h^{--}p^+p^+\, .
    \end{split}
\end{equation}
Here $U_R$ corresponds to the graviton polarised entirely in the transverse directions, while $U_{R^-}$ and $U_{R^{--}}$ describe polarisations with one or two light-cone legs, respectively.
The gravitino vertex operator reads \cite{Green:1999by}
\begin{align}\label{eq:UPsi11D}
    U_\psi  = & \;(\psi_I)_A \sqrt{p^+}\Theta^A\big(\dot X^I - 2 \mathcal{R}^{IJ}k_J\big) + \dfrac{1}{\sqrt{p^+}}(\tilde{\psi}_I)^A\bigg[\big(\Gamma_K\big)_{A B} \dot X^K \Theta^B\big(\dot X^I - 2\mathcal{R}^{IJ}k_J\big)\nonumber\\
        &  + \dfrac{8}{9}\big(\Gamma^K\big)_{A B} \Theta^B \mathcal{R}^{IJ}\mathcal{R}^{KL}k_Jk_L\bigg]\, ,\\
        U_{\psi^-} = & \; -(\psi^-)_A \, p^+\Theta^A - (\tilde \psi^-)^A \,p^+\big(\Gamma_I\big)_{A B}\dot X^I \Theta^B\, .\nonumber
\end{align}
Finally, for the three-form potential one obtains \cite{Green:1999by}
\begin{equation}
    \begin{split}\label{eq:UC311D}
        U_{C_3} & = F_{JKLM}\bigg(\dot X^J - \dfrac{2}{3}\mathcal{R}^{JI}k_I\bigg)\mathcal{R}^{KLM}\; ,\qquad U_{C_3^-}  = - F_{IJK}^{\;\;\;\;\;\;\,-} p^+ \mathcal{R}^{IJK}\, .
    \end{split}
\end{equation}
These operators are the eleven-dimensional counterparts of the plane-wave vertex insertions introduced in the previous subsection. Their role is to encode the coupling of the supergravity multiplet propagating in the loop to the external background fields. Upon inserting them into \eqref{eq:effact}, one obtains the proper-time representation of the corresponding one-loop amplitudes in a fixed eleven-dimensional background.

\subsection{Dimensional reduction on \texorpdfstring{$T^2$}{T^2}}\label{sec:redT2}

To relate the eleven-dimensional proper-time expressions of the previous subsection to Type II effective couplings, we compactify M-theory on a two-torus. This reduction is conceptually important for two reasons. First, it organises the one-loop amplitude into a sum over the Kaluza--Klein charges of the supergraviton multiplet on $T^2$. Second, the geometry of the torus introduces the complex structure modulus $\tau$, so that the resulting coefficient functions are automatically constrained by the action of the modular group. In the Type IIB frame, $\tau$ is identified with the axio-dilaton, and the large diffeomorphisms of the M-theory torus become the $\mathrm{SL}(2,\mathbb Z)$ duality symmetry of the lower-dimensional theory. The reduced Schwinger integrals therefore provide the natural bridge between the eleven-dimensional worldline formalism and the modular coefficient functions that multiply protected couplings in the Type II effective action.

More precisely, one-loop amplitudes of eleven-dimensional supergravity compactified on $T^2$ are known to reproduce the perturbative and non-perturbative structure of Type II interactions after expressing the lattice sum in a modularly covariant form \cite{Green:1997as,Liu:2022bfg}. In the Type IIA interpretation, the states running in the loop are viewed as D-particles, whereas in the Type IIB interpretation the same sum reorganises into perturbative terms together with D-instanton contributions \cite{Green:1997di,Green:1997tn}. In this sense, the torus reduction provides the bridge between the universal eleven-dimensional worldline formalism and the duality-covariant couplings of the Type II theories \cite{Green:1997tv,Green:1997as,Green:1997me}.

The torus reduction of the one-loop amplitude is best derived directly from the operator form of the proper-time representation. Before compactification, the $P$-point contribution takes the form \eqref{eq:effact} which can also be interpreted as
\begin{equation}\label{eq:GamNH}
    \Gamma_P[\mathcal{O}] = \int_0^\infty \frac{\mathrm{d}T}{T}\,(-1)^P
    \mathrm{Tr}_{\mathcal H_{11}}
    \left < \mathrm{e}^{-T H} \prod_{r=1}^P \int_0^T \mathrm{d}t^{(r)}\,V^{(r)}_{\Phi^{(r)}}(t^{(r)})
    \right >\, ,
\end{equation}
where $\mathcal H_{11}$ is the one-particle Hilbert space of the eleven-dimensional supergraviton multiplet and $H$ is the worldline Hamiltonian. Upon compactification on $\mathbb{R}^{9}\times T^2$, the Hilbert space factorises as $\mathcal H_{11} = \mathcal H_{9}\otimes \mathcal H_{T^2}$ and the trace correspondingly splits into an integral over the continuous non-compact loop
momentum and a sum over the discrete Kaluza--Klein charges on the torus. Indeed, because the superparticle propagates on a compact $T^2$, its momentum along the internal directions is quantised. The corresponding Kaluza--Klein charges are therefore labelled by integers $\ell_a\in\mathbb Z$, with $a=9,10$, which specify the discrete momentum carried along the two independent one-cycles of $T^2$. These charges enter the reduced Schwinger amplitude through the lattice sum over all KK modes, and their contribution to the effective nine-dimensional mass is determined by the quadratic form $G^{ab}\ell_a\ell_b$ in terms of a metric $G_{ab}$ on $T^2$ to be defined below.\footnote{Since the object running in the loop is a particle, rather than an extended object, there are no additional winding sectors at this stage. The only discrete internal data are the Kaluza--Klein momenta.} 

Let $\mu,\nu=0,\dots,8$ denote the non-compact directions and $a,b=9,10$ the torus directions. In the convention used in the previous subsection, the free Hamiltonian is
\begin{equation}
    H=\frac12\, p_M \, p^M =\frac12\Bigl(p_\mu\, p^\mu + 4 \pi^2 G^{ab} \ell_a\ell_b\Bigr)\, .
\end{equation}
The extra $4\pi^2$ factor comes from the periodicity $x^a \sim x^a + 1$ used below. In this convention, the wavefunctions are $e^{2\pi i \ell_a x^a}$, so the conjugate momentum of $x^a$ must be $2\pi \ell_a$.
The compact part of the spectrum is discrete with the corresponding KK charges $\ell_a\in\mathbb Z$. The trace over $\mathcal H_{T^2}$ is therefore a lattice sum over all integer pairs $(\ell_9,\ell_{10})$, while the trace over $\mathcal H_9$ gives the standard Gaussian loop-momentum integral. Since we are interested in the effective action in the reduced theory, the overall result is divided by the torus
volume $v_0$. Thus, \eqref{eq:GamNH} reduced on the $T^2$ becomes
\begin{equation}\label{eq:GammaN-final}
    \begin{split}
        \Gamma_P[\mathcal{O}] = \frac{(-1)^P}{v_0} \int_0^\infty \frac{\mathrm{d}T}{T} \int \dfrac{\,\mathrm{d}^9p}{(2\pi)^9}\,&
            \sum_{\ell_9,\ell_{10}\in\mathbb Z} \exp\Bigl[ -\frac{T}{2}\bigl( p_\mu\, p^\mu + 4 \pi^2 G^{ab} \ell_a\ell_b \bigr) \Bigr]\\[0.4em]
    &\times \mathrm{Tr}_{\Theta} \Biggl<\; \prod_{r=1}^P \int_0^T \mathrm{d}t^{(r)}\,V^{(r)}_{\Phi^{(r)}}(t^{(r)}) \;\Biggr>\, .
    \end{split}
\end{equation}
This is the final form of the compactified one-loop amplitude. The bosonic path integral over periodic trajectories $X^M(t)$ has been decomposed into zero modes and fluctuations, and the zero-mode contribution has been rewritten as an integral over the conserved non-compact loop momentum $p_\mu$ together with a sum over the discrete Kaluza--Klein charges $\ell_a$ on $T^2$. The bracket in \eqref{eq:GammaN-final} therefore still denotes the path-ordered expectation value of the vertex operators with respect to the free worldline theory of the fluctuating fields, so Wick contractions with the bosonic and fermionic Green's functions remain to be performed, see e.g. \cite{Green:1999by}. In particular, the plane-wave factors in the vertices generate the usual pairwise bosonic contractions, while for the protected amplitudes of interest the fermionic zero modes are saturated exactly and no additional Green's function contractions contribute. At leading order in the low-energy expansion, the plane-wave factor may therefore be set to unity, so that the remaining dependence is entirely captured by the kinematic prefactors of the vertices as will be explained in \S\ref{sec:lowEexp}.

To make the reduced expression \eqref{eq:GammaN-final} explicit, one must now fix a concrete set of conventions for the geometry of the $T^2$. In particular, the lattice contribution carried by the Kaluza--Klein charges is determined by the torus metric, and it is therefore essential to specify how the volume modulus and complex structure are encoded in that metric. Let the torus coordinates be $x^a \sim x^a + 1$, $a=9,10$, so that $x^9,x^{10}$ are dimensionless coordinates on $\mathbb{R}^2/\mathbb{Z}^2$. We parametrise the torus by its volume $v_{0}$ and complex structure $\tau=\tau_1+\mathrm{i}\tau_2$, and choose the metric
\begin{equation}
    \mathrm{d}s^2_{T^2}
    = G_{ab}\,\mathrm{d}x^a \mathrm{d}x^b
    = \frac{v_{0}}{\tau_2}\,\bigl|\tau\,\mathrm{d}x^9 + \mathrm{d}x^{10}\bigr|^2 \; ,\qquad G_{ab} = \frac{v_{0}}{\tau_2}
    \begin{pmatrix}
        |\tau|^2 & \tau_1\\
        \tau_1 & 1
    \end{pmatrix}\, .
\end{equation}
It is convenient to introduce a zweibein $e_a{}^{\hat{a}}$, with
tangent-space indices $\hat a, \hat b=9,10$, defined by
\begin{equation}
    G_{ab}=e_a^{~\hat{a}} e_b^{~\hat{b}} \delta_{\hat{a}\hat{b}}\,, \quad e_{\hat{a}}^{~a}e_{\hat{b}}^{~b}G_{ab}=\delta_{\hat{a}\hat{b}}\, .
\end{equation}
We define the other sets of zweibeins through the relations
\begin{equation}
    e_a^{~\hat{a}}e_{\hat{a}}^{~b}=\delta_a^{~b}\,,\quad e^{~\hat{a}}_{a}e^{~a}_{\hat{b}}=\delta^{~\hat{a}}_{\hat{b}}\,.
\end{equation}
A convenient choice of frame is
\begin{equation}
    e_a{}^{\hat{a}}
    = \sqrt{\frac{v_{0}}{\tau_2}}
    \begin{pmatrix}
        \tau_2 & \tau_1\\
        0 & 1
    \end{pmatrix}\,,\quad e^{~a}_{\hat{a}}=\frac{1}{\sqrt{v_0\tau_2}}\begin{pmatrix}
        1&-\tau_1\\0&\tau_2
    \end{pmatrix}\,,
\end{equation}
We also define
\begin{equation}
    e_{~\hat{a}}^{a}\coloneqq (e_{\hat{a}}^{~a})^T\,,e^{\hat{a}}_{~a}\coloneqq (e^{~\hat{a}}_a)^T\,,
\end{equation}
which leads to
\begin{equation}
   e^{\hat{a}}_{~a}e^{\hat{b}}_{~b} G^{ab}=\delta^{\hat{a}\hat{b}}\,,\quad G^{ab}=e^{a}_{~\hat{a}}e^b_{~\hat{b}}\delta^{\hat{a}\hat{b}}\,.
\end{equation}
It is important to stress that this defines a local orthonormal frame on the torus. One may introduce the corresponding one-forms $\mathrm{d}y^{\hat{a}} \coloneqq \mathrm{d}x^ae_{a}^{~\hat{a}},$ for which we find
\begin{equation}
    \mathrm{d}s^2=G_{ab}\mathrm{d}x^a\mathrm{d}x^b=G_{ab} (\mathrm{d}y^{\hat{a}} e_{\hat{a}}^{~a})(\mathrm{d}y^{\hat{b}} e_{\hat{b}}^{~b})=\delta_{\hat{a}\hat{b}}\mathrm{d}y^{\hat{a}}\mathrm{d}y^{\hat{b}}\,.
\end{equation}
Note that $\mathrm{d}y^{\hat{a}}$ should be viewed as frame one-forms rather than as globally defined Cartesian coordinates on the torus.
Passing to a complex tangent basis,
\begin{equation}
    z \coloneqq y^{9} + \mathrm{i} y^{10}\; , \qquad \bar z \coloneqq y^{9} - \mathrm{i} y^{10}\, ,
\end{equation}
the zweibein for complex coordinates $z,~\bar{z}$ takes the form
\begin{equation}
    e_\alpha^{~a}\coloneqq \frac{1}{2}\begin{pmatrix}
    e_9^{~a}-ie_{10}^{~a}\\
    e_9^{~a}+ie_{10}^{~a}
    \end{pmatrix}
    =\frac{1}{2\sqrt{v_0\tau_2}}
    \begin{pmatrix}
        1&-{\tau}\\
        1&-\bar{\tau}
    \end{pmatrix}\,,
\end{equation}
as well as
\begin{equation}
    e^{~\alpha}_{a}\coloneqq (e^{~a}_\alpha)^{-1}=\mathrm{i}\,\sqrt{\frac{v_0}{\tau_2}}\begin{pmatrix}
        \bar{\tau}& -{\tau}\\
        1&-1
    \end{pmatrix} \,.
\end{equation}
We, therefore, find 
\begin{equation}
    \mathrm{d}s^2=2G_{ab}(\mathrm{d}z e_z^{~a})(\mathrm{d}\bar{z} e_{\bar{z}}^{~b})=2g_{z\bar{z}}\mathrm{d}z\mathrm{d}\bar{z}\,.
\end{equation}

For the Kaluza--Klein charges $\ell_a\in\mathbb{Z}^2$, the corresponding tangent-space momenta are therefore
\begin{equation}\label{eq:pz}
    p_z \coloneqq 2 \pi e_z{}^a \,\ell_a
    = \frac{\pi(\ell_9-\tau \ell_{10})}{\sqrt{v_{0}\tau_2}},
    \qquad
    p_{\bar z} \coloneqq 2 \pi e_{\bar z}{}^a \,\ell_a
    = \frac{\pi(\ell_9-\bar\tau \ell_{10})}{\sqrt{v_{0}\tau_2}} \, ,
\end{equation}
which also implies
\begin{equation}
    4 \pi^2 G^{ab}\ell_a\ell_b = 4p_z p_{\bar z} =  \frac{4 \pi^2 |\ell_9-\tau\ell_{10}|^2}{v_{0}\tau_2}\, .
\end{equation}
As we will see, this is the combination that appears in the reduced Schwinger kernel.

For later use it is also convenient to introduce gamma matrices in the complex torus frame. We define
\begin{equation}\label{eq:gammaz}
    \Gamma^z \coloneqq e_{~a}^{z}\Gamma^a=\Gamma^9+\mathrm{i}\Gamma^{10} \,,\quad \Gamma^{\bar{z}}\coloneqq e_{~a}^{\bar{z}}\Gamma^a=\Gamma^9-\mathrm{i}\Gamma^{10}\, .
\end{equation}
One then easily verifies that
\begin{equation}
    \{\Gamma^z,\Gamma^{\bar{z}}\}=\{\Gamma^a,\Gamma^b\} e_{~a}^{z}e_{~b}^{\bar{z}}=2G^{ab} e_{~a}^{z}e_{~b}^{\bar{z}}=2g^{z\bar{z}}=4\,.
\end{equation}
Moreover, these matrices satisfy
\begin{equation}\label{eq:gammazproperties}
    (\Gamma^z)^2=(\Gamma^{\bar z})^2=0\; , \qquad
    \{\Gamma^z,\Gamma^{\bar z}\}=4\; ,
    \qquad
    \{\Gamma^z,\Gamma^i\}=0\, ,
\end{equation}
where $i$ labels the seven directions transverse both to the light-cone and to the torus. These nilpotency relations are responsible for the selection rules discussed later in the evaluation of the amplitudes, see \S\ref{sec:tensors}.

To complete the derivation, we also need to reduce the eleven-dimensional vertex operators \eqref{eq:UR11D}, \eqref{eq:UPsi11D}, and \eqref{eq:UC311D} on the torus.
External states carry momentum only in the non-compact directions, while internal particle momenta along the torus reduce to the complex lattice momenta $p_z,p_{\bar z}$. One decomposes the eleven-dimensional fields into components with zero, one, or two legs along the torus, and then rewrites the torus indices in the complex tangent basis introduced above. In this way, the eleven-dimensional graviton $h_{IJ}$ yields for example the nine-dimensional graviton $h_{ij}$ together with the scalar fields $h_{zz}$ associated with the torus moduli.

In the following, we restrict attention to purely bosonic couplings. Accordingly, only the graviton \eqref{eq:UR11D} and three-form vertex operators \eqref{eq:UC311D} will be needed, and the reduction of the gravitino vertex operator \eqref{eq:UPsi11D} will be omitted throughout. The graviton vertex with both legs transverse to the torus reduces to the nine-dimensional graviton vertex, for $i,j=2,\ldots,8$
\begin{equation}\label{eq:Uh}
    U_R = h_{ik}\big(\dot X^i \dot X^k -2 \dot X^i \mathcal{R}^{kl}k_l + 2 \mathcal{R}^{ij} \mathcal{R}^{kl}k_jk_l\big)\, .
\end{equation}
Similarly, the scalar sector descending from the internal metric is represented at the linearised level by the component with two torus legs,
\begin{equation}\label{eq:UP}
    U_\mathcal{P} = h_{zz}\big(4p_{\bar z }^2 - 4 p_{\bar z} \mathcal{R}^{zi}k_i + 2 \mathcal{R}^{zi}\mathcal{R}^{zj}k_ik_j\big)\, .
\end{equation}
This is equivalently encoded by the standard Type IIB field strength $\mathcal{P}_i$ defined as
\begin{equation}
    \mathcal{P}_i=\frac{\mathrm{i}}{2}\frac{\partial_i\tau}{\tau_2}\, ,
\end{equation}
which in the torus reduction is related to the internal metric fluctuation by $\mathcal P_{i} \leftrightarrow e_{z}{}^{a}e_{z}{}^{b}\,\partial_{i}h_{ab}$ \cite{Green:1999by}.
Thus $h_{zz}$ should be viewed as the eleven-dimensional polarisation in the complex torus basis, while $\mathcal P_{i}$ is the corresponding ten-dimensional field strength in the Type IIB duality frame. 
We note that the reduction on $T^2$ produces vectors from the metric with one leg on the torus and from the three-form with both legs on the torus. In the Type IIB frame these are the components of the metric and of the two-form potentials with one leg along $x^9$, the direction that becomes the sixth normal direction to the D3-brane in the limit of vanishing torus volume. We do not include them as external states, since they are not independent fields: Their couplings belong to the covariant completion in the normal directions discussed in \S\ref{sec:covariant_MUV}.

We use $C_3$ in the normalisation of the eleven-dimensional vertex
operator.
In this convention, the components of $C_3$ are
related to the Type~IIB potentials by
\begin{equation}\label{eq:DefIIBForms} 
    C_{ijk}=\dfrac{1}{2}C_{ijk\,9}\; , \qquad C_{ij\,10}=\dfrac{1}{2}B_{ij}\; , \qquad  C_{ij\,9}=\dfrac{1}{2}C_{ij}\, ,
\end{equation}
so that the complex three-form polarisation is
\begin{equation}
    k_{[k}C_{ij] z} = \frac{1}{2\sqrt{v_0\tau_2}} \Bigl(
        k_{[k}C_{ij]\,9} -\tau\,k_{[k}C_{ij]\,10} \Bigr)\, ,
\end{equation}
with complex conjugate $k_{[k}C_{ij]\bar z}$. 
This is not yet the canonically normalised Type IIB field strength $G_{3}$ due to the additional factor of $v_{0}^{-1/2}$.
With this notation, the torus-reduced three-form vertices take the form
\begin{equation}\label{eq:UG3}
\begin{split}
    U_{G_3} &=  3\,k_{[i}C_{jk]z}\, (3 p^i \mathcal{R}^{zjk} - 2 p_{\bar z}\mathcal{R}^{ijk}) + 6\, k_i k_{[j}C_{kl]z}\bigg(\mathcal{R}^{ij}\mathcal{R}^{zkl} + \dfrac{1}{3}\mathcal{R}^{zi}\mathcal{R}^{jkl}\bigg)\, ,
\end{split}
\end{equation}
and
\begin{equation}\label{eq:UF5}
    U_{F_5} =  2    \, k_{[i}C_{jkl]9}\, p^i \mathcal{R}^{jkl} + \dfrac{4}{3}k_{i} k_{[j}C_{klm]9}\, \mathcal{R}^{ij}\mathcal{R}^{klm}\, .
\end{equation}
The first terms in \eqref{eq:UG3} and \eqref{eq:UF5} encode the linearised $G_{3}$ and $F_{5}$ couplings, while the terms quadratic in momenta are the pieces that will give rise to the linearisation of the derivative couplings $\nabla G_{3}$ and $\nabla F_{5}$ in the effective action.

To summarise, each external Type IIB field is represented by a vertex operator that is polynomial in the loop momenta and in the fermion bilinears $\mathcal{R}$. The powers of $p_z$ and $p_{\bar z}$ select the moment of the torus lattice sum that multiplies a given coupling and thereby fix its $\mathrm{U}(1)_{\mathrm{R}}$ charge, whereas the fermion bilinears fix its kinematic structure. These are the two ingredients of the master formula derived in \S\ref{sec:M5amp}.

\subsection{Schwinger amplitudes in M5-brane backgrounds}\label{sec:introM5}

We now specialise the bulk proper-time expression \eqref{eq:GammaN-final} to a background containing a supersymmetric M5-brane. The role of the brane should be understood exactly as in the preceding discussion: The Schwinger formalism does not quantise the brane itself, but rather computes the one-loop couplings induced by the propagation of the relevant degrees of freedom in a non-trivial brane background. In the present case, this reproduces the worldvolume one-loop effect of the compactified M5-brane that underlies the (parity-even) curvature couplings of the D4- and D3-brane after reduction and duality. This is the point of view adopted in section~4 of \cite{Bachas:1999um}, where the compactified M5-brane provides the M-theory origin of the corresponding Type II curvature terms.

Concretely, we choose the $T^2$ to lie in the $(x^9,x^{10})$ directions and take the M5-brane to wrap
\begin{equation}
    \mathbb{R}^{1,3}_{x^0,x^1,x^2,x^3}\times T^2_{x^9,x^{10}} \, .
\end{equation}
In light-cone gauge, $x^0$ and $x^1$ are used to define the light-cone coordinates, so among the nine transverse directions the M5-brane spans the four directions $x^2,\, x^3,\, x^9,\,x^{10}$ and the transverse rotation group is correspondingly broken as
\begin{equation}
    \mathrm{SO}(9)\longrightarrow \mathrm{SO}(4)_{\{2,3,9,10\}}\times \mathrm{SO}(5)_{\{4,5,6,7,8\}} \, .
\end{equation}
The presence of the M5-brane then has two immediate consequences for the one-loop amplitude. First, since the induced couplings are localised on the worldvolume, the continuous loop momentum is integrated only over the non-compact directions tangent to the brane. In the present set-up this reduces the bulk momentum integral to an integral over the four non-compact worldvolume directions. Second, the fermionic trace is restricted to the supersymmetries preserved by the M5-brane. The relevant BPS condition is \cite{Aganagic:1997zq}
\begin{equation}\label{eq:M5-projector}
    \Gamma_{M5}\,\Theta=\Theta,
    \qquad
    \Gamma_{M5}\coloneqq \Gamma^0\Gamma^1\Gamma^2\Gamma^3\Gamma^9\Gamma^{10}\, ,
\end{equation}
or equivalently
\begin{equation}
    P_{M5}^- \Theta =0,
    \qquad
    P_{M5}^{\pm}\coloneqq \frac12\bigl(1\pm \Gamma_{M5}\bigr)\, .
\end{equation}
This projects onto the half of the thirty-two supersymmetries preserved by the brane. In the Schwinger formalism this is precisely the statement that the fermionic zero modes entering the trace in \eqref{eq:GammaN-final} are reduced to the BPS-invariant sector.

On physical light-cone states one has $\Gamma^+\Theta=0$, and hence $\Gamma^0\Gamma^1$ acts trivially on the projected spinor since $\Gamma^0\Gamma^1\Theta = \bigl(1+\Gamma^-\Gamma^+\bigr)\Theta= \Theta$. The M5 condition \eqref{eq:M5-projector} therefore reduces to a purely transverse projector,
\begin{equation}\label{eq:M5-projectorLC}
    \Gamma^2\Gamma^3\Gamma^9\Gamma^{10}\,\Theta=\Theta\, .
\end{equation}
Decomposing the physical $\mathrm{SO}(9)$ spinor into two $\mathrm{SO}(8)$ chiral spinors via $\mathbf{16}\to\mathbf{8}_s\oplus\mathbf{8}_c$, that is,
\begin{equation}\label{eq:fermion_zeromodes}
    \Theta^A=(\theta^a,\tilde\theta^{\dot a})\; ,
    \qquad
    a,\dot a=1,\dots,8\, ,
\end{equation}
the M5-brane projection \eqref{eq:M5-projectorLC} translates into a relation between these two sets of $\mathrm{SO}(8)$ spinors. In this decomposition, the matrix $\Gamma^{10}$ becomes the $\mathrm{SO}(8)$ chirality operator, whereas $\Gamma^2,\Gamma^3,\Gamma^9$ remain off-diagonal. Consequently, the product appearing in \eqref{eq:M5-projectorLC} in terms of $\mathrm{SO}(8)$ $\gamma$-matrices as defined in App.~\ref{app:conventions} reads
\begin{equation}\label{eq:projGamma}
    \Gamma^* = \Gamma^2\Gamma^3\Gamma^9\Gamma^{10} =
    \begin{pmatrix}
        0 & -\gamma^*\\
        -(\gamma^*)^T & 0
    \end{pmatrix}\; ,\quad \gamma^* = \gamma^{2}(\gamma^{3})^T\gamma^{9}\; ,\quad (\gamma^*)^T=-\gamma^*\, .
\end{equation}
Therefore the projection in \eqref{eq:M5-projectorLC} in terms of the two $\mathrm{SO}(8)$ chiral components reads (see also \cite{Bachas:1999um})
\begin{equation}\label{eq:BPSD3}
    \theta=-\gamma^*\tilde\theta\, .
\end{equation}
The important point is that the M5 projector \eqref{eq:M5-projector} identifies the two $\mathrm{SO}(8)$ chiral components and therefore halves the number of independent fermionic zero modes contributing to the trace in \eqref{eq:GammaN-final}. This is the worldline manifestation of the fact that the M5-brane preserves only half of the bulk supersymmetry. From the lower-dimensional Type II point of view, these are the two spinors that descend to the left- and right-moving fermionic sectors, and the brane projection identifies them up to the matrix $- \gamma^* $. 

For the couplings of interest, the projected fermionic trace may therefore be written as an integral over eight remaining independent Grassmann zero modes $\theta$. At the same time, the continuous loop momentum is restricted to the four non-compact worldvolume directions, whereas the compact directions $x^9$ and $x^{10}$ contribute through the Kaluza--Klein lattice sum. 
An analogous restriction holds for the vertex operators \eqref{eq:Uh}, \eqref{eq:UG3}, and \eqref{eq:UF5}, for which the continuous loop momentum is likewise limited to the non-compact directions.
The resulting M5-brane amplitude takes the form
\begin{equation}\label{eq:GammaN-finalM5}
    \begin{split}
        \Gamma_P^{M5}[\mathcal O] &= \frac{(-1)^P}{v_0} \int_0^\infty \frac{\mathrm{d}T}{T} \int \dfrac{\,\mathrm{d}^4p\, \mathrm{e}^{-\frac{T}{2}p^2}}{(2\pi)^4}\,
    \sum_{\ell_9,\ell_{10}\in\mathbb Z}
    \exp\Bigl( -\frac{T}{2}  4\pi^2 G^{ab}\ell_a\ell_b  \Bigr)\\[0.5em]
    &\quad\quad\;\times\; \int\mathrm{d}^{8}\theta\; \Biggl<\; \prod_{r=1}^P \int_0^T \mathrm{d}t^{(r)}\,V_{\Phi^{(r)}}(t^{(r)}) \;\Biggr>\, .
    \end{split}
\end{equation}
This expression is the starting point for the computation of the protected worldvolume couplings considered in this paper. For the two-graviton amplitude considered in \cite{Bachas:1999um} which we review in \S\ref{sec:R2}, this gives the worldvolume analogue of the compactified bulk expression, with the Kaluza--Klein sum over $(\ell_9,\ell_{10})$ encoding the momentum carried along the wrapped torus directions. In the Type IIA interpretation these states describe D-particle bound states on the D4-brane, whereas in the Type IIB frame the same lattice sum reorganises into the D-instanton contributions to the D3-brane curvature couplings.

\section{Evaluation of M5-brane Schwinger amplitudes}\label{sec:M5amp}

In this section we evaluate the M5-brane Schwinger amplitude \eqref{eq:GammaN-finalM5} in the low-energy regime relevant for the leading higher-derivative corrections to the D3-brane effective action at order $(\alpha')^2$. At the order of interest, the dependence on the worldline coordinates enters only through the plane-wave factors in the vertex operators, while the remaining ingredients are the continuous loop momentum, the Kaluza--Klein lattice sum on the torus, and the fermionic zero-mode integral that produces the kinematic tensor structure. This makes it possible to separate the computation into three conceptually distinct parts. First, the truncation of the vertex operators to their leading low-energy components, second the evaluation of the Gaussian loop-momentum integral and lattice sum, and third the determination of the zero-mode tensor $\mathcal{K}_{\mathcal O}$ associated with the operator under consideration.

\subsection{Low-energy truncation and general master formula}\label{sec:lowEexp}

We now return to the main expression for the protected worldvolume amplitudes, namely the M5-brane Schwinger integral \eqref{eq:GammaN-finalM5}. The aim of this section is to rewrite that general representation in a form better suited to the low-energy expansion relevant for the D3-brane effective action.

First, let us take a look at the vertex operators $V_\Phi$ introduced in~\S\ref{sec:redT2}. They take the form $V_\Phi = U_\Phi\,\mathrm{e}^{-\mathrm{i}k\cdot X}$, where $U_\Phi$ collects the polarisation tensors together with the loop and quantised momenta and the fermion bilinears. Since each additional power of an external momentum raises the mass dimension of the corresponding effective operator by one unit, the leading term in the low-energy expansion is obtained by retaining only the zeroth-order term in the Taylor expansion of the plane-wave factor. One may therefore replace $V_\Phi \;\rightarrow\; U_\Phi$ at the order of interest. Any subleading term in the expansion of $\mathrm{e}^{-\mathrm{i}k\cdot X}$ would introduce additional explicit powers of the external momenta and hence contribute only to higher-derivative interactions beyond the scope of the present calculation.

With the truncation~$V_\Phi \;\rightarrow\; U_\Phi$ in place, the worldline coordinate drops out entirely from the integrand. The reduced vertex operators $U_\Phi$ depend only on the loop momentum $p_\mu$, the quantised torus momenta $\ell_a$, and the fermionic zero modes $\theta^a$ so that
\begin{equation}
    \prod_{r=1}^P \int_0^T \mathrm{d}t^{(r)}\,V_{\Phi^{(r)}}(t^{(r)}) \;\longrightarrow\; T^P\prod_{r=1}^P U_{\Phi^{(r)}}(p,\ell)\, .
\end{equation}
The amplitude~\eqref{eq:GammaN-finalM5} therefore factorises as
\begin{align}\label{eq:afact}
    \Gamma^{M5}[\mathcal{O}_w]
    &= \frac{(-1)^P\mathcal{N}_\Gamma}{v_0} \dfrac{1}{\prod_f n_f!}\int_0^\infty \dfrac{\mathrm{d}T}{T^{1-P}}
    \int \frac{\mathrm{d}^4p\;\mathrm{e}^{-\frac{T}{2}p^2}}{(2\pi)^4}\;
    \sum_{\ell_9,\ell_{10}\in\mathbb{Z}}
    \mathrm{e}^{-\frac{T}{2}4\pi^2 G^{ab}\ell_a\ell_b}\,\nonumber\\
    &\quad
   \times \int\mathrm{d}^8\theta\;\prod_{r=1}^P U_{\Phi^{(r)}}(p,\ell)\,,
\end{align}
where $\mathcal{O}_w=\prod_{r=1}^P\Phi^{(r)}$ denotes the composite worldvolume operator under consideration, and the subscript $w$ labels its modular weight
which is related to its $\mathrm{U}(1)_{\mathrm{R}}$ charge by $Q_{\mathrm{IIB}}=2w$.
We also introduced a symmetry factor $1/\prod_f n_f!$, obtained by expanding the Hamiltonian in the exponential. The overall normalisation $\mathcal{N}_\Gamma$ parametrises the unknown superparticle path integral measure and we will fix it by comparing our calculations with known string amplitudes, see App.~\ref{app:normstramp} for details.

For later use it is convenient to parametrise the product of reduced vertex operators in the form
\begin{equation}\label{eq:generic-U-product}
     \int \mathrm d^{8}\theta\,\prod_{r=1}^P U_{\Phi^{(r)}}(p,\ell) = p_z^L\, p_{\bar{z}}^M p_{\alpha_1}...p_{\alpha_N} \mathcal{K}_{\mathcal{O}_w}^{\alpha_1...\alpha_N}\, ,
\end{equation}
where $p_z,p_{\bar{z}}$ are the complexified Kaluza--Klein charges \eqref{eq:pz} associated with the auxiliary torus, $\alpha_i$ are tangent-space indices along the D3-brane worldvolume, and $\mathcal K_{\mathcal O_w}^{\,\alpha_1\cdots\alpha_N}$ collects the dependence on the external polarisations. The integers $L$, $M$, and $N$ depend on the operator under consideration and encode, respectively, the holomorphic and anti-holomorphic torus-momentum dependence and the number of powers of the continuous loop momentum.

In practice, $\mathcal K_{\mathcal O_w}^{\,\alpha_1\cdots\alpha_N}$ is obtained by saturating the eight fermionic zero modes with the bilinears $\mathcal R$ appearing in the vertex operators. Its explicit form is therefore determined by the numerical coefficients in the reduced vertex operators, given in equations \eqref{eq:UR11D}, \eqref{eq:UPsi11D}, and \eqref{eq:UC311D}, together with the normalisation of the angular-momentum bilinears $\mathcal R$. Once the fermionic integral has been performed, the remaining bosonic contractions organise themselves into the protected $t$-tensor structures discussed in \S\ref{sec:tensors}. Accordingly, in concrete examples one may equally write
\begin{equation}\label{eq:mathcalK}
    \mathcal K_{\mathcal O_w}^{\,\alpha_1\cdots\alpha_N} =  \int \mathrm d^{8}\theta\, \bigl (\mathcal R^{[\cdots]}\mathcal R^{[\cdots]}\mathcal R^{[\cdots]}\mathcal R^{[\cdots]}\bigl )\,[\Phi_{[\cdots]}^{(1)}\cdots\Phi_{[\cdots]}^{(P)}]^{\alpha_1\cdots\alpha_N}\, ,
\end{equation}
where we suppress the Lorentz indices on $\mathcal R$ and $\Phi^{(r)}$.

The continuous loop momentum propagates only along the four non-compact D3-brane worldvolume directions, and so its Gaussian integral is four-dimensional.
Performing this integral yields the standard tensor moments
\begin{equation}\label{eq:gaussint}
    \int \frac{\mathrm{d}^4p\;\mathrm{e}^{-\frac{T}{2}p^2}}{(2\pi)^2} p_{\alpha_1}...p_{\alpha_N} = T^{-2-\frac{N}{2}} \Delta_{\alpha_1\cdots\alpha_N}\, ,
\end{equation}
where
\begin{equation}\label{eq:Delta}
    \Delta_{\alpha_1\cdots\alpha_N}
    \coloneqq
     \dfrac{1}{ 2^{N/2}\Gamma(N/2+1)}\sum_{\sigma\in S_N}
    \delta_{\alpha_{\sigma(1)}\alpha_{\sigma(2)}}\cdots
    \delta_{\alpha_{\sigma(N-1)}\alpha_{\sigma(N)}}\, .
\end{equation}
We mainly use
\begin{equation}
    \Delta_{\alpha\beta}=\delta_{\alpha\beta}\; ,
    \qquad
    \Delta_{\alpha\beta\gamma\delta}
    = \bigl(
    \delta_{\alpha\beta}\delta_{\gamma\delta}
    +
    \delta_{\alpha\gamma}\delta_{\beta\delta}
    +
    \delta_{\alpha\delta}\delta_{\beta\gamma}\bigl)\, .
\end{equation}
Inserting the decomposition \eqref{eq:generic-U-product} and carrying out the Gaussian integral over $p_\mu$, the amplitude takes the form
\begin{align}\label{eq:master-ILM}
    \Gamma^{M5}[\mathcal{O}_w] =  \dfrac{(-1)^P\mathcal{N}_\Gamma}{(2\pi)^2 v_0}\dfrac{1}{\prod_f n_f!}\; \mathcal{K}_{\mathcal{O}_w}\; I_{L,M}\, ,
\end{align}
in terms of the fully contracted kinematic factor
\begin{equation}\label{eq:mathcalKcon}
   \mathcal{K}_{\mathcal{O}_w}= \Delta_{\alpha_1...\alpha_N} \mathcal{K}_{\mathcal{O}_w}^{\alpha_1...\alpha_N}\, .
\end{equation}
Here, we introduced the Schwinger-time integral
\begin{equation}\label{eq:ILM}
    I_{L,M} \coloneqq \int_{0}^{\infty}\mathrm dT\, T^{P-3-\frac{N}{2}}\, S_{L,M}(T)\,,
\end{equation}
with $S_{L,M}(T)$ the lattice sum defined as
\begin{equation}\label{eq:SLMseries}
    S_{L,M}(T) = \sum_{(\ell_9,\ell_{10})\in\mathbb{Z}^2}\, p_z^L\, p_{\bar{z}}^M\, \exp\biggl (-2T\, p_z\, p_{\bar{z}}\biggl )\, .
\end{equation}

From \eqref{eq:master-ILM} we see that three ingredients remain to be evaluated in any given example: The fermionic zero-mode integral \eqref{eq:mathcalK}, the Gaussian moments \eqref{eq:gaussint} of the four-dimensional loop momentum, and the lattice sum over the two compact M-theory directions together with the Schwinger time integral in \eqref{eq:ILM}. Once these have been computed, the result takes the universal schematic form\footnote{We shall determine the normalisation factor below, finding $\mathcal{N}_\Gamma = -\pi^3/64$, see in particular App.~\ref{app:normstramp}.}
\begin{equation}\label{eq:GammaOw-general}
    \Gamma^{M5}[\mathcal{O}_w] =  \mathcal{N}_\Gamma\, \mathcal{K}_{\mathcal{O}_w}\bigl [C_{\mathcal{O}_w}\, \delta_{w,0} + \frac{1}{v_0}\, \mathcal{N}_{\mathcal{O}_w}\, \mathcal{E}_w(\tau,\bar{\tau})  \bigr ]+ \frac{1}{v_0}\, \mathcal{K}_{\mathcal{O}_w}^{a}\, \mathcal{N}_{\mathrm{a},\mathcal{O}_w} \, \delta_{w,0}\, .
\end{equation}
Here $\mathcal K_{\mathcal O_w}$ denotes the fully contracted kinematic factor appropriate to the operator $\mathcal O_w$ introduced in \eqref{eq:mathcalKcon}, while $\mathcal E_w(\tau,\bar\tau)$ is the modular function produced by the Kaluza--Klein lattice sum \eqref{eq:SLMseries} to be introduced in \S\ref{sec:mod}. 
The constant $\mathcal{N}_{\mathcal{O}_w}$ collects the numerical normalisations arising from the Gaussian loop integrals, combinatorial factors, and the normalisation of the individual vertex operators.
The local constant $C_{\mathcal O_w}$ is non-vanishing only for $w=0$ and encodes the scheme-dependent local contribution that remains after regularisation of the UV divergence. 
The neutral sector receives a further contribution when the vertices insert $L$ powers of the complex torus momentum $p_z$ and an equal number $M=L>0$ of its conjugate $p_{\bar{z}}$. As shown in App.~\ref{app:poissonresum}, subtracting the local ultraviolet term leaves a constant rather than a modular function $\mathcal E_0(\tau,\bar\tau)$. We write this contribution as $\mathcal N_{\mathrm a,\mathcal O_w}\,\mathcal K^{a}_{\mathcal O_w}$, where $\mathcal N_{\mathrm a,\mathcal O_w}$ is the finite coefficient and $\mathcal K^{a}_{\mathcal O_w}$ is the corresponding kinematic factor. In Einstein frame, the coefficient scales as $\tau_2^0$ rather than the disk scaling $\tau_2$, placing it at annulus order without identifying it with the full annulus amplitude.

In what follows, we consider two representative examples.
The first is the curvature-squared coupling $R^2$, whose coefficient function needs to be regularised in both the UV and the IR and exhibits the familiar logarithmic modular anomaly previously observed in \cite{Bachas:1999um}. The second is the charged coupling $G_3^4$, which provides the simplest example of a finite modular form of non-zero weight arising directly from the torus-momentum dependence of the reduced vertex operators.

\subsection{Explicit examples}\label{sec:examples}

Having established the general structure of the protected worldvolume amplitudes in \eqref{eq:GammaOw-general}, we now illustrate the formalism with two explicit examples. This section serves two purposes. First, it provides a concrete check that the Schwinger representation reproduces the standard D3-brane couplings with the expected kinematic tensor structures and modular dependence. Secondly, it shows explicitly how the general discussion of the previous sections is realised in practice, including the saturation of the fermionic zero modes, the extraction of the kinematic factor, the emergence of Eisenstein series, and the treatment of the ultraviolet and infrared subtleties of the Schwinger integral.

The two examples have been chosen to highlight complementary features of the formalism. The coupling $R^2$ is neutral and provides the simplest setting in which to recover the known result of \cite{Bachas:1999um}. By contrast, the quartic coupling $G_3^4$ lies in the charged sector and gives the first non-trivial illustration of how a modular form of non-zero weight compensates the $\mathrm{U}(1)_{\mathrm{R}}$ charge of the corresponding operator. As discussed in \S\ref{sec:MUV}, this second example belongs to the maximally $\mathrm{U}(1)_{\mathrm{R}}$-violating sector, in the sense defined in \eqref{eq:MUV}.

Throughout this section we use the low-energy truncation of the vertex operators described in \S\ref{sec:lowEexp}, together with the normalisations fixed in App.~\ref{app:VO}. We also make repeated use of the modular functions introduced in \S\ref{sec:mod}. In particular, $\mathcal E_w(\tau,\bar\tau)$ will always denote the regularised completed Eisenstein series introduced in \eqref{eq:curlyE}.

\subsubsection{The neutral coupling \texorpdfstring{$R^2$}{R^2}}\label{sec:R2}

We begin with the two-graviton coupling on the D3-brane worldvolume. It has long been studied in string perturbation theory  \cite{Garousi:1996ad,Garousi:1998fg,Hashimoto:1996kf,Hashimoto:1996bf}, and was shown in~\cite{Bachas:1999um} to be obtainable from the Schwinger-time representation, see also \cite{Basu:2008gt}. Our aim here is not just to rederive that result from first principles, but also to recover it within the conventions and notation adopted in the present paper, thereby providing a first check of the general formalism.

Starting from \eqref{eq:afact}, the relevant contributions from the graviton vertex operator \eqref{eq:Uh} are the terms
\begin{equation}
    U_R \supset 2h_{ik}k_jk_l\mathcal{R}^{ij}\mathcal{R}^{kl} \, .
\end{equation}
Since each operator $\mathcal{R}^{ij}$ contains two fermionic zero modes, two such insertions from each vertex operator are precisely what is needed to saturate the eight zero modes left unbroken by the M5-brane projection. Moreover, this term carries no dependence on either the continuous loop momentum or the quantised torus momenta. 
Explicitly, we can write \eqref{eq:afact} in the form
\begin{equation}\label{eq:afactR2}
    \Gamma^{M5}[R^2]
    = \frac{4\, \mathcal{N}_{\Gamma}}{2!\,v_0} \int_0^\infty \mathrm{d}T\, T
    \int \frac{\mathrm{d}^4p\;\mathrm{e}^{-\frac{T}{2}p^2}}{(2\pi)^4}\;
    \sum_{(\ell_9,\ell_{10})\in\mathbb{Z}^2}
    \mathrm{e}^{-\frac{T}{2}4\pi^2 G^{ab}\ell_a\ell_b}\,
    \int\mathrm{d}^8\theta\; (h_{ik}k_jk_l\mathcal{R}^{ij}\mathcal{R}^{kl})^2\, .
\end{equation}
The kinematic factor is therefore obtained directly from the fermionic trace
\begin{equation}
\begin{split}
    \mathcal{K}_{R^2} & = \dfrac{1}{4096}
         t_8^{i_1i_2i_3i_4i_5i_6i_7i_8}\,R_{i_1i_2i_3i_4}R_{i_5i_6i_7i_8}\, ,
    \end{split}
\end{equation}
with the $t_8$ tensor defined as 
\begin{equation}
    t_8^{i_1\ldots i_8} \coloneqq \int \mathrm{d}^8\theta\,(\Theta^A \Gamma^{i_1i_2}{}_{AB}\Theta^B)\ldots(\Theta^G \Gamma^{i_7i_8}{}_{GH}\Theta^H)\,,
\end{equation}
and we introduced the linearised Riemann tensor $R_{ij}{}^{kl}=-4h_{[i}{}^{[k}k_{j]}k^{l]}$, consistent with our expansion
\begin{equation}
    g_{IJ} = \eta_{IJ} - 2 h_{IJ}.
\end{equation}
Since there is no dependence on either continuous or quantised loop momentum in the reduced vertex operator, the master formula simplifies considerably. For two insertions one finds
\begin{equation}\label{eq:R2master}
    \Gamma_{R^2} = \mathcal{N}_{\Gamma}\frac{ \mathcal K_{R^2}}{2\pi^2 v_0}\, \mathcal{I}_{0,0}\; ,
    \qquad
    \mathcal{I}_{0,0} = \int_0^\infty \frac{\mathrm dT}{T}\,
    \mathcal{S}_{0,0}(T)\, ,
\end{equation}
with
\begin{equation}
    \mathcal{S}_{0,0}(T) = \sum_{(\ell_9,\ell_{10})\in\mathbb Z^2}
    \exp\!\left(
        -\frac{2\pi^2 T}{v_0\tau_2}\,
        |\ell_9-\tau \ell_{10}|^2
    \right)\, .
\end{equation}
The integral $\mathcal{I}_{0,0}$ is divergent both in the IR and the UV. A convenient way to isolate the UV divergent contribution is to perform a double Poisson resummation, as explained in App.~\ref{app:poissonresum}. One obtains
\begin{equation}
    \mathcal{S}_{0,0}(T) = \frac{v_0}{2\pi T} + \frac{v_0}{2 \pi T}
    \sum_{(\omega_9,\omega_{10})\neq(0,0)}
    \exp\!\left(
        -\frac{v_0}{2\tau_2 T}\,
        |\omega_9-\tau\omega_{10}|^2  \right)\, ,
\end{equation}
where we isolated the zero-winding contribution $(\omega_9,\omega_{10})=(0,0)$ explicitly. This term gives rise to a UV divergent contribution,
\begin{equation}\label{eq:CR2UV}
    \Gamma_{R^2}\supset \mathcal{N}_{\Gamma}
    \frac{\mathcal K_{R^2}}{4\pi^3}
    \int_0^\infty \frac{\mathrm dT}{T^2}
    \equiv\mathcal{N}_{\Gamma}
    \frac{\mathcal K_{R^2}}{4\pi^3}\,C_{R^2}\, ,
\end{equation}
which is scheme-dependent and, after multiplication by the appropriate power of $v_0$, becomes trivial in the Type IIB limit. It is precisely this kind of local term that was already isolated abstractly in the general discussion around \eqref{eq:GammaOw-general}.

The IR divergence requires some more careful treatment which we describe in App.~\ref{app:poissonresum}.
Using these results, one finds after subtracting a simple pole
\begin{equation}\label{eq:I00R2}
    \mathcal{I}_{0,0 } = \dfrac{\pi}{3}\tau_2 + 2\mathcal{D}_{0} +\big[\gamma_E - \log(2)\big]-\log(\tau_2 v_0)\, ,
\end{equation}
where $\mathcal D_0$ is the D-instanton series 
\begin{equation}\label{eq:insts}
    \begin{split}
        \mathcal{D}_{0}  & = \sum_{m\geq  1}\sum_{n\,|\,m}\dfrac{1}{n}\big(\mathrm{e}^{2\pi \mathrm{i}\, m \tau} + \mathrm{e}^{-2\pi \mathrm{i}\, m \bar \tau}\big)\, .
\end{split}
\end{equation}
After subtracting the $\tau$-independent constant terms in \eqref{eq:I00R2}, the renormalised coefficient is naturally expressed in terms of the regularised completed Eisenstein series 
\begin{equation}\label{eq:E0Def1} 
	\mathcal E_0(\tau,\bar\tau) =  \dfrac{\pi}{6}\tau_2 -\dfrac{1}{2}\log(\tau_2) + \mathcal{D}_0\, .
\end{equation}
With these insights, the final result becomes
\begin{equation}\label{eq:R2-final}
    \Gamma_{R^2}^{\mathrm{1PI}} = \frac{\mathcal{N}_{\Gamma}}{4096\pi^2 v_0}\,
    \mathcal E_0(\tau,\bar\tau)\,
    t_8^{\,i_1i_2i_3i_4i_5i_6i_7i_8}
    R_{i_1i_2i_3i_4}R_{i_5i_6i_7i_8}\, .
\end{equation}
The overall normalisation $\mathcal{N}_\Gamma$ will be determined later, see also App.~\ref{app:normstramp}.

It is useful to interpret \eqref{eq:I00R2} more carefully. There are in fact two distinct singular structures in the Schwinger representation, and it is important not to conflate them. The first is the local divergence associated with the isolated zero-winding term after Poisson resummation \eqref{eq:CR2UV} which is the image, in the resummed representation, of the small-$T$ region of the original Schwinger integral. This is an ultraviolet divergence of the local M-theory worldline description. The logarithmic term in \eqref{eq:I00R2}, by contrast, has a different origin. As explained in \cite{Bachas:1999um}, after decomposing the M5-brane one-loop amplitude the sector with non-zero momentum in the eleventh direction gives the genuinely Wilsonian contribution, while the sector with vanishing M-theory momentum but non-zero winding along the remaining circle reproduces the one-loop contribution of the light BPS degrees of freedom living on the brane. It is precisely this sector that leads to the logarithmic divergence responsible for the modular anomaly. Thus the $\log(\tau_2)$ term is the imprint, in the local coefficient function, of an infrared threshold contribution from massless worldvolume fields.

This is naturally understood in terms of the distinction between the Wilsonian and one-particle-irreducible effective actions,
\begin{equation}\label{eq:Wvs1PI-rewrite}
    \Gamma_{\mathrm{1PI}}  = \Gamma_{\mathrm W}  + \Gamma_{\mathrm{IR}}\, .
\end{equation}
The Wilsonian action is obtained by integrating out only the heavy modes above a chosen infrared scale, and so excludes the non-local threshold effects of the massless brane fields. The 1PI action, on the other hand, includes these effects. In the annulus amplitude this infrared contribution appears as the familiar non-analytic threshold term
\begin{equation}\label{eq:logthreshold}
    \Gamma_{\mathrm{IR}}(\mu;p)
    \sim \int_{1/\mu^2}^{\infty}\frac{\mathrm{d}T}{T}\,\mathrm{e}^{-Tp^2}
    = -\log\!\left(\frac{p^2}{\mu^2}\right)+\cdots\, ,
\end{equation}
generated by the propagation of massless modes in the loop. As emphasised in \cite{Basu:2008gt}, after converting to Einstein frame this non-local term gives rise to a local contribution proportional to $\log(\tau_2)$ in the coefficient of $R^2$. This logarithmic contribution completes the Wilsonian result to the modularly covariant 1PI coupling.

From this viewpoint, the $\log(\tau_2 v_0)$ term in \eqref{eq:I00R2} should be split conceptually into two pieces. The $\log(\tau_2)$ part is the genuine infrared threshold contribution of the light brane modes and is required by modular covariance. The $\log(v_0)$ part, however, is $\tau$-independent and reflects the fact that the threshold is being regulated and matched in an auxiliary M-theory description with compactification volume $v_0$. In other words, $v_0$ enters as a matching scale inherited from the shrinking torus, so that the threshold takes schematically the form
\begin{equation}\label{eq:thresholdmatching-rewrite}
    \Gamma_{\mathrm{IR}} \sim \log\,\!\Bigl(\frac{M_{\mathrm{match}}^2}{\mu_{\mathrm{IR}}^2}\Bigr) = \log(\tau_2)+\log(v_0)+\text{const.}\, .
\end{equation}
The $\log(v_0)$ dependence is therefore not a new dynamical effect in the Type IIB theory. Since it multiplies a local operator and carries no $\tau$-dependence, it can be absorbed into a local counterterm, leaving at most a finite $\tau$-independent constant as in \cite{Dixon:1990pc}.

Thus the clean interpretation of \eqref{eq:I00R2} is the following. The isolated zero-winding contribution encodes a purely ultraviolet local divergence of the M-theory Schwinger integral and is removed by renormalisation. The $\log(\tau_2)$ term, on the other hand, is the physical infrared threshold contribution of the light brane degrees of freedom and is the piece that must be retained in the 1PI effective action. The accompanying $\log(v_0)$ term is a scheme-dependent matching artefact of the M-theory regularisation and may likewise be subtracted by a local counterterm. After these subtractions, the remaining finite answer is precisely the modular completion encoded by $\mathcal E_0(\tau,\bar\tau)$ as defined in \eqref{eq:E0Def1}.\footnote{A different choice of finite counterterm would amount to an additive constant in $\mathcal E_0$, compatible with modular invariance. Such a constant would contribute at annulus order, multiplying the same kinematic structures as $\mathcal E_0$. Its separation from the non-analytic threshold contribution depends on the choice of subtraction scale, see also \cite{Basu:2008gt}.}

\subsubsection{The charged coupling \texorpdfstring{$G_3^4$}{G3^4}}\label{sec:G34}

As a second example, we consider the quartic three-form coupling $G_3^4$. This example differs qualitatively from $R^2$ in two respects. First, since $G_{3}$ carries one unit of $\mathrm{U}(1)_{\mathrm{R}}$ charge, it lies in the charged sector and therefore probes the non-trivial modular weights introduced in \S\ref{sec:mod}. Secondly, it is the simplest example for which the reduced vertex operators retain explicit dependence on the torus momenta $p_{z},p_{\bar{z}}$ introduced in \eqref{eq:pz}, and this dependence is precisely what generates the modular form required to compensate the $\mathrm{U}(1)_{\mathrm{R}}$ charge of the operator. In the language of \S\ref{sec:MUV}, this is also the first explicit example in the maximally $\mathrm{U}(1)_{\mathrm{R}}$-violating sector.

The relevant term in the reduced three-form vertex operator \eqref{eq:UG3} is
\begin{equation}\label{eq:UG3red}
    U_{G_3} \supset 3G_{ijk}(3 p^i \mathcal{R}^{zjk} - 2 p_{\bar z}\mathcal{R}^{ijk})\, ,
\end{equation}
where, for notational simplicity, we have introduced
\begin{equation}
    G_{ijk} \coloneqq k_{[i}C_{jk]z}\, .
\end{equation}
In the product of four such insertions, several terms are a priori possible. However, the fermionic zero-mode trace imposes a strong selection rule as explained in \S\ref{sec:tensors}.
Terms with an unbalanced distribution of $z$- and $\bar z$-type gamma-matrix structures vanish once the fermionic indices are contracted into the resulting Levi-Civita tensor. In practice, this means that the terms involving $\mathcal R^{jkz}$ in \eqref{eq:UG3red} do not contribute, and only the term proportional to $p_{\bar z}\mathcal R^{ijk}$ survives. The amplitude \eqref{eq:afact} therefore reduces to
\begin{equation}\label{eq:afactG34}
    \hspace{-.5cm}\Gamma^{M5}[G_3^4]
    = \frac{54\mathcal{N}_\Gamma}{v_0} \int_0^\infty \mathrm{d}T\, T^3
    \int \frac{\mathrm{d}^4p\;\mathrm{e}^{-\frac{T}{2}p^2}}{(2\pi)^4}\;
    \sum_{\ell_9,\ell_{10}\in\mathbb{Z}}
    \mathrm{e}^{-\frac{T}{2}4\pi^2G^{ab}\ell_a\ell_b}\,
    \int\mathrm{d}^8\theta\; (p_{\bar z}G_{ijk}\mathcal{R}^{ijk})^4  .\hspace{-0.5cm}
\end{equation}
The associated kinematic factor then becomes
\begin{equation}
\begin{split}
    \mathcal{K}_{G_3^4} 
    & = \dfrac{1}{20736}\,t_{12}^{i_1i_2i_3 \ldots i_{10}i_{11}i_{12}}\, G_{i_1i_2i_3}G_{i_4i_5i_6}G_{i_7i_8i_9}G_{i_{10}i_{11}i_{12}}  \, ,
    \end{split}
\end{equation}
where $ t_{12}$ is the rank-twelve tensor defined as
\begin{equation}
    t_{12}^{i_1i_2i_3 \ldots i_{10}i_{11}i_{12}}\coloneqq \int \mathrm{d}^8\theta\, (\Theta^A\Gamma^{i_1i_2i_3}{}_{AB}\Theta^B)\ldots(\Theta^G\Gamma^{i_{10}i_{11}i_{12}}{}_{GH}\Theta^H)\,.
\end{equation}

Unlike the neutral example, the amplitude now retains explicit dependence on the KK momenta through the factor $p_{\bar z}^4$. This is precisely what allows the coefficient function to acquire non-zero modular weight. After performing the Gaussian integral over the continuous loop momentum and rewriting the result in terms of the Schwinger integrals defined in App.~\ref{app:poissonresum}, one finds
\begin{equation}\label{eq:G34-master}
    \Gamma_{G_3^4} =\mathcal{N}_\Gamma\frac{ 27 \pi^2 \mathcal{K}_{G_3^4}}{2 v_0^3\tau_2^2}\, \mathcal{I}_{0,4}\; , \qquad  \mathcal{I}_{0,4} = \int_0^\infty \mathrm dT\,T\,\mathcal{S}_{0,4}(T)\, ,
\end{equation}
where
\begin{equation}
    \mathcal{S}_{0,4}(T) = \sum_{(\ell_9,\ell_{10})\in\mathbb Z^2}\, (\ell_9-\bar{\tau}\ell_{10})^4\, 
    \exp\!\left(
        -\frac{2\pi^2T}{v_0\tau_2}\,
        |\ell_9-\tau \ell_{10}|^2
    \right)\, .
\end{equation}
Evaluating this integral gives
\begin{equation}\label{eq:G34-final}
    \Gamma_{G_3^4} = \mathcal{N}_\Gamma\frac{\mathcal{E}_2(\tau,\bar \tau)}{3072\, \pi^2 v_0}\, t_{12}^{i_1i_2i_3  \ldots i_{10}i_{11}i_{12}}\, G_{i_1i_2i_3}G_{i_4i_5i_6}G_{i_7i_8i_9}G_{i_{10}i_{11}i_{12}}\,.
\end{equation}
Since the operator $G_3^4$ carries non-zero $\mathrm{U}(1)_{\mathrm{R}}$ charge, the explicit torus-momentum dependence in the reduced vertex operator produces the modular form
\begin{equation}\label{eq:E2Def1} 
	\mathcal{E}_2(\tau,\bar \tau)  = \dfrac{\pi}{3}\tau_2 -\dfrac{1}{2} + \mathcal{D}_2
\end{equation}
with the D-instanton series $\mathcal{D}_2$ defined below in Eq.~\eqref{eq:D2}.
The weight $w=2$ is precisely what is needed to compensate the charge of the corresponding operator making the combination $\mathcal{E}_2G_{3}^{4}$ invariant under $\mathrm{SL}(2,\mathbb{Z})$ transformations.
In this sense, the M-theory Schwinger representation realises the modular covariance of the charged D3-brane couplings directly at the level of the one-loop integrand.

It is also worth emphasising that the present example is technically simpler than the $R^2$ coupling as far as regularisation is concerned. In the neutral case, the reduced vertex operator was independent of the torus momenta, so the zero KK sector survived and led both to the local ultraviolet divergence of the Schwinger integral and to the infrared threshold contribution of the light brane modes discussed above. By contrast, in the charged amplitude the surviving term is proportional to $p_{\bar z}^4$, and therefore vanishes identically in the zero-mode sector. As a result, the analogue of the UV divergence is absent, and there is likewise no massless threshold contribution. The Schwinger integral $\mathcal{I}_{0,4}$
is therefore finite and directly yields the modular coefficient $\mathcal E_2(\tau,\bar\tau)$ in \eqref{eq:E2Def1}.

\subsection{Modular forms}\label{sec:mod}

In performing the Schwinger-time integral in \eqref{eq:afact}, the dependence on the auxiliary torus is encoded in the lattice sum over the quantised momenta $(\ell_9,\ell_{10})$ running along the two compact directions wrapped by the M5-brane. These lattice vectors enter through the contraction with the torus metric $G_{ab}$ in \eqref{eq:afact} and hence induce a dependence on the moduli $(v_0,\tau)$. This dependence also gives rise to modular functions. From the Type IIB point of view, the modular properties of the auxiliary torus are reinterpreted as the familiar $\mathrm{SL}(2,\mathbb{Z})$ covariance of the effective couplings. We therefore collect first the modular functions and identities that will be needed in the sequel. Their definition is required already for the explicit evaluation of the Schwinger integrals, while their transformation properties will become important later when discussing duality and supersymmetry.

Following the conventions of \cite{Green:2008uj,Green:2019rhz,Scheinpflug:2026vaw},
we introduce the non-holomorphic Eisenstein series of weight $w$,\footnote{These functions were denoted $Z_s$ in the notation of \cite{MR791406,Green:1999pv,Lin:2015ixa}.}
\begin{equation}\label{eq:eisser}
    E_w(s,\tau,\bar \tau) \coloneqq \sum_{(m,n)\neq (0,0)}\bigg(\dfrac{m-\overline{\tau} n}{m-\tau n}\bigg)^w\dfrac{\tau_2^s}{|m-\tau n|^{2s}}\, .
\end{equation}
Under a modular transformation
\begin{equation}
    \tau \;\longrightarrow\; \frac{a\tau+b}{c\tau+d}\,,
    \qquad ad-bc=1\,,
\end{equation}
it transforms as
\begin{equation}
    E_w(s,\tau,\bar \tau)\;\longrightarrow\;
    \biggl(\frac{c\tau+d}{c\bar{\tau}+d}\biggr)^{w} E_w(s,\tau,\bar \tau)\,.
\end{equation}
This makes these functions the natural objects for the subsequent discussion.
A further basic identity, valid for all $s \in \mathbb{R}$, is
\begin{equation}
    E_w(s,\tau,\bar \tau)=\overline{E_{-w}(s, \tau, \bar \tau)}\, ,
\end{equation}
and likewise for the completed series. This will be useful when relating couplings of opposite $\mathrm{U}(1)_{\mathrm{R}}$ weight.
For later applications it is also useful to record the modular raising and lowering operators (see e.g. \cite{Green:2019rhz})
\begin{equation}\label{eq:defDw}
    D_w \coloneqq \mathrm{i} \tau_2\dfrac{\partial}{\partial \tau} + \dfrac{w}{2}\, ,\quad \bar{D}_w \coloneqq -\mathrm{i} \tau_2\dfrac{\partial}{\partial \overline{\tau}} - \dfrac{w}{2}\, .
\end{equation}
They shift the modular weight by one unit and satisfy
\begin{equation}\label{eq:rlEs}
    \begin{split}
        D_w E_w(s,\tau,\bar \tau) & = \dfrac{s+w}{2}E_{w+1}(s,\tau,\bar \tau)\, , \quad \bar{D}_w E_w(s, \tau,\bar \tau) = \dfrac{s-w}{2} E_{w-1}(s,\tau,\bar \tau)\, .
    \end{split}
\end{equation}
These relations are important for establishing supersymmetry: Once fermionic couplings are included, supersymmetry relates interactions of different $\mathrm{U}(1)_{\mathrm{R}}$ charge, and the corresponding coefficient functions are naturally connected by modular-covariant differential operators. This is the worldvolume analogue of the better-known bulk analysis, see for instance \cite{Green:1998by,Green:2013bza,Green:2019rhz}. In particular, with the present normalisation the modular forms of non-zero weight are generated from the weight-zero Eisenstein series by repeated action of the modular covariant raising operators,
\begin{equation}\label{eq:recrelEs}
    E_w(s,\tau,\bar \tau) = \dfrac{2^w \Gamma(s)}{\Gamma(s+w)}D_{w-1}\cdots D_0 E_0(s,\tau,\bar \tau)\, .
\end{equation}
For the particular value $s=3/2$, this structure has been argued to govern the coefficient functions of special bulk couplings \cite{Liu:2022bfg}, see also the general discussion in \cite{Green:2019rhz}. Throughout, we take $w \geq 0$.

For our purposes, it will be convenient to introduce the completed Eisenstein series $E_w^*(s, \tau,\bar \tau)$ of weight $w$,
\begin{equation}\label{eq:eisser_comp}
    E_w^*(s,\tau,\bar \tau) \coloneqq \dfrac{\Gamma(s + |w|) }{2\pi^{s}}\,E_w(s, \tau,\bar \tau)\, ,
\end{equation}
which extends $E_w(s, \tau,\bar \tau)$ to a meromorphic function for $s\in\mathbb{C}$, see e.g. \cite{iwaniec2002spectral,osullivan2018formulasnonholomorphiceisensteinseries}.
This completion is particularly useful because it makes the analytic structure manifest and obeys the functional equation
\begin{equation}\label{eq:functional-equation}
    E^*_w(s,\tau,\bar \tau) = E^*_w(1-s,\tau,\bar \tau)\, .
\end{equation}
The raising and lowering identities from \eqref{eq:rlEs} become
\begin{equation}\label{eq:raiselower}
    \begin{split}
        2D_w E^*_w(s,\tau,\bar \tau) & = \begin{cases}
            E^*_{w+1}(s,\tau,\bar{\tau})& \qquad w \geq 0\, ,\\
            (s+|w|-1)(s-|w|)E^*_{w+1}(s,\tau,\bar \tau)& \qquad w < 0\, ,
        \end{cases}\\
        2\bar{D}_w E^*_w(s,\tau,\bar \tau) & = \begin{cases}
            E^*_{w-1}(s,\tau,\bar \tau)& \qquad w \leq 0\, ,\\
            (s+|w|-1)(s-|w|)E^*_{w-1}(s,\tau,\bar{\tau}) & \qquad w > 0\, .
        \end{cases}
    \end{split}
\end{equation}
Finally, the completed Eisenstein series admits the Fourier expansion for $\mathrm{Re}(s)>1$
\begin{equation}\label{eq:compESS}
\begin{split}
    E_w^*(s,\tau,\bar \tau) = & \;\theta_w(s)\tau_2^s + \theta_w(1-s)\tau_2^{1-s} \\
    & + 2^{-2|w|}\sum_{t \in \mathbb{Z}\setminus\{0\}}\dfrac{\sigma_{2s-1}(|t|)}{|t|^s}\sum_{r = -|w|}^{|w|}\bigg(\dfrac{t}{|t|}\bigg)^r P_r^w(4\pi \,t\, \tau_2) W_{s+r}(t\,\tau)\, ,
    \end{split}
\end{equation}
where we introduced the $\theta$-function
\begin{equation}\label{eq:thetaw}
    \theta_w(s) \coloneqq \pi^{-s}\Gamma(s + |w|)\zeta(2s)\, ,
\end{equation}
as well as the divisor power function
\begin{equation}
    \sigma_s(t) \coloneqq \sum_{d\,|\,t}d^s\,.
\end{equation}
Further, we define the polynomials 
\begin{equation}
    P_r^w(x) \coloneqq \sum_{\ell = |r|}^w \dfrac{(2w)!}{(w-\ell)!(\ell+r)!(\ell-r)!}(-x)^{\ell}\,,
\end{equation}
which are closely related to the generalised Laguerre polynomials and a variant of the Whittaker function
\begin{equation}\label{eq:whit}
    W_s(\tau) \coloneqq 2 |\tau_2|^{1/2}K_{s-1/2}(2\pi |\tau_2|)\,\mathrm{e}^{2\pi \mathrm{i} \tau_1}\,,
\end{equation}
with $K_s(x)$ the modified Bessel function. The Whittaker function enjoys a simple and useful $g_s \to 0$ expansion:
\begin{equation}\label{eq:Wexpansion}
    W_s(\tau) \sim \mathrm{e}^{2\pi \mathrm{i} \tau}, \quad \tau_2 \to \infty\, .
\end{equation}
The Fourier expansion of $E^*_w(s,\tau,\bar \tau)$ is useful to separate the perturbative part of the coupling, encoded in the constant terms, from the non-zero Fourier modes, which admit the standard D$(-1)$-instanton interpretation in the Type IIB description.

As we have seen in the explicit examples, the coefficient functions appearing in the protected amplitudes are obtained by evaluating the completed Eisenstein series at the special value $s=1$. In order to treat this limit uniformly, it is convenient to introduce a regulator $\epsilon$ and to work first with $E_w^*(1-\epsilon,\tau,\bar\tau)$, as naturally emerges from the regulated Schwinger-time integral in the dual lattice representation discussed in App.~\ref{app:poissonresum}. The point is that the completed series can develop a simple pole at $s=1$, and in the present setting this occurs precisely in the neutral sector $w=0$. More concretely, the would-be divergence is encoded in the coefficient $\theta_w(\epsilon)$ appearing in the constant term of the Eisenstein series, and for $w=0$ it is ultimately traced to the $\Gamma(\epsilon)$ factor contained in $\theta_0(\epsilon)$, cf.~\eqref{eq:thetaw}. Schematically,
\begin{equation}
    E_w^*(1-\epsilon,\tau,\bar{\tau}) \sim \text{tree-level} + \text{instantons} + \theta_w(\epsilon) \tau_2^\epsilon\,,
\end{equation}
and, when $w=0$, the last term contains both the simple pole in $\epsilon$ and the finite $\log(\tau_2)$ contribution obtained from the expansion of $\tau_2^\epsilon$. We therefore define the regularised modular functions by subtracting precisely this local pole term,
\begin{equation}\label{eq:curlyE}
    \mathcal{E}_w(\tau,\bar{\tau}) \coloneqq \lim_{\epsilon\to 0}\big[E_w^*(1-\epsilon, \tau,\bar{\tau}) - \delta_{w,0}\, \text{div}\big]\, ,
\end{equation}
where ``$\mathrm{div}$'' denotes the scheme-dependent pole part together with the associated $\tau$-independent constants. For example, in the neutral two-graviton case \eqref{eq:I00R2} one has
\begin{equation}
    \text{div} =-\dfrac{1}{2}\bigg[\dfrac{1}{\epsilon} - \gamma_E + \log(4\pi)\bigg]\, .
\end{equation}
We note that the definition in \eqref{eq:curlyE} is known as \emph{Kronecker’s limit formula} \cite{iwaniec2002spectral}: It relates $E_0^*(s,\tau,\bar{\tau})$ to the Dedekind eta-function \eqref{eq:defh0} at $s=1$ (see also \eqref{eq:E0andh} below), and generalisations of this formula are in fact of central importance for algebraic number fields \cite{MR791406}.

For the charges relevant in the present paper, $Q_{\mathrm{IIB}}=0,2,4$, the resulting regularised coefficient functions are
\begin{align}
    \mathcal{E}_0(\tau,\bar \tau) & = \dfrac{\pi}{6}\tau_2 -\dfrac{1}{2}\log(\tau_2) + \mathcal{D}_0\, ,\label{eq:E0}\\
    \mathcal{E}_1(\tau,\bar \tau) & = \dfrac{\pi}{6}\tau_2 -\dfrac{1}{2} + \mathcal{D}_1\label{eq:E1}\, ,\\
    \mathcal{E}_2(\tau,\bar \tau) & = \dfrac{\pi}{3}\tau_2 -\dfrac{1}{2} + \mathcal{D}_2\label{eq:E2}\, .
\end{align}
In particular, only the neutral function $\mathcal{E}_0$ contains the logarithmic modular anomaly, while the non-zero-weight coefficient functions are finite already before taking the limit $\epsilon\to 0$.
To make the structure of these coefficient functions more explicit, it is useful to write out the non-perturbative part of the completed Eisenstein series in a form adapted to the instanton expansion. In particular, starting from \eqref{eq:compESS}, one finds that the neutral instanton contribution $\mathcal D_0$ is given by
\begin{equation}
    \begin{split}
        \mathcal{D}_{0} & \coloneqq \sum_{m\neq 0} \dfrac{\sigma_1(|m|)}{|m|}W_1(m\tau)\\
        & = 2 \sum_{m \neq 0}\sum_{d \,|\,|m|} \dfrac{d}{|m|^{1/2}}\tau_2^{1/2}K_{1/2}(2\pi \tau_2|m|) \mathrm{e}^{2\pi \mathrm{i}m \tau_1}\, .
\end{split}
\end{equation}
Using the explicit form of the modified Bessel function $K_{1/2}(x)$, this can be rewritten more transparently in the form in \eqref{eq:insts}.
The corresponding non-perturbative terms for non-zero weight are obtained in the same way from the charged Eisenstein series. In particular, the instanton series of weights one and two are found to take the form
\begin{align}
    \mathcal{D}_1 & = - 4 \pi \tau_2 \sum_{m \geq 1}\sum_{n\,|\,m}n\,  q^m\label{eq:D1} \, ,\\
    \mathcal{D}_2 & = -8 \pi \tau_2 \sum_{m\geq 1}\sum_{n\,|\,m}n\,  q^m + 16 \pi^2\tau_2^2 \sum_{m\geq 1}\sum_{n\,|\,m}nm\, q^m\, ,\label{eq:D2} 
\end{align}
in terms of $q =\mathrm{e}^{2\pi \mathrm{i} \tau}$.

These explicit expansions also make clear why the functions $\mathcal E_w(\tau,\bar\tau)$ are the natural coefficient functions in our master formula \eqref{eq:GammaOw-general}. Their perturbative and instanton terms have precisely the structure expected of modular objects that accompany (charged) D3-brane couplings. This is, of course, not accidental, but follows directly from modular covariance. Indeed, since the operator $\mathcal O_w$ carries $\mathrm{U}(1)_{\mathrm{R}}$ charge $2w$, it transforms under $\mathrm{SL}(2,\mathbb Z)$ as
\begin{equation}
    \mathcal O_w
    \;\longrightarrow\;
    \left(
        \frac{c\tau+d}{c\bar\tau+d}
    \right)^{-w}
    \mathcal O_w\;,
    \qquad
    \tau\;\longrightarrow\;\frac{a\tau+b}{c\tau+d}\;,
    \qquad
    ad-bc=1\, .
\end{equation}
Consistency of the effective action therefore requires the accompanying coefficient function to transform with the opposite weight,
\begin{equation}
    \mathcal E_w(\tau,\bar\tau)
    \;\longrightarrow\;
    \left(
        \frac{c\tau+d}{c\bar\tau+d}
    \right)^{w}
    \mathcal E_w(\tau,\bar\tau),
\end{equation}
so that the product $\mathcal E_w(\tau,\bar\tau)\,\mathcal O_w$ is modular invariant. In particular, the neutral sector $w=0$ is separately invariant, whereas for $w\neq 0$ the modular transformation of the operator is precisely compensated by that of its coefficient function.

Let us now relate our modular functions to the coefficient functions that have appeared elsewhere in the literature \cite{Bachas:1999um,Green:2000ke,Basu:2008gt,Garousi:2011fc,Lin:2015ixa,Scheinpflug:2026vaw}. The crucial point is that the neutral modular function obtained from our Schwinger representation is proportional to the function that was identified in \cite{Bachas:1999um} and subsequently denoted by $h(\tau,\bar\tau)$ in \cite{Green:2000ke}, recall \eqref{eq:defh0}. More precisely, using the standard product representation of the Dedekind eta-function
\begin{equation}
    \eta(\tau) \coloneqq q^{1/24}\prod_{k\geq 1}\big(1-q^k\big)\, ,
\end{equation}
one finds
\begin{equation}\label{eq:E0andh}
    \mathcal{E}_0(\tau,\bar \tau) = -\dfrac{1}{2}\log(\tau_2 |\eta(\tau)|^4) \equiv -\dfrac{1}{2}h(\tau,\bar \tau)\, .
\end{equation}
As mentioned above, this is a consequence of \eqref{eq:curlyE}.
For the charged coefficient functions, we recall
\begin{equation}
    h(\tau,\bar\tau)=h_0(\tau,\bar\tau) \coloneqq \log(\tau_2 |\eta|^4)\, ,
\end{equation}
and using the modular covariant derivatives $D_w$ introduced in \eqref{eq:defDw}, we obtain
\begin{equation}\label{eq:relEh}
    \mathcal{E}_0 = -\dfrac{1}{2}h\, ,\qquad \mathcal{E}_1=-D_0h=-h_1\, ,\qquad \mathcal{E}_2=-2D_1h_1=-2h_2\, ,
\end{equation}
with $h_1$ and $h_2$ as defined in \eqref{eq:h12}. Hence the weight-one and weight-two modular functions that arise in our analysis are not new independent objects, but are generated from the neutral function $\mathcal{E}_0$ by modular covariant differentiation. This is exactly the pattern expected for charged couplings on the D3-brane, where non-zero modular weight compensates the $\mathrm{U}(1)_{\mathrm{R}}$ charge of the corresponding operator.

Using the explicit expansions quoted in \cite{Green:2000ke},
\begin{align}
    h_0(\tau,\bar\tau) & = -\dfrac{\pi}{3}\tau_2 +\log(\tau_2) -2  \sum_{m\geq 1}\sum_{n\,|\,m}\dfrac{1}{n}\big(q^m+\bar q^m\big) ,\\
    h_1(\tau,\bar\tau) & = -\dfrac{\pi}{6}\tau_2 +\dfrac{1}{2} + 4\pi\tau_2 \sum_{m\geq 1}\sum_{n\,|\,m}nq^m ,\\
    h_2(\tau,\bar\tau) & = -\dfrac{\pi}{6}\tau_2 +\dfrac{1}{4} + 4\pi \tau_2 \sum_{m\geq 1}\sum_{n\,|\,m}nq^m - 8 \pi^2\tau_2^2\sum_{m\geq 1}\sum_{n\,|\,m}nmq^m ,
\end{align}
one verifies directly that the relations \eqref{eq:relEh} are satisfied. 
In this way,
we provide a first-principles derivation of the modular forms that previously appeared in the analyses of protected D3-brane couplings \cite{Green:2000ke,Basu:2008gt,Lin:2015ixa,Scheinpflug:2026vaw}. At the same time, the recent open-closed string field theory analysis of \cite{Scheinpflug:2026vaw} concerns the unprotected $D^4F^4$ interaction, and therefore probes a different sector from the protected couplings considered here. The agreement found above should thus be viewed as a check of the protected modular structures, rather than as evidence for a universal modular ansatz for arbitrary D3-brane interactions.

\subsection{Kinematic tensor structures}\label{sec:tensors}

We now explain the tensor structures that arise from the kinematic part of the protected amplitudes. After imposing the M5-brane projection \eqref{eq:BPSD3}, only eight independent fermionic zero modes remain. We denote them by $\theta^a$, $a=1,\dots,8$, and normalise the Berezin measure by
\begin{equation}\label{eq:berezin-norm}
    \int \mathrm{d}^8\theta\;\theta^1\theta^2\cdots\theta^8 = +1.
\end{equation}
It follows that, for any ordered set of spinor indices,
\begin{equation}\label{eq:berezin-epsilon}
    \int \mathrm{d}^8\theta\;\theta^{a_1}\cdots\theta^{a_8}
    =
    \varepsilon^{a_1\cdots a_8}\, .
\end{equation}
Consequently, every protected bosonic amplitude reduces to an $\varepsilon_8$-contraction of four fermion bilinears. This is the M5-brane analogue of the familiar bulk statement that protected superparticle amplitudes are completely fixed by fermionic zero-mode saturation, cf.~e.g.~\cite{Green:1999by,Bachas:1999um}. In particular, the fermionic zero-mode integral is independent of both the Schwinger parameter and the loop momentum. Its sole effect is to produce a purely kinematic tensor, whereas all dependence on the torus moduli and on the proper-time parameter remains in the lattice sum and Schwinger integral.

The relevant fermion bilinears arise from the angular-momentum operators \eqref{eq:R}, whose indices are transverse to the light-cone. We decompose the physical $\mathrm{SO}(9)$ spinor as $\Theta^A=(\theta^a,\tilde\theta^{\dot a})$ and impose the M5-brane projection in the form \eqref{eq:BPSD3}. After using this relation to eliminate the dependent $\mathrm{SO}(8)$ spinor, the angular-momentum operators can be written entirely in terms of the remaining eight zero modes as
\begin{equation}
    \begin{split}
        \mathcal{R}^{IJ} = \dfrac{1}{4}\theta^a (\alpha^{IJ})_{ab}\theta^b\; , \qquad \mathcal{R}^{IJK} = \dfrac{1}{12}\theta^a (\beta^{IJK})_{ab}\theta^b\, .
    \end{split}
\end{equation}
Here the effective $8\times 8$ matrices $\alpha^{IJ}$ and $\beta^{IJK}$ are defined in terms of holomorphic, anti-holomorphic, and mixed $8\times 8$ blocks of the $16\times 16$ $\Gamma$-matrices
\begin{equation}\label{eq:alpbetdef}
    \begin{split}
        (\alpha^{IJ})_{ab} & \coloneqq (\Gamma^{IJ})_{ab} + (\Gamma^{IJ})_{a \dot b}(\Gamma^*)_{\dot b b} + (\Gamma^*)_{a\dot a }(\Gamma^{IJ})_{\dot a b} + (\Gamma^*)_{a \dot a}(\Gamma^{IJ})_{\dot a \dot b}(\Gamma^*)_{\dot b b}\, ,\\[0.8em]
        (\beta^{IJK})_{ab} & \coloneqq (\Gamma^{IJK})_{ab} + (\Gamma^{IJK})_{a \dot b}(\Gamma^*)_{\dot b b} + (\Gamma^*)_{a\dot a }(\Gamma^{IJK})_{\dot a b} + (\Gamma^*)_{a \dot a}(\Gamma^{IJK})_{\dot a \dot b}(\Gamma^*)_{\dot b b}\, ,
    \end{split}
\end{equation}
with $\Gamma^*$ the projector matrix introduced in \eqref{eq:projGamma}. These matrices encode the effect of the M5-brane projection on the original $\mathrm{SO}(9)$ bilinears and provide the elementary building blocks for all kinematic tensors that appear below.

With these definitions, the protected couplings encountered in this work involve only five classes of zero-mode tensors, distinguished by how many of the four fermion bilinears are of rank two ($\alpha$) and how many of rank three ($\beta$): four rank-two bilinears, three rank-two and one rank-three, two of each, one rank-two and three rank-three, and four rank-three bilinears, recall \eqref{eq:mathcalK}. Explicitly, we define
\begin{subequations}\label{eq:defTtensor}
    \begin{align}
     t_8^{I_1...I_8} & \coloneqq \epsilon^{a_1...a_8}(\alpha^{I_1I_2})_{a_1a_2}(\alpha^{I_3I_4})_{a_3a_4}(\alpha^{I_5I_6})_{a_5a_6}(\alpha^{I_7I_8})_{a_7a_8}\, , \label{eq:t8}\\[0.8em]
     t_9^{I_1...I_9} & \coloneqq \epsilon^{a_1...a_8}(\alpha^{I_1I_2})_{a_1a_2}(\alpha^{I_3I_4})_{a_3a_4}(\alpha^{I_5I_6})_{a_5a_6}(\beta^{I_7I_8I_9})_{a_7a_8}\, , \label{eq:t9}\\[0.8em]
     t_{10}^{I_1...I_{10}} & \coloneqq \epsilon^{a_1...a_8}(\alpha^{I_1I_2})_{a_1a_2}(\alpha^{I_3I_4})_{a_3a_4}(\beta^{I_5I_6I_7})_{a_5a_6}(\beta^{I_8I_9I_{10}})_{a_7a_8} \, ,\label{eq:t10}\\[0.8em]
     t_{11}^{I_1...I_{11}} & \coloneqq \epsilon^{a_1...a_8}(\alpha^{I_1I_2})_{a_1a_2}(\beta^{I_3I_4I_5})_{a_3a_4}(\beta^{I_6I_7I_8})_{a_5a_6}(\beta^{I_9I_{10}I_{11}})_{a_7a_8} \, ,\label{eq:t11}\\[0.8em]
     t_{12}^{I_1...I_{12}} & \coloneqq \epsilon^{a_1...a_8}(\beta^{I_1I_2I_3})_{a_1a_2}(\beta^{I_4I_5I_6})_{a_3a_4}(\beta^{I_7I_8I_9})_{a_5a_6}(\beta^{I_{10}I_{11}I_{12}})_{a_7a_8}\label{eq:t12}\, .
    \end{align}
\end{subequations}
These tensors are universal in the sense that all protected amplitudes considered below are obtained by contracting them with the appropriate linearised curvatures and field strengths extracted from the vertex operators. Their detailed index structure is therefore the only non-trivial output of the fermionic zero-mode integration.

To evaluate the tensors in \eqref{eq:defTtensor}, it is useful to simplify the matrices $\alpha^{IJ}$ and $\beta^{IJK}$ in \eqref{eq:alpbetdef} for different index assignments. From the conventions collected in App.~\ref{app:conventions}, one readily infers the block structure of the antisymmetrised products $\Gamma^{IJ}$ and $\Gamma^{IJK}$ defined in \eqref{eq:defR23g}. Since $\Gamma^{10}$ is block diagonal, whereas the matrices $\Gamma^i$ with $i=2,\dots,8$ are block off-diagonal, one finds for rank-two products
\begin{equation}
    \Gamma^{ij} = \begin{pmatrix}
        \gamma^{ij}_{ab} & 0\\
        0 & \gamma^{ij}_{\dot a\dot b}
    \end{pmatrix}\; ,
    \qquad
    \Gamma^{i\,9} = \begin{pmatrix}
        \gamma^{i\,9}_{ab} & 0\\
        0 & \gamma^{i\,9}_{\dot a\dot b}
    \end{pmatrix}\; ,
    \qquad
    \Gamma^{i\,10} = \begin{pmatrix}
        0 & -\gamma^i_{a\dot b}\\
        \gamma^i_{\dot a b} & 0
    \end{pmatrix}\, ,
\end{equation}
with $i,j=2,\dots,8$. Similarly, for rank-three products one obtains
\begin{equation}
    \Gamma^{ijk} = \begin{pmatrix}
        0 & \gamma^{ijk}_{a\dot b}\\
        \gamma^{ijk}_{\dot a b} & 0
    \end{pmatrix}\; ,
    \qquad
    \Gamma^{ij\,9} = \begin{pmatrix}
        0 & \gamma^{ij\,9}_{a\dot b}\\
        \gamma^{ij\,9}_{\dot a b} & 0
    \end{pmatrix}\; ,
    \qquad
    \Gamma^{ij\,10} = \begin{pmatrix}
        \gamma^{ij}_{ab} & 0\\
        0 & -\gamma^{ij}_{\dot a\dot b}
    \end{pmatrix}\, .
\end{equation}
Thus the purely transverse rank-two matrices are block diagonal, the mixed rank-two matrices $\Gamma^{i\,10}$ are block off-diagonal, the purely transverse rank-three matrices are block off-diagonal, and the mixed rank-three matrices $\Gamma^{ij\,10}$ are block diagonal. This distinction will be crucial in simplifying \eqref{eq:alpbetdef} and in determining which tensor structures can contribute to the protected amplitudes.

The projected bilinears $\alpha^{IJ}$ and $\beta^{IJK}$ must therefore be distinguished according to whether the corresponding $\Gamma$-matrix is block diagonal or block off-diagonal. Using the explicit form of the projector $\Gamma^*$ in \eqref{eq:projGamma} in terms of the $8\times 8$ block $\gamma^*$, the components with $i,j,k=2,\dots,8$ take the form
\begin{equation}
    (\alpha^{ij})_{ab}
    =
    \gamma^{ij}_{ab}
    +
    \gamma^*_{a\dot a}\,\gamma^{ij}_{\dot a\dot b}\,(\gamma^*)^T_{\dot b b}\; ,
    \qquad 
    (\beta^{ijk})_{ab}
    =
    -\gamma^{ijk}_{a\dot a}\,(\gamma^*)^T_{\dot a b}
    -
    \gamma^*_{a\dot a}\,\gamma^{ijk}_{\dot a b}\, .
\end{equation}
By contrast, if one index is along the torus directions $a,b=9,10$, then we have
\begin{equation}
    (\alpha^{i9})_{ab}
    =
    \gamma^{i9}_{ab}
    +
    \gamma^*_{a\dot a}\,\gamma^{i9}_{\dot a\dot b}\,(\gamma^*)^T_{\dot b b}\; ,
    \qquad 
    (\beta^{ij9})_{ab}
    =-
    \gamma^{ij9}_{a\dot a}\,(\gamma^*)^T_{\dot a b}
    -
    \gamma^*_{a\dot a}\,\gamma^{ij9}_{\dot a b}\, ,
\end{equation}
as well as
\begin{equation}
    (\alpha^{i\,10})_{ab}
    =
    \gamma^{i}_{a\dot a}\,(\gamma^*)^T_{\dot a b}
    -
    \gamma^*_{a\dot a}\,\gamma^{i}_{\dot a b}\; ,
    \qquad 
    (\beta^{ij\,10})_{ab}
    =
    \gamma^{ij}_{ab}
    -
    \gamma^*_{a\dot a}\,\gamma^{ij}_{\dot a\dot b}\,(\gamma^*)^T_{\dot b b}\, .
\end{equation}
It is now convenient to pass to the complex torus basis introduced in \eqref{eq:gammaz}. Because $\Gamma^9$ is block off-diagonal whereas $\Gamma^{10}$ is block diagonal, the combinations $\Gamma^z$ and $\Gamma^{\bar z}$ are no longer purely off-diagonal. Specifically, one finds that
\begin{equation}
    \Gamma^z
    =
    \begin{pmatrix}
        \mathrm{i}\,\mathds{1}_8 & \gamma^9_{a\dot a}\\
        \gamma^9_{\dot b b} & -\mathrm{i}\,\mathds{1}_8
    \end{pmatrix}\; ,
    \qquad
    \Gamma^{\bar z}
    =
    \begin{pmatrix}
        -\mathrm{i}\,\mathds{1}_8 & \gamma^9_{a\dot a}\\
        \gamma^9_{\dot b b} & \mathrm{i}\,\mathds{1}_8
    \end{pmatrix}\, .
\end{equation}
Because $\Gamma^z$ and $\Gamma^{\bar z}$ are mixed rather than purely off-diagonal, the corresponding projected matrices $\alpha^{zi}$, $\alpha^{\bar z i}$, $\beta^{zij}$ and $\beta^{\bar z ij}$ no longer reduce to two terms. Instead, all four terms in the definitions of $\alpha$ and $\beta$ may contribute. Using
\begin{equation}
    \Gamma^{zi}
    =
    \Gamma^{9i}+\mathrm{i}\Gamma^{10 i}
    =
    \begin{pmatrix}
        \gamma^{9i}_{ab} & \mathrm{i}\,\gamma^i_{a\dot b}\\
        -\mathrm{i}\,\gamma^i_{\dot a b} & \gamma^{9i}_{\dot a\dot b}
    \end{pmatrix}\; ,\qquad
    \Gamma^{zij}
    =
    \Gamma^{9ij}+\mathrm{i}\Gamma^{10ij}
    =
    \begin{pmatrix}
        \mathrm{i}\,\gamma^{ij}_{ab} & \gamma^{9ij}_{a\dot b}\\
        \gamma^{9ij}_{\dot a b} & -\mathrm{i}\,\gamma^{ij}_{\dot a\dot b}
    \end{pmatrix}\, ,
\end{equation}
for $i=2,\ldots,8$
together with the complex conjugate expressions for $\Gamma^{\bar z i}$ and $\Gamma^{\bar z ij}$, one finds (again for $i=2,\ldots,8$)
\begin{equation}
    \begin{split}
        (\alpha^{zi})_{ab}
        ={}&
        \gamma^{9i}_{ab}
        -\mathrm{i}\,\gamma^{i}_{a\dot b}(\gamma^*)^T_{\dot b b}
        +\mathrm{i}\,\gamma^*_{a\dot a}\gamma^i_{\dot a b}
        +\gamma^*_{a\dot a}\gamma^{9i}_{\dot a\dot b}(\gamma^*)^T_{\dot b b}\, ,
        \\[0.8em]
        (\alpha^{\bar z i})_{ab}
        ={}&
        \gamma^{9i}_{ab}
        +\mathrm{i}\,\gamma^{i}_{a\dot b}(\gamma^*)^T_{\dot b b}
        -\mathrm{i}\,\gamma^*_{a\dot a}\gamma^i_{\dot a b}
        +\gamma^*_{a\dot a}\gamma^{9i}_{\dot a\dot b}(\gamma^*)^T_{\dot b b}\, ,
    \end{split}
\end{equation}
and
\begin{equation}
    \begin{split}
        (\beta^{zij})_{ab}
        ={}&
        \mathrm{i}\,\gamma^{ij}_{ab}
        -\gamma^{9ij}_{a\dot b}(\gamma^*)^T_{\dot b b}
        -\gamma^*_{a\dot a}\gamma^{9ij}_{\dot a b}
        -\mathrm{i}\,\gamma^*_{a\dot a}\gamma^{ij}_{\dot a\dot b}(\gamma^*)^T_{\dot b b}\, ,
        \\[0.8em]
        (\beta^{\bar z ij})_{ab}
        ={}&
        -\mathrm{i}\,\gamma^{ij}_{ab}
        -\gamma^{9ij}_{a\dot b}(\gamma^*)^T_{\dot b b}
        -\gamma^*_{a\dot a}\gamma^{9ij}_{\dot a b}
        +\mathrm{i}\,\gamma^*_{a\dot a}\gamma^{ij}_{\dot a\dot b}(\gamma^*)^T_{\dot b b}\, .
    \end{split}
\end{equation}
The formulas above complete the reduction of the fermion bilinears to the eight independent zero modes that survive the M5-brane projection. Their role is to determine which index structures can actually appear in the tensors $t_8$, $t_{10}$ and $t_{12}$ defined in \eqref{eq:defTtensor}. At the level of the elementary building blocks from the vertex operators defined in Eqs.~\eqref{eq:Uh} -- \eqref{eq:UF5}, each matrix $\alpha$ or $\beta$ can carry at most one holomorphic or anti-holomorphic torus index, as in $\alpha^{zi}$, $\alpha^{\bar z i}$, $\beta^{zij}$ or $\beta^{\bar z ij}$. In principle, however, the tensors in \eqref{eq:defTtensor}, being products of four such bilinears, could involve many different distributions of $z$ and $\bar z$ indices. The crucial point is that most of these possibilities are in fact excluded.

The underlying reason is the nilpotency relations in \eqref{eq:gammazproperties}. Any tensor structure containing an unbalanced number of $z$ and $\bar z$ indices vanishes identically. Algebraically, repeated use of the Clifford algebra reduces such a structure to one containing a factor of $(\Gamma^z)^2$ or $(\Gamma^{\bar z})^2$, which is zero. Equivalently, in the decomposition into $\mathrm{SO}(8)$ singlets, only those contractions survive in which $z$ and $\bar z$ occur in matched pairs; any contraction involving a single $z$ or $\bar z$, such as $\delta^{zi}$ or $\delta^{\bar z i}$, vanishes. Consequently, any coupling with an unbalanced number of $z$ and $\bar z$ indices is identically zero.
This provides a simple but powerful selection rule for the protected couplings: This sharply restricts the list of non-vanishing kinematic tensors and will be used repeatedly in the explicit computations below. In fact, this selection rule implied by \eqref{eq:gammazproperties} admits a direct physical interpretation in the Type IIB frame, to which we return in more detail in \S\ref{sec:MUV}. In essence, the difference between the numbers of holomorphic and anti-holomorphic torus indices becomes the net $\mathrm{U}(1)_{\mathrm{R}}$ charge violation of the corresponding coupling, while the nilpotency relations enforce the zero-mode saturation condition and hence project out all charge assignments incompatible with it.

To conclude the discussion of kinematic tensors, it is convenient to introduce a compact notation for the potentially non-vanishing fermionic tensors obtained by contracting four bilinears with the eight-dimensional Levi-Civita tensor.
The resulting tensors naturally fall into five families, carrying eight through twelve spacetime indices
as introduced in Eq.~\eqref{eq:defTtensor}. When some of the indices lie along the torus directions, we indicate this explicitly by superscripts such as $z\bar z$ or $z\bar z z\bar z$.

The family of tensors built from four $\alpha$-bilinears is obtained by plugging the above decompositions into \eqref{eq:defTtensor}, and is given by
\begin{subequations}\label{eq:t8full}
\begin{align}
        t_8 &:& t_8^{i_1i_2i_3i_4i_5i_6i_7i_8} & \coloneqq \epsilon^{a_1...a_8}\,\alpha^{i_1i_2}_{a_1a_2}\alpha^{i_3i_4}_{a_3a_4}\alpha^{i_5i_6}_{a_5a_6}\alpha^{i_7i_8}_{a_7a_8}\, , \label{eq:t8SO7}\\
        t^{z\bar{z}}_{8} &:& t_8^{i_1i_2i_3i_4 zi_5 \bar z i_6} &  \coloneqq \epsilon^{a_1...a_8}\,\alpha^{i_1i_2}_{a_1a_2}\alpha^{i_3i_4}_{a_3a_4}\alpha^{zi_5}_{a_5a_6}\alpha^{\bar z i_6}_{a_7a_8}\, ,\\
        t_{8}^{z\bar{z}z\bar{z}} &:& t_8^{z i_1 \bar z i_2 z i_3 \bar z i_4 } &  \coloneqq \epsilon^{a_1...a_8}\,\alpha^{zi_1}_{a_1a_2}\alpha^{ \bar z i_2}_{a_3a_4}\alpha^{ z i_3}_{a_5a_6}\alpha^{\bar z i_4}_{a_7a_8}\, .
\end{align}
\end{subequations}
The next family arises from two $\alpha$- and two $\beta$-bilinears. Here, it is useful to indicate, by a mnemonic subscript, whether the explicit torus indices sit in the $\alpha$-pair, in the $\beta$-pair, or in both: 
\begin{subequations}\label{eq:t10full}
\begin{align}
        t_{10} &:& t_{10}^{i_1i_2i_3i_4i_5i_6i_7i_8i_9i_{10}} & \coloneqq \epsilon^{a_1...a_8}\,\alpha^{i_1i_2}_{a_1a_2}\alpha^{i_3i_4}_{a_3a_4}\beta^{i_5i_6i_7}_{a_5a_6}\beta^{i_8i_9i_{10}}_{a_7a_8}\, ,\\
        t_{10,\alpha\alpha}^{z\bar{z}} &:& t_{10}^{zi_1 \bar z i_2 i_3i_4i_5i_6i_7i_8} & \coloneqq \epsilon^{a_1...a_8}\,\alpha^{zi_1}_{a_1a_2}\alpha^{\bar z i_2}_{a_3a_4}\beta^{i_3i_4i_5}_{a_5a_6}\beta^{i_6i_7i_8}_{a_7a_8}\, ,\\
        t_{10,\beta\beta}^{z\bar{z}} &:& t_{10}^{i_1i_2i_3i_4 z i_5i_6  \bar z i_7i_8} & \coloneqq \epsilon^{a_1...a_8}\,\alpha^{i_1i_2}_{a_1a_2}\alpha^{i_3i_4}_{a_3a_4}\beta^{zi_5i_6 }_{a_5a_6}\beta^{\bar zi_7i_8}_{a_7a_8}\, ,\\
        t_{10,\alpha\alpha\beta\beta}^{z\bar{z}z \bar{z}} &:& t_{10}^{zi_1\bar z  i_2 z i_3i_4 \bar z i_5i_6} & \coloneqq \epsilon^{a_1...a_8}\,\alpha^{zi_1 }_{a_1a_2}\alpha^{\bar z i_2 }_{a_3a_4}\beta^{zi_3i_4}_{a_5a_6}\beta^{\bar z i_5i_6}_{a_7a_8}\, ,\\
        t_{10,\alpha\alpha\beta\beta}^{zz \bar{z}\bar{z}} &:& t_{10}^{zi_1z i_2 \bar zi_3i_4 \bar zi_5i_6} & \coloneqq \epsilon^{a_1...a_8}\,\alpha^{zi_1 }_{a_1a_2}\alpha^{zi_2 }_{a_3a_4}\beta^{\bar zi_3i_4}_{a_5a_6}\beta^{\bar zi_5i_6}_{a_7a_8}\, ,\\
        t_{10,\alpha\alpha\beta\beta}^{\bar z \bar z zz} &:& t_{10}^{\bar z i_1\bar z i_2 z i_3i_4 z i_5i_6 } & \coloneqq \epsilon^{a_1...a_8}\,\alpha^{\bar zi_1 }_{a_1a_2}\alpha^{\bar z i_2 }_{a_3a_4}\beta^{z i_3i_4 }_{a_5a_6}\beta^{z i_5i_6 }_{a_7a_8}\, ,\\
        t_{10,\alpha\beta}^{\bar{z}z} &:& t_{10}^{i_1i_2\bar z i_3  zi_4i_5 i_6i_7i_8} & \coloneqq \epsilon^{a_1...a_8}\,\alpha^{i_1i_2}_{a_1a_2}\alpha^{\bar zi_3}_{a_3a_4}\beta^{z i_4i_5 }_{a_5a_6}\beta^{i_6i_7i_{8}}_{a_7a_8}\, ,\\
        t_{10,\alpha\beta}^{z\bar{z}} &:& t_{10}^{zi_1 i_2i_3i_4i_5i_6\bar z i_7i_8} & \coloneqq \epsilon^{a_1...a_8}\,\alpha^{zi_1}_{a_1a_2}\alpha^{i_2i_3}_{a_3a_4}\beta^{i_4i_5i_6}_{a_5a_6}\beta^{\bar zi_7i_8}_{a_7a_8}\, .
\end{align}
\end{subequations}
Finally, from four $\beta$-bilinears one obtains the rank-twelve family
\begin{subequations}\label{eq:t12full}
\begin{align}
        t_{12} &:& t_{12}^{i_1i_2i_3i_4i_5i_6i_7i_8i_9i_{10}i_{11}i_{12}} & \coloneqq \epsilon^{a_1...a_8}\,\beta^{i_1i_2i_3}_{a_1a_2}\beta^{i_4i_5i_6}_{a_3a_4}\beta^{i_7i_8i_9}_{a_5a_6}\beta^{i_{10}i_{11}i_{12}}_{a_7a_8}\, ,\\
        t_{12}^{z\bar{z}} &:& t_{12}^{zi_1i_2 \bar zi_3i_4  i_5i_6i_7i_{8}i_{9}i_{10}} & \coloneqq \epsilon^{a_1...a_8}\,\beta^{zi_1i_2}_{a_1a_2}\beta^{\bar zi_3i_4}_{a_3a_4}\beta^{i_5i_6i_7}_{a_5a_6}\beta^{i_{8}i_{9}i_{10}}_{a_7a_8}\, ,\\
        t_{12}^{z\bar{z}z\bar{z}} &:& t_{12}^{zi_1i_2\bar zi_3i_4z i_5i_6\bar z i_{7}i_{8}} & \coloneqq \epsilon^{a_1...a_8}\,\beta^{zi_1i_2 }_{a_1a_2}\beta^{\bar zi_3i_4}_{a_3a_4}\beta^{zi_5i_6}_{a_5a_6}\beta^{\bar z i_{7}i_{8}}_{a_7a_8}\, .
\end{align}
\end{subequations}
In addition, there are index structures involving an odd number of indices
\begin{subequations}
\begin{align}\label{eq:todd}
        t_{9} &:& t_{9}^{i_1i_2i_3i_4i_5i_6i_7i_8i_9} & \coloneqq \epsilon^{a_1...a_8}\,\alpha^{i_1i_2}_{a_1a_2}\alpha^{i_3i_4}_{a_3a_4}\alpha^{i_5i_6}_{a_5a_6}\beta^{i_7i_8i_9}_{a_7a_8}\, ,\\
        t_{11} &:& t_{11}^{i_1i_2i_3i_4i_5i_6i_7i_8i_9i_{10}i_{11}} & \coloneqq \epsilon^{a_1...a_8}\,\alpha^{i_1i_2}_{a_1a_2}\beta^{i_3i_4i_5}_{a_3a_4}\beta^{i_6i_7i_8}_{a_5a_6}\beta^{i_9i_{10}i_{11}}_{a_7a_8}\, ,\\
        t_{11,\beta\beta}^{z\bar z} &:& t_{11}^{i_1i_2i_3i_4i_5z i_6i_7\bar z i_8i_9 } & \coloneqq \epsilon^{a_1...a_8}\,\alpha^{i_1i_2}_{a_1a_2}\beta^{i_3i_4i_5}_{a_3a_4}\beta^{ z\, i_6i_7}_{a_5a_6}\beta^{\bar{z}\, i_8i_{9}}_{a_7a_8}\,,\\
        t_{11,\alpha\beta}^{z\bar z} &:&
            t_{11}^{z i_1\,\bar z i_2 i_3\,i_4 i_5 i_6\,i_7 i_8 i_9}
            &\coloneqq \epsilon^{a_1\ldots a_8}\,
            \alpha^{z i_1}_{a_1a_2}\beta^{\bar z i_2 i_3}_{a_3a_4}
            \beta^{i_4i_5i_6}_{a_5a_6}\beta^{i_7i_8i_9}_{a_7a_8}\, .
\end{align}
\end{subequations}
These are precisely the tensor structures that will appear in the explicit amplitudes below. In particular, the superscripts keep track of how many explicit torus indices occur, while the mnemonic subscripts in the rank-ten family simply record whether these torus indices arise from the $\alpha$- or $\beta$-type bilinears. This notation is convenient for the reduction to Type IIB, since the various protected couplings are distinguished exactly by the number and placement of their torus legs.

\section{D3-brane couplings at order \texorpdfstring{$(\alpha')^2$}{(alpha')\textasciicircum 2}}\label{sec:D3couplings}

In this section, we first assemble the ingredients developed in the previous sections and then derive the complete set of protected D3-brane couplings at order $(\alpha')^2$ in light-cone gauge. 
First, in \S\ref{sec:m5tod3}, we clarify how the torus-reduced M5-brane Schwinger amplitudes are converted into a genuine effective coupling on the D3-brane worldvolume in the limit $v_0\to 0$. In \S\ref{sec:MUV}, we explain how the surviving interactions are organised by their $\mathrm{U}(1)_{\mathrm{R}}$ charge, and in particular how the eight fermionic zero modes left by the M5-brane projection constrain the allowed charge sectors. Finally, in \S\ref{sec:efflag}, we collect the resulting couplings and obtain the full $(\alpha')^2$ effective Lagrangian, written in a form in which the separation between kinematic tensor structures and modular coefficient functions is explicit.

\subsection{From M5-brane amplitudes to the D3-brane action} \label{sec:m5tod3}

In the following,
we repeat the computations in \S\ref{sec:lowEexp} for every combination of vertex operators with precisely the right number of fermion bilinears to saturate the eight zero modes in \eqref{eq:afact}. In this way, the M5-brane one-loop amplitude produces a finite list of local four-dimensional interactions, each accompanied by a modular coefficient function determined by the auxiliary torus lattice sum.

To identify these couplings, we take the standard Type IIB limit. Starting from M-theory on the auxiliary torus $T^2$, one first regards one cycle, say $S^A_1\subset T^2$, as the M-theory circle and reduces to Type IIA. One then T-dualises along the second circle. The resulting Type IIB theory is obtained in the degeneration limit in which the torus volume $v_0$ is sent to zero, $v_0\to 0$, while its complex structure modulus $\tau$ is kept fixed. Physically, this removes the auxiliary geometric modulus of the eleven-dimensional description, while retaining the Type IIB axio-dilaton of the ten-dimensional theory. At the level of the effective action, the net effect is that the wrapped M5-brane amplitude is converted into a D3-brane coupling with a compensating factor of $v_0$.\footnote{The compensating factor of $v_0$ comes from the fact that the wrapped M5-brane action is naturally integrated over the six-dimensional worldvolume $M_4\times T^2$, so upon reducing to the four-dimensional D3-brane action one strips off the torus measure $\int_{T^2}\, \sqrt{\det(G_{ab})}\sim v_0$, which precisely converts the M5 amplitude density into the D3-brane coupling.} This removes the universal $1/v_0$ prefactor of the M5-brane Schwinger amplitude such that one finds a finite Type IIB interaction whose dependence on the original torus survives only through the modular functions of $\tau$ \cite{Bachas:1999um}.

Despite this rescaling, the limit $v_0\to 0$ is not straightforward due to a local ultraviolet term, cf.~\eqref{eq:GammaOw-general}.
As argued in \cite{Bachas:1999um}, this term should vanish in the UV-complete M-theory description. More precisely, even if it appears in the intermediate Schwinger-time representation, it must eventually be regularised to zero. The reason is that, upon compactification on the M-theory circle $S_1^A$, such a local correction to the chiral M5-brane action would have to be set by the eleven-dimensional Planck length $\ell_P$ alone. A four-derivative term in the M5-brane action would necessarily scale as $\ell_P^{-2}$. By reducing on a circle $S_1^A$ of radius $R^A = g_s^A \ell_s$ in terms of the Type IIA string coupling $g_s^A$ and $\ell_s = \sqrt{\alpha'}$ and using
\begin{equation}
    \ell_P = \ell_s (g_s^A)^{1/3}\, ,
\end{equation}
one obtains in the five-dimensional theory
\begin{equation}
    \dfrac{R^A}{\ell_P^2} = \dfrac{(g_s^A)^{1/3}}{\ell_s}\, .
\end{equation}
Since a fractional power of the Type IIA string coupling has no interpretation in perturbative string theory, the only consistent conclusion is that the corresponding local UV term cannot exist in the full theory. This suggests that the fully renormalised UV divergences in our computations must vanish identically \cite{Bachas:1999um}.

In the Type IIB limit, the finite modular part of the amplitude contributes, with its non-trivial modular dependence obtained from the Schwinger-time integral and KK-lattice sum in \eqref{eq:ILM}.
As in the explicit examples of \S\ref{sec:examples}, this produces a completed Eisenstein series at $s=1$. For non-vanishing weight $w\neq 0$, this quantity is finite. In the neutral sector, by contrast, the completed Eisenstein series develops a simple pole at $s=1$, and its finite part contains the logarithmic term required by the one-loop modular anomaly. As discussed in \S\ref{sec:R2}, this is not the same as the local UV term just described. Rather, it is the physically meaningful threshold contribution associated with the massless worldvolume fields and is captured by the regularised modular function $\mathcal E_w(\tau,\bar\tau)$ defined in \eqref{eq:curlyE}.

Collecting all ingredients, the Type IIB coupling associated with a generic protected operator $\mathcal O_w$ of modular weight $w$, i.e., of $\mathrm{U}(1)_{\mathrm{R}}$ charge $2w$ takes the universal form
\begin{equation}\label{eq:IIBresult}
    \Gamma^{\mathrm{IIB}}[\mathcal O_w] = \mathcal N_\Gamma\,\mathcal N_{\mathcal O_w}\, \mathcal E_w(\tau,\bar\tau)\,\mathcal K_{\mathcal O_w}+\, \mathcal{N}_{\mathrm{a},\mathcal{O}_w} \, \delta_{w,0}\,\mathcal{K}_{\mathcal{O}_w}^{a}\,,
\end{equation}
where $\mathcal N_\Gamma$ is the overall Schwinger normalisation fixed in App.~\ref{app:normstramp}, $\mathcal N_{\mathcal O_w}$ is the operator-dependent numerical coefficient, $\mathcal K_{\mathcal O_w}$ is the fully contracted kinematic factor defined in \eqref{eq:mathcalKcon}, and $\mathcal E_w(\tau,\bar\tau)$ is the regularised completed Eisenstein series of weight $w$ defined in \eqref{eq:curlyE}. The last term denotes the finite neutral contribution described below \eqref{eq:GammaOw-general}.

\subsection{Charge sectors and maximal \texorpdfstring{$\mathrm{U}(1)_{\mathrm{R}}$}{U(1)R} violation}\label{sec:MUV}

Equation \eqref{eq:IIBresult} shows that, once the kinematic factor of a protected operator has been determined, its coefficient function is fixed entirely by its $\mathrm{U}(1)_{\mathrm{R}}$ charge, up to the neutral terms with constant coefficients just described. The main question is therefore which charge sectors are allowed to occur for protected D3-brane couplings at a given multiplicity.
The answer can be obtained from the same selection rule that governed the torus reduction of the fermionic tensors, namely \eqref{eq:gammazproperties}.

This selection rule admits a direct interpretation in the Type IIB frame. The holomorphic and anti-holomorphic torus indices carried by the reduced tensors descend to fields of definite $\mathrm{U}(1)_{\mathrm{R}}$ charge. This implies that the difference between the numbers of torus indices $z$ and $\bar z$ measures precisely the net charge violation of the corresponding coupling. In particular, each holomorphic torus index raises the $\mathrm{U}(1)_{\mathrm{R}}$ charge, while each anti-holomorphic one lowers it. At the same time, the nilpotency relations \eqref{eq:gammazproperties} of the torus $\Gamma$-matrices enforce a bound on the maximally allowed $\mathrm{U}(1)_{\mathrm{R}}$ charge of a protected operator $\mathcal O_w$ arising from a $P$-point worldvolume amplitude, thereby eliminating a large fraction of couplings incompatible with the wrapped M5-brane background.

Since the M5-brane projection leaves only eight fermionic zero modes, the basic neutral protected coupling is the two-point structure $R^2$, rather than the bulk four-point structure $R^4$. Each additional external insertion may then contribute at most two units of $\mathrm{U}(1)_{\mathrm{R}}$ charge, corresponding to replacing a neutral insertion by one of maximal charge. It follows that the total charge of a protected D3-brane coupling obeys
\begin{equation}\label{eq:MUVD3}
    |Q_{\mathrm{D}3}| \le 2(P-2)\, .
\end{equation}
This should be viewed as the natural worldvolume analogue of the familiar bulk bound $|Q_{\mathrm{IIB}}|\leq 2(P-4)$ for the bulk Type IIB effective action \cite{Boels:2012zr,Boels:2013jua, Wang:2015jna,Green:2019rhz}, see also \cite{Green:2020eyj,Dorigoni:2021rdo,Dorigoni:2025beu}.
The shift from $P-4$ to $P-2$ has a simple origin. The protected bulk amplitudes are controlled by sixteen fermionic zero modes, whereas the wrapped M5-brane background leaves only eight. In this sense, \eqref{eq:MUVD3} is the direct D3-brane counterpart of the standard bulk charge-counting argument. It is also consistent with the known structure of the bulk effective action. In the bulk, the quartic interactions obtained from $P=4$ amplitudes are $\mathrm{U}(1)_{\mathrm{R}}$ preserving \cite{Policastro:2006vt,Policastro:2008hg,Liu:2019ses}, while the first charged contact terms at five points, such as those of schematic form $G_3^2R^3$, saturate the bulk bound \cite{Liu:2019ses,Liu:2022bfg}.

Couplings that saturate the D3-brane bound \eqref{eq:MUVD3}
\begin{equation}\label{eq:MUV}
    |Q_{\mathrm{D}3}| = 2(P-2)\, ,
\end{equation}
will be referred to as \emph{maximally $\mathrm{U}(1)_{\mathrm{R}}$-violating} (MUV) worldvolume interactions. Equivalently, these are precisely the protected amplitudes for which the charge assignment of the external states reaches the largest value compatible with the eight-fermion zero-mode constraint. In this sense, the MUV sector sits at the endpoint of the allowed charge range and furnishes the direct brane analogue of the familiar MUV sector in the bulk Type IIB effective action \cite{Boels:2012zr,Boels:2013jua, Wang:2015jna,Green:2019rhz}.

Their special role is that supersymmetry acts most rigidly precisely at this endpoint. Once a protected interaction already carries the largest charge compatible with zero-mode saturation, there is no local coupling of the same multiplicity and higher charge into which it can be mapped. Its supersymmetry variation therefore cannot be cancelled by mixing with more highly charged terms at the same derivative order, and its coefficient is expected to obey especially simple supersymmetry constraints \cite{Boels:2012zr,Boels:2013jua, Wang:2015jna,Green:2019rhz,Liu:2022bfg} (see also \cite{Green:1998by}). By contrast, couplings of smaller charge are not isolated in this way. Their supersymmetry variations can mix with other protected interactions at the same derivative order, and the corresponding coefficient functions may therefore satisfy more complicated relations, with source terms generated by lower-point couplings or by factorisation channels.
This observation will be important in the discussion of the explicit effective action below.

\subsection{The light-cone effective Lagrangian at order \texorpdfstring{$(\alpha')^2$}{(alpha')^2}}\label{sec:efflag}

Having identified the allowed charge sectors, we may now return to the concrete output of the Schwinger computation and present the full set of D3-brane couplings at order $(\alpha')^2$, organised precisely according to this charge decomposition.
Before giving the explicit result, it is important to recall the precise status of the effective action obtained via the Schwinger proper-time method. As reviewed in \S\ref{sec:introsch}, this formalism is intrinsically a background-field computation. The reason is that the bulk Type IIB supergravity fields are treated as classical external backgrounds, while the states propagating in the one-loop diagram are integrated out. The resulting effective Lagrangian is therefore naturally an \emph{on-shell} object with respect to the background fields. Concretely, this means that the tensor structures extracted from the amplitude are understood modulo the Type IIB equations of motion, field redefinitions, and total derivatives.
The present computation is not designed to automatically fix such off-shell ambiguities.
For MUV couplings, however, charge conservation limits which terms can mix under the equations of motion. For example, the three-form enters Einstein's equation through the neutral bilinear $G_3\overline{G}_3$. Eliminating a Ricci tensor from the curvature-squared terms can therefore shift the $R G_3\overline{G}_3$ coupling, but not the maximally violating coupling $R G_3^2$ or its complex conjugate.

These off-shell ambiguities do not affect the physical content of the result, since the on-shell S-matrix elements are insensitive to them. They do, however, matter when comparing the Lagrangian derived here with expressions written in different field bases. In particular, two effective actions may differ by terms proportional to equations of motion or by total derivatives while nevertheless encoding the same physical amplitudes.\footnote{For an explicit illustration of how these ambiguities enter the extraction of five-point contact terms in the bulk Type~IIB effective action, see App.~A of \cite{Liu:2025uqu}.}
This point should be kept in mind when comparing our results with related forms of the D3-brane action in the literature, for example \cite{Garousi:2009dj,Garousi:2010ki,Garousi:2011fc}. At the same time, one of the appealing features of the final answer is that the kinematics admit a very compact representation in terms of the tensors $t_8$, $t_{10}$, and $t_{12}$, together with their odd-rank counterparts $t_9$ and $t_{11}$.
In this way, the full set of protected interactions can be written in a tensorial form with the intricate index contractions packaged into a small number of universal building blocks.

With these conventions in mind, we turn to the explicit form of the D3-brane effective Lagrangian at order $(\alpha')^2$ obtained from the wrapped M5-brane computation in light-cone gauge. Incorporating the D3-brane tension $T_{\mathrm{D3}}$ and the worldvolume measure $\sqrt{-g}$, the final result is of the form
\begin{align}\label{eq:effective_lagrangian}
    \dfrac{\mathcal{L}_{D_3}}{T_{\mathrm{D3}}\sqrt{-g}} = 1 - \dfrac{(\alpha')^2\pi^3}{64}
    \left[\mathcal{E}_0(\tau,\bar\tau)\,\Gamma_{0} + \Gamma_{\rm a}  
    + \left(\mathcal{E}_1(\tau,\bar\tau)\,\Gamma_{2}
    + \mathcal{E}_2(\tau,\bar\tau)\,\Gamma_{4}
    + \mathrm{c.c.}\right)\right]\,.
\end{align}
In Einstein frame the DBI term carries no factor of $\tau_2$, hence the first term is simply $1$.
Several comments are in order. First, the leading term $1$ is the classical D3-brane action in Einstein frame, whose measure $\sqrt{-g} = \mathrm{e}^{-\phi}\sqrt{-g^s}$, with $g^s$ the string-frame metric, contains the expected dependence of the brane tension on the dilaton at leading order in $\alpha'$.\\
Secondly, the higher-derivative corrections organise themselves into sectors of definite $\mathrm{U}(1)_{\mathrm{R}}$ charge, namely $Q_{\mathrm{IIB}}=0,2,4$, with modular coefficient functions of weights $w=0,1,2$, respectively. This is not imposed by hand but is a direct consequence of the M-theoretic computation. The torus-index structure of the reduced vertex operators fixes the $\mathrm{U}(1)_{\mathrm{R}}$ charge of the corresponding Type IIB coupling, and the modular weight of $\mathcal E_w(\tau,\bar\tau)$ is precisely what is required to render the full term invariant under $\mathrm{SL}(2,\mathbb Z)$. The term $\Gamma_{\rm a}$ collects the neutral couplings with constant coefficients, which arise from the diagonal Schwinger integral and are invariant by themselves. Finally, the overall prefactor $(\alpha')^2\pi^3/64$ is universal. It is fixed once by matching the neutral two-graviton coupling to the known string-theory result, as explained in App.~\ref{app:normstramp}.
With this general structure at hand, we next describe the neutral, charge-two, and maximally charged sectors separately.

\paragraph{Neutral sector: $Q_{\mathrm{IIB}}=0$.}
The neutral couplings proportional to the modular invariant function $\mathcal E_0(\tau,\bar\tau)$ are, in terms of the tensors \eqref{eq:t8full}--\eqref{eq:t12full}, given by
\begin{align}\label{eq:GammaQ0}
    \Gamma_{0}
    = \frac{1}{64\pi^2}\bigg\{
    &\frac{1}{64}\,t_8\,R^2
    + \frac{1}{2592}\bigl[9\,t_{10,\beta\beta}^{z\bar{z}}
    + 3\bigl(t_{10,\alpha\beta}^{\bar{z}z}
    + t_{10,\alpha\beta}^{z\bar{z}}\bigr)
    + t_{10,\alpha\alpha}^{z\bar{z}}\bigr]|\nabla G_3|^2 \nonumber\\
    &+ \frac{1}{1296}\,t_{10}(\nabla F_5)^2
    - \frac{1}{144}\,t_9\,R(\nabla F_5)
    + \frac{1}{8}\,t_8^{zz\bar{z}\bar{z}}|\nabla\mathcal{P}|^2 \nonumber\\
    &+ \frac{1}{256}\,\delta\,t_{10,\beta\beta}^{z\bar{z}}\,R|G_3|^2 \nonumber\\
    & - \dfrac{1}{1152}\delta t_{11,\beta\beta}^{z\bar z}\left[|G_3|^2(\nabla F_5)+ F_5(\nabla G_3)\overline{G}_3 + F_5 G_3 (\nabla \overline{G}_3)\right]  \nonumber\\
    & - \dfrac{1}{3456}\left[\delta t_{11,\alpha\beta}^{z\bar z}F_5(\nabla G_3)\overline{G}_3 + \delta t_{11,\alpha\beta}^{\bar z z}F_5 G_3 (\nabla \overline{G}_3)\right] \nonumber\\
    & - \dfrac{1}{5184}\delta t_{11}F_5^2 (\nabla F_5) + \dfrac{1}{1152}\delta t_{10} R F_5^2 \nonumber\\
    & + \dfrac{1}{8192}\eta t_{12,\beta\beta\beta\beta}^{z\bar z z \bar z}|G_3|^4 + \dfrac{1}{9216}\eta t_{12,\beta\beta}^{z\bar z}F_5^2|G_3|^2 + \dfrac{1}{248832}\eta t_{12}F_5^4
    \bigg\}\, .
\end{align}
Here, we suppress the explicit index contraction such that for example
\begin{equation}
	t_8\,R^2 = t_8^{i_1\ldots i_8} R_{i_1\ldots i_4}R_{i_5\ldots i_8}
\end{equation}
and
\begin{equation}
    \delta \;\longrightarrow\; \delta^{\alpha\beta},
    \qquad
    \eta \;\longrightarrow\;
    \delta^{\alpha\beta}\delta^{\gamma\delta}
    + \delta^{\alpha\gamma}\delta^{\beta\delta}
    + \delta^{\alpha\delta}\delta^{\beta\gamma}\, .
\end{equation}
The first term, $t_8R^2$, is the familiar curvature-squared interaction first identified in \cite{Bachas:1999um} which we computed in \S\ref{sec:R2}, and its coefficient is precisely the regularised neutral modular function $\mathcal E_0$, as anticipated in \cite{Green:2000ke,Basu:2008gt}. The remaining terms describe the complete neutral completion involving the complex three-form $G_3$, the self-dual five-form $F_5$, and the axio-dilaton field strength $\mathcal P$, together with their first derivatives.

\paragraph{Charge-two sector: $Q_{\mathrm{IIB}}=2$.}
The couplings carrying two units of $\mathrm{U}(1)_{\mathrm{R}}$ charge multiply the weight-one modular function $\mathcal E_1(\tau,\bar\tau)$, together with their complex conjugates of charge $-2$. They are
\begin{equation}
\begin{split}
\label{eq:GammaQ2}
    \Gamma_{2}
    = \frac{1}{64\pi^2}\bigg[
    &\frac{1}{18432}\bigg(\delta\,t_{12}^{z\bar{z}}
    + \dfrac{2}{27}\,t_{12}\bigg)|G_3|^2\,G_3^2
    + \frac{1}{2304}\,t_{10}\,R\,G_3^2 \\
    &- \frac{1}{10368}\,t_{11}(\nabla F_5)\,G_3^2
    + \frac{1}{82944}\,\delta\,t_{12}\,F_5^2\,G_3^2 \\
    &+ \frac{1}{576}t_{10,\alpha\alpha}^{z\bar z}|\mathcal{P}|^2G_3^2 - \dfrac{1}{8}t_8^{zz\bar z \bar z}\mathcal{P}^2(\nabla \overline{\mathcal{P}}) \\
    & - \left(\dfrac{1}{288}t_{10,\alpha\beta}^{z\bar z} + \dfrac{1}{864}t_{10,\alpha\alpha}^{z\bar z}\right)\mathcal{P}G_3(\nabla \overline{G}_3) + \dfrac{1}{1152}\delta t_{11,\alpha\beta}^{z\bar z}\mathcal{P}|G_3|^2 F_5
    \bigg]\,.
\end{split}
\end{equation}
The coupling $R G_3^2$ is again particularly simple since it satisfies \eqref{eq:MUV} and therefore is MUV.
The origin of the $R G_3^2$ coupling is particularly transparent in the linearised Type IIB superfield of \cite{Green:2000ke}: each $G_3$ insertion supplies two fermion zero modes and the curvature supplies four, thus saturating the eight zero modes of the D3-brane amplitude. Since $\nabla F_5$ occurs at the same order in the superfield as the curvature, the same counting also accounts for the cubic coupling $(\nabla F_5)G_3^2$ in \eqref{eq:GammaQ2}. Both couplings saturate the charge bound \eqref{eq:MUV} at three points, whereas the quartic term $|G_3|^2G_3^2$, although it multiplies the same modular function, does not.

\paragraph{Charge-four sector: $Q_{\mathrm{IIB}}=4$.}
At four points, the maximal charge allowed by \eqref{eq:MUVD3} is $Q_{\mathrm{IIB}}=4$. In the light-cone calculation this bound is saturated by a single interaction,
\begin{align}\label{eq:GammaQ4}
    \Gamma_4
    = \frac{1}{63700992\pi^2}\,t_{12}\,G_3^4\,.
\end{align}
The product of the four fermion bilinears gives the contraction $t_{12}G_3^4$ which agrees with the expectations from the linearised Type IIB superfield of \cite{Green:2000ke}.
The accompanying factor of $p_{\bar z}^4$ in the torus lattice sum gives the weight-two modular function $\mathcal E_2(\tau,\bar\tau)$, as derived in \S\ref{sec:G34}. The charge-four interaction thus enters the action as $\mathcal E_2\Gamma_4$ together with its complex conjugate of charge $-4$.

\paragraph{Finite neutral contributions at annulus order.}
There is a further contribution to the neutral sector when the torus momenta occur in conjugate pairs. To see where it enters, consider the linearised field-strength interactions displayed below. At two fields, both vertices must supply two fermion bilinears to saturate the eight zero modes, leaving no loop momentum in the numerator. At three fields, a term containing torus momenta can be neutral if two vertices supply one factor of $p_z$ and one of $p_{\bar z}$ between them. This gives $I_{1,1}$. At four fields there are two possibilities: One conjugate pair and two tangent loop momenta, whose Gaussian contraction gives the $\delta$ in \eqref{eq:Gammafin11}, or two conjugate pairs and no tangent loop momenta, as in \eqref{eq:Gammafin22}. We therefore write
\begin{equation}
    \Gamma_{\rm a} = \Gamma_{1,1}^{(3)} + \Gamma_{1,1}^{(4)} + \Gamma_{2,2}^{(4)}\,,
\end{equation}
where the superscript counts the external fields and the subscripts $(L,M)$ give the powers of $p_z$ and $p_{\bar z}$, respectively, in the lattice sum \eqref{eq:SLMseries}. Using the finite values of $I_{1,1}$ and $I_{2,2}$ derived in App.~\ref{app:poissonresum}, we find
\begin{align}
    \Gamma^{(3)}_{1,1}
    = \frac{1}{64\pi^2}\bigg\{
    &- \frac{1}{2304}\,t_{10}\,R\,|G_3|^2
    + \frac{1}{10368}\,t_{11}(\nabla F_5)\,|G_3|^2 \nonumber\\
    &+ \bigg[\left(\dfrac{1}{576}t_{10,\alpha\beta}^{z\bar z} + \dfrac{1}{1728}t_{10,\alpha\alpha}^{z\bar z}\right)\mathcal{P}\,\overline{G}_3(\nabla \overline{G}_3) + \mathrm{c.c.}\bigg]
    \bigg\}\,,\label{eq:Gammafin3}\\[0.5em]
    \Gamma^{(4)}_{1,1}
    = -\frac{1}{64\pi^2}\bigg\{
    &\frac{1}{18432}\,\delta\,t_{12}^{z\bar{z}}\,|G_3|^4
    + \frac{1}{82944}\,\delta\,t_{12}\,F_5^2\,|G_3|^2
    + \frac{1}{576}\,\delta\,t_{10,\alpha\alpha}^{z\bar z}|\mathcal{P}|^2F_5^2 \nonumber\\
    &+ \bigg[\dfrac{1}{2304}\,\delta\, t_{11,\alpha\beta}^{z\bar z}\,\mathcal{P}\,\overline{G}_3 F_5\,\overline{G}_3 + \mathrm{c.c.}\bigg]
    \bigg\}\,,\label{eq:Gammafin11}\\[0.5em]
    \Gamma^{(4)}_{2,2}
    = -\frac{1}{64\pi^2}\bigg\{
    &\frac{1}{331776}\,t_{12}\,G_3^2\,\overline{G}_3^2
    + \frac{1}{576}\,t_{10,\alpha\alpha}^{z\bar z}|\mathcal{P}|^2|G_3|^2
    + \frac{1}{16}\,t_8^{zz\bar z \bar z}|\mathcal{P}|^4
    \bigg\}\,.\label{eq:Gammafin22}
\end{align}
The Einstein frame coefficients in \eqref{eq:Gammafin3}--\eqref{eq:Gammafin22} are independent of $\tau$ and hence of annulus order in string perturbation theory. We stress that these are not the only contributions at this order. In particular, the finite subtraction discussed in \S\ref{sec:R2} allows for an additional constant contribution proportional to $\Gamma_0$, which is distinct from the terms collected in $\Gamma_{\rm a}$. Indeed, the weak-coupling expansion of $\mathcal E_0$ contains a logarithmic term, which in turn gives rise to constant terms in $\mathcal E_1$ and $\mathcal E_2$ through the modular raising operators, recall \eqref{eq:E0}--\eqref{eq:E2}. Interestingly, as shown in App.~\ref{app:poissonresum}, the finite coefficients entering $\Gamma_{\rm a}$ are related to the very same logarithm. 
Whether supersymmetry relates the corresponding kinematic structures requires an independent analysis of the annulus amplitudes, including their non-analytic contributions from massless intermediate states. We leave this question for future work \cite{Compagnin:2027annulus}. 

\paragraph{Summary.} The expressions $\Gamma_0$, $\Gamma_2, \Gamma_4$ and $\Gamma_{\rm a}$ summarise the Schwinger result for the bulk fields in light-cone kinematics.
Two questions then arise: How to recover the tensor components not probed in light-cone kinematics, and how to embed the resulting covariant on-shell couplings in a single non-linear off-shell action with a common choice of fields.
For the charged MUV couplings $RG_3^2$, $(\nabla F_5)G_3^2$ and $G_3^4$, we recover the missing contractions by lifting the individual vertices before performing the fermionic zero-mode integral, as explained in \S\ref{sec:covariant_MUV}. For the remaining interactions, different covariant contractions can agree on the restricted light-cone polarisations.
Moreover, the non-linear field equations relate terms at different orders in the fields. In the companion paper \cite{Compagnin:2026V1} we therefore use T-duality to relate tangent and normal components, and disk amplitudes to determine the on-shell combinations left undetermined by these relations, accounting throughout for the contact and exchange contributions generated by the lower-order action.

\subsection{Evaluating kinematic factors}

A central technical step in the evaluation of the amplitudes is the reduction of the fermionic zero-mode integrals to explicit tensor structures. After imposing the M5-brane projection, the protected amplitudes contain only eight independent fermionic zero modes. The kinematic tensors introduced in \eqref{eq:defTtensor}, namely $t_8,\ldots,t_{12}$ and their variants with fixed torus indices, are therefore obtained as Berezin integrals over these zero modes. Equivalently, they can be written as Levi-Civita contractions of projected $\mathrm{Spin}(8)$ gamma-matrix bilinears.

Although the definitions of these tensors are compact, their explicit form in terms of invariant contractions is highly non-trivial. In light-cone gauge, the M5-brane projection and the choice of torus directions break the transverse symmetry to
\begin{equation}
    \mathrm{SO}(2)_{\{2,3\}}\times \mathrm{SO}(5)_{\{4,5,6,7,8\}}\, ,
\end{equation}
so the tensors must be decomposed into singlets of this residual group. The available invariant building blocks are the Kronecker delta $\delta_{ij}$, the brane projector $D_{ij}$, the Levi-Civita tensor $\epsilon_{ij}$ of the two tangent directions, which appears with a factor of $\mathrm{i}$ in every variant with torus indices, and, in parity-odd sectors, the Levi-Civita tensor $\epsilon_{ijklm}$ of the five normal directions. Thus the computation reduces to the following problem: Given a fermionic zero-mode tensor defined by a gamma-matrix contraction, express it as a linear combination of invariant tensors with the same index symmetries.
We describe an algorithm for this computation in App.~\ref{app:algorithm}, see \cite{Green:2005qr,Peeters:2005tb} for similar approaches.

We now illustrate the output of this algorithm on a small set of representative kinematic structures. The purpose of this subsection is not to list all decompositions, but rather to show how the tensor reduction works in practice and how the resulting structures enter the D3-brane effective action.

The simplest example is the curvature-squared coupling. It arises from the $t_8$ tensor with four rank-two insertions and no torus indices. Its decomposition is built only from $\delta_{ij}$ and the brane projector $D_{ij}$, and therefore makes explicit the splitting between tangent and normal curvature components. This is the tensor structure that reproduces the parity-even $R^2$ coupling of the D3-brane,
\begin{equation}\label{eq:t8R2decomp}
    \begin{split}
       t_8 R^2=&\,2048\biggl (4\, D^{i_0 i_1} D^{i_2 i_3} R_{i_0 i_2} R_{i_1 i_3}
    + 4\, R_{i_2 i_4} R^{i_2 i_4}
    - R^2- 2\, D^{i_0 i_1} D^{i_2 i_3} R\, R_{i_0 i_2 i_1 i_3} \\
    &
    + 16\, D^{i_0 i_1} D^{i_2 i_3} R_{i_3}{}^{i_4} R_{i_0 i_2 i_1 i_4} - 2\, R_{i_0 i_2 i_4 i_6} R^{i_0 i_2 i_4 i_6}+ 2\, R_{i_0 i_2 i_4 i_6} R^{i_0 i_4 i_2 i_6}
    \\
    &   - 4\, D^{i_0 i_1} D^{i_2 i_3} R_{i_0 i_2 i_4 i_6} R_{i_1 i_3}{}^{i_4 i_6}- D^{i_0 i_1} D^{i_2 i_3} D^{i_4 i_5} D^{i_6 i_7}
    \, R_{i_0 i_2 i_1 i_3} R_{i_4 i_6 i_5 i_7} \\
    & - 2\, D^{i_0 i_1} D^{i_2 i_3} D^{i_4 i_5} D^{i_6 i_7}
    \, R_{i_0 i_2 i_4 i_6} R_{i_1 i_3 i_5 i_7}  + 8\, D^{i_0 i_1} D^{i_2 i_3} R_{i_0 i_2 i_4 i_6} R_{i_1}{}^{i_4}{}_{i_3}{}^{i_6}  \\
    & + 2\, D^{i_0 i_1} D^{i_2 i_3} D^{i_4 i_5} D^{i_6 i_7}
    \, R_{i_0 i_2 i_4 i_6} R_{i_1 i_5 i_3 i_7}  + 4\, D^{i_0 i_1} D^{i_2 i_3} R_{i_0 i_4 i_2 i_6} R_{i_1}{}^{i_6}{}_{i_3}{}^{i_4}  \\
    & + 4\, D^{i_0 i_1} D^{i_2 i_3} R_{i_0 i_4 i_1 i_6} R_{i_2}{}^{i_4}{}_{i_3}{}^{i_6} + 4\, D^{i_0 i_1} D^{i_2 i_3} D^{i_4 i_5} D^{i_6 i_7}
    \, R_{i_0 i_2 i_1 i_4} R_{i_3 i_6 i_5 i_7}  \biggl ) \, .
    \end{split}
\end{equation}
Modulo terms proportional to the ambient Ricci tensor and modulo the Gauss--Bonnet density, one finds
\begin{equation}\label{eq:t8R2-compare}
    t_8R^2
    =
    32768
    \Bigl[
        R_{\alpha\beta\gamma\delta}^2
        - R_{\alpha\beta cd}^2
        - 2\bigl(\hat R_{\alpha\beta}^2-\hat R_{ab}^2\bigr)
    \Bigr].
\end{equation}
This example is useful as a normalisation check performed in App.~\ref{app:normstramp}: It is the direct analogue of the two-graviton computation of \cite{Bachas:1999um}, now expressed in the projected zero-mode language used throughout this paper.

A second instructive example is provided by the mixed coupling $G_3^2 R$. This term involves both rank-two and rank-three fermion bilinears and is therefore governed by a $t_{10}$ tensor. It illustrates a new feature absent in the pure curvature sector: The coupling carries $\mathrm{U}(1)_\mathrm{R}$ charge, inherited from the torus momenta $p_{\bar z}$ of the reduced $C_3$ vertex. The decomposition is consequently sensitive to the selection rules discussed in \S\ref{sec:tensors}. In particular, only index structures compatible with the allowed distribution of $z$- and $\bar z$-indices survive,
\begin{equation}
    \begin{split}
  \hspace*{-.3cm}t_{10}RG_3^2=&12288\Big(4\,R^{i_1i_2}{}_{i_1i_2}G^{i_3i_4i_5}G_{i_3i_4i_5}-18\,R^{i_1i_2}{}_{i_1i_3}G_{i_2i_4i_5}G^{i_3i_4i_5}\\
  &+6\,R_{i_1i_2i_3i_4}G^{i_1i_2i_5}G^{i_3i_4}{}_{i_5}
  +6\,D_{i_3i_4}R^{i_1i_2}{}_{i_1i_2}G^{i_3i_5i_6}G^{i_4}{}_{i_5i_6}\\
  &+5\,D_{i_1i_2}R^{i_1i_3i_2}{}_{i_3}G^{i_4i_5i_6}G_{i_4i_5i_6}
  -12\,D_{i_4i_5}R^{i_1}{}_{i_2i_1i_3}G^{i_2i_4i_6}G^{i_3i_5}{}_{i_6}\\
  &-24\,D_{i_2i_3}R_{i_1}{}^{i_2i_1i_4}G^{i_3i_5i_6}G_{i_4i_5i_6}-12\,D_{i_1i_2}R^{i_1i_3i_2}{}_{i_4}G_{i_3i_5i_6}G^{i_4i_5i_6}\\
  &+12\,D_{i_1i_2}R^{i_1}{}_{i_3i_4i_5}G^{i_2i_3i_6}G^{i_4i_5}{}_{i_6}\\
  &+3\,D_{i_3i_4}D_{i_5i_6}R^{i_1i_2}{}_{i_1i_2}G^{i_3i_5i_7}G^{i_4i_6}{}_{i_7}
  +9\,D_{i_1i_2}D_{i_4i_5}R^{i_1i_3i_2}{}_{i_3}G^{i_4i_6i_7}G^{i_5}{}_{i_6i_7}\\
  &+D_{i_1i_2}D_{i_3i_4}R^{i_1i_3i_2i_4}G^{i_5i_6i_7}G_{i_5i_6i_7}
  -24\,D_{i_2i_3}D_{i_5i_6}R^{i_1i_2}{}_{i_1i_4}G^{i_3i_5i_7}G^{i_4i_6}{}_{i_7}\\
  &-6\,D_{i_2i_3}D^{i_4i_5}R^{i_1i_2}{}_{i_1i_4}G^{i_3i_6i_7}G_{i_5i_6i_7}
  -12\,D^{i_1i_2}D_{i_5i_6}R_{i_1i_3i_2i_4}G^{i_3i_5i_7}G^{i_4i_6}{}_{i_7}\\
  &-12\,D_{i_1i_2}D_{i_3i_4}R^{i_1i_3i_2i_5}G^{i_4i_6i_7}G_{i_5i_6i_7}
  +12\,D_{i_1i_2}D_{i_4i_5}R^{i_1i_3i_4i_6}G^{i_2i_5i_7}G_{i_3i_6i_7}\Big)
 .
 \end{split}
  \label{eq:4.18}
\end{equation}
Finally, the quartic coupling $G_3^4$ is controlled by a $t_{12}$ tensor. The corresponding decomposition is again sparse despite the large number of possible invariant contractions,
\begin{equation}
\begin{split}    t_{12}G_3^4=18432\Big(&-24\,G^{i_1i_2i_3}G_{i_1i_2i_3}G^{i_4i_5i_6}G_{i_4i_5i_6}\\
  &+81\,G^{i_1i_2i_3}G_{i_1i_2i_4}G_{i_3i_5i_6}G^{i_4i_5i_6}\\
  &-72\,D_{i_1i_2}G^{i_1i_3i_4}G^{i_2}{}_{i_3i_4}G^{i_5i_6i_7}G_{i_5i_6i_7}\\
  &+108\,D_{i_1i_2}G^{i_1i_3i_4}G^{i_2}{}_{i_3i_5}G_{i_4i_6i_7}G^{i_5i_6i_7}\\
  &+162\,D_{i_1i_2}G^{i_1i_3i_4}G^{i_2i_5i_6}G_{i_3i_4}{}^{i_7}G_{i_5i_6i_7}\\
  &-18\,D_{i_1i_2}D_{i_3i_4}G^{i_1i_3i_5}G^{i_2i_4}{}_{i_5}G^{i_6i_7i_8}G_{i_6i_7i_8}\\
  &-54\,D_{i_1i_2}D_{i_5i_6}G^{i_1i_3i_4}G^{i_2}{}_{i_3i_4}G^{i_5i_7i_8}G^{i_6}{}_{i_7i_8}\\
  &-54\,D_{i_1i_2}D_{i_3i_4}G^{i_1i_3i_5}G^{i_2i_4i_6}G_{i_5}{}^{i_7i_8}G_{i_6i_7i_8}\\
  &+216\,D_{i_1i_2}D_{i_4i_5}G^{i_1i_3i_4}G^{i_2}{}_{i_3}{}^{i_6}G^{i_5i_7i_8}G_{i_6i_7i_8}\\
  &+27\,D^{i_1i_2}D_{i_7i_8}G_{i_1i_3i_4}G_{i_2i_5i_6}G^{i_3i_4i_7}G^{i_5i_6i_8}\\
  &+108\,D_{i_1i_2}D_{i_6i_7}G^{i_1i_3i_4}G^{i_2}{}_{i_3i_5}G_{i_4}{}^{i_6i_8}G^{i_5i_7}{}_{i_8}\Big)
 .
 \end{split}
  \label{eq:4.19}
\end{equation}

\section{Covariantisation of the MUV couplings}\label{sec:covariant_MUV}

Having determined the modular coefficients in \S\ref{sec:efflag}, we now turn to the covariant form of the corresponding couplings. The light-cone calculation probes only two directions tangent and five directions normal to the D3-brane, whereas a covariant expression must allow polarisations along all four tangent and six normal directions. In this section we construct the covariant on-shell expressions for the three charged interactions $RG_3^2$, $(\nabla F_5)G_3^2$ and $G_3^4$, all of which saturate the bound \eqref{eq:MUVD3}. For the non-MUV couplings, several interactions of the same charge can contribute to a given amplitude, and lifting the individual tensors need not determine their full contribution. We return to these couplings in the companion paper \cite{Compagnin:2026V1} where we compare the connected disk amplitudes with the effective action, including the contacts and exchanges induced by lower-point couplings, and express the resulting interactions in a common field basis. The neutral curvature-squared coupling already provides a two-field example: Its CP-even two-graviton contraction is given in \eqref{eq:t8R2-compare}, and its comparison with the disk amplitude fixes the common normalisation in App.~\ref{app:normstramp}.

\subsection{The covariant lift of \texorpdfstring{$R G_3^2$ and $(\nabla F_5)G_3^2$}{RG3^2 and (nabla F5)G3^2}}\label{sec:covariant_RG3sq}

We illustrate the lift with the charge-two coupling $RG_3^2$, which enters \eqref{eq:GammaQ2} through the contraction $t_{10}RG_3^2$. 
We wish to determine how the curvature couples to two three-form polarisations when their indices are no longer restricted to the light-cone directions. To this end, let us first write out what $t_{10}RG_3^2$ means in the original computation. Using the definition of $t_{10}$ in \eqref{eq:t10}, we have
\begin{equation}\label{eq:t10RG32LC}
\begin{aligned}
 \left.t_{10}RG_3^2\right|_{\rm LC}
 &=t_{10}^{IJKLMNPQST}R_{IJKL}G_{MNP}G_{QST}\\[0.5em]
 &=\int\mathrm d^8\theta\,
 \underbrace{R_{IJKL}
   (\theta^t\alpha^{IJ}\theta)(\theta^t\alpha^{KL}\theta)}
   _{\text{one graviton vertex}}\,
 \underbrace{(G_{MNP}\,\theta^t\beta^{MNP}\theta)
             (G_{QST}\,\theta^t\beta^{QST}\theta)}
   _{\text{two three-form vertices}}\, .
\end{aligned}
\end{equation}
Here all spacetime indices have the light-cone range, and the vertex coefficients have already been extracted in \eqref{eq:GammaQ2}. The graviton supplies four fermion zero modes and each three-form supplies two. Their product therefore contains precisely the eight zero modes required by \eqref{eq:berezin-epsilon}.

We now lift the vertices in the second line, rather than only extending the index range in the first. The required ten-dimensional expressions can be read from the linearised Type~IIB superfield: Its term quadratic in the fermions contains $G_3$, while its term quartic in the fermions contains the linearised Riemann tensor \cite[Eq.~(7.7)]{Green:2000ke}. In our conventions their respective index contractions are
\begin{equation}\label{eq:vertexBGH}
 \underbrace{G_{ABC}B^{ABC}}_{\text{one three-form}}
 \qquad\text{and}\qquad
 \underbrace{R_{ABDE}B^{ABM}B^{DE}{}_{M}}_{\text{one graviton}}\, ,
 \qquad B^{ABC}=\theta_+^t C\Gamma^{ABC}\theta_+\, .
\end{equation}
The capital indices now run over all ten spacetime directions. Here $\Gamma^{ABC}=\Gamma^{[A}\Gamma^B\Gamma^{C]}$, and $C$ is the charge-conjugation matrix, defined by $C\Gamma^A C^{-1}=-(\Gamma^A)^t$. The spinor $\theta_+$ consists of the eight components selected by the oriented D3-brane, $\mathrm i\Gamma_\parallel\theta_+=\theta_+$, where $\Gamma_\parallel$ is the oriented product of the tangent gamma matrices. In the graviton vertex, each anti-symmetric index pair of $R_{ABDE}$ contracts with one bilinear.
The covariant counterpart of the original $t_{10}$ contraction in \eqref{eq:t10RG32LC} is thus
\begin{equation}\label{eq:RGG-cov-integral}
 \left.t_{10}RG_3^2\right|_{\rm cov}
 =-\frac{8}{3}\int\mathrm d^8\theta_+\,
 R_{ABDE}B^{ABM}B^{DE}{}_{M}
 (G_{PQS}B^{PQS})^2\, .
\end{equation}
The square denotes the product of the two three-form vertices above. The factor $-8/3$ is fixed by comparing the expression for light-cone kinematics.

It remains to see what the lift adds. Split the spacetime indices into directions tangent to the D3-brane, denoted by $a,b,\ldots$, and normal directions, denoted by $i,j,\ldots$. A product of three gamma matrices with an odd number of tangent indices anticommutes with $\Gamma_\parallel$. Since $\Gamma_\parallel^t C=C\Gamma_\parallel$, its bilinear between two copies of $\theta_+$ vanishes. Thus each three-form enters \eqref{eq:RGG-cov-integral} only through
\begin{equation}
 G_{ABC}B^{ABC}=G_{ijk}B^{ijk}+3G_{abi}B^{abi}\, .
\end{equation}
The factor of three counts the positions of the normal index. 
There is one further consequence of the spinor projection. Let $\star_T$ act on the two tangent indices of $G_{abi}$ at fixed $i$, and $\star_N$ on the three normal indices of $G_{ijk}$. Clifford duality on $\theta_+$ gives
\begin{equation}
 (\star_T G)_{abi}B^{abi}=-\mathrm i G_{abi}B^{abi}\, ,
 \qquad
 (\star_N G)_{ijk}B^{ijk}=+\mathrm i G_{ijk}B^{ijk}\, .
\end{equation}
Consequently, the value of the vertex is unchanged if $G_{abi}$ and $G_{ijk}$ are replaced, respectively, by
\begin{equation}\label{eq:d7-proj}
 \mathcal G_{abi}=\frac12\left(G_{abi}
       +\frac{\mathrm i}{2}(\varepsilon_T)_{ab}{}^{cd}G_{cdi}\right)\, ,
 \qquad
 \mathcal G_{ijk}=\frac12\left(G_{ijk}
       -\frac{\mathrm i}{3!}(\varepsilon_N)_{ijk}{}^{lmn}G_{lmn}\right)\, .
\end{equation}
In particular, the three-form factor in \eqref{eq:RGG-cov-integral} is explicitly $(\mathcal G_{ijk}B^{ijk}+3\mathcal G_{abi}B^{abi})^2$. The tangent and normal volume forms therefore enter with relative signs fixed by the D3-brane projection. 

Finally, contracting the eight spinor indices with \eqref{eq:berezin-epsilon} and restoring the coefficient $1/(64\pi^2\cdot2304)$ of \eqref{eq:GammaQ2}, we obtain, for a linearised on-shell graviton,
\begin{equation}
\begin{aligned}
 \left.\Gamma_2\right|_{RG_3^2}=-\frac{4}{\pi^2}\Bigl[&
 R_{abcd}\mathcal G^{ab}{}_{i}\mathcal G^{cdi}
 -2R_{abij}\mathcal G^{ab}{}_{k}\mathcal G^{ijk}
 -4R_{aibj}\mathcal G^{ai}{}_{c}\mathcal G^{bjc}\\
 &+2\widehat R_{ij}\mathcal G^i{}_{ab}\mathcal G^{jab}
 -\widehat R_{ij}\mathcal G^i{}_{kl}\mathcal G^{jkl}\Bigr]\, ,
\end{aligned}
\end{equation}
with $\widehat R_{ij}=g^{ab}R_{aibj}$.
The mixed term $R_{abij}\mathcal G^{ab}{}_{k}\mathcal G^{ijk}$ illustrates the difference from a mere extension of the light-cone index range. Expanding its two projected three-forms produces, among other terms, a contraction with both $\varepsilon_T$ and $\varepsilon_N$. This contraction vanishes on the original light-cone polarisations, but its coefficient is fixed by the same vertices as the terms that survive. 

Could one add a further contraction that vanishes in light-cone kinematics but contributes for general polarisations? For the charged on-shell coupling $RG_3^2$, this possibility is excluded by supersymmetry. At four-derivative order, the local D3-brane vertex for three bulk states is proportional to $\delta^8(Q)$ or to its complex conjugate \cite[Eq.~(3.15)]{Lin:2015ixa}. Here $\delta^8(Q)$ is the product of the eight components of the preserved supermomentum; its component with one graviton and two $G_3$ fields is precisely the eight-fermion integral in \eqref{eq:RGG-cov-integral}. The product already carries four powers of momentum, so at this order its only freedom is an overall coefficient. Since the $RG_3^2$ component is non-zero on the light-cone polarisations, matching to $t_{10}RG_3^2$ fixes that coefficient and hence also the contractions involving the tangent and normal volume forms. The disk amplitude comparison in \cite{Compagnin:2026V1} is therefore an independent check. This uniqueness concerns the on-shell cubic vertex, not the choice of a non-linear off-shell action.

The same construction gives the charge-two coupling
$(\nabla F_5)G_3^2$. The two three-form insertions are unchanged:
each contributes $G_{MNP}B^{MNP}$ and hence two fermion zero modes.
What changes is the insertion supplying the remaining four.
At linear order, the curvature and the derivative of the self-dual
five-form enter the same component of the Type IIB superfield,
in the combination \cite{Howe:1983sra,Green:2003an,Paulos:2008tn}
\begin{equation}
    B^{ABC}B^{DEF}
    \left(\frac18\,g_{CF}R_{ABDE}
          +\frac{\mathrm i}{48}\,\nabla_A F_{BCDEF}\right)\, .
\end{equation}
Here $F_5=\star_{10}F_5$, and we have used that the Weyl and Riemann
tensors agree for an on-shell graviton about flat space. The relative factor between the two insertions is therefore $\mathrm i/6$. Using the normalisation fixed in \eqref{eq:RGG-cov-integral}, we obtain
\begin{equation}\label{eq:muv-F5GG-cov}
    \Gamma \bigl |_{(\nabla F_5)G_3^2}
    = -\frac{1}{64\pi^2}\frac{\mathrm i}{5184}
      \int \mathrm d^8\theta_+\,
      (\nabla_A F_{BCDEF})\,B^{ABC}B^{DEF}
      \bigl(G_{MNP}B^{MNP}\bigr)^2\, .
\end{equation}
All spacetime indices in this expression are ten-dimensional. Evaluating the eight-fermion integral in \eqref{eq:muv-F5GG-cov}
gives the following expression in terms of the self-dual five-form
$F_5$ and the unprojected three-form $G_3$. The terms
involving a volume form can all be written with $\varepsilon_T$
\begin{equation}\label{eq:muv-F5GG-components}
\begin{split}
\Gamma \bigl |_{(\nabla F_5)G_3^2}
={}-\frac{\mathrm i}{72\pi^2}\Bigl[&
       48\,(\nabla_a F^{a}{}_{bcij})G^{bc}{}_{k}G^{ijk}
      -96\,(\nabla_a F^{a}{}_{bicj})G^{bi}{}_{d}G^{cjd}
\\[-1pt]&
      -12\,(\nabla_i F^{i}{}_{abcd})G^{ab}{}_{j}G^{cdj}
      -24\,(\nabla_i F^{i}{}_{abjk})G^{ab}{}_{l}G^{jkl}
\\&
      +48\,(\nabla_i F^{i}{}_{ajbk})G^{aj}{}_{c}G^{bkc}
      +36\,(\nabla_i F^{i}{}_{jklm})G^{jk}{}_{n}G^{lmn}
\\&
      +32\,(\nabla_a F_{bijkl})G^{abi}G^{jkl}
      +72\,(\nabla_i F_{abcdj})G^{iab}G^{cdj}
\\&
      -8\,(\nabla_i F_{abjkl})G^{iab}G^{jkl}
      +24\,(\nabla_i F_{jkabl})G^{ijk}G^{abl}\\
      &
      -24\,(\nabla_i F_{jklmn})G^{ijk}G^{lmn}
\\&
      +\mathrm i\,\varepsilon_T^{abcd}\Bigl(
       -48\,(\nabla_a F_{bceij})G_d{}^{e}{}_{k}G^{ijk}
       +96\,(\nabla_a F_{bciej})G_d{}^{i}{}_{f}G^{ejf}
\\&
       +16\,(\nabla_a F_{bijkl})G_{cd}{}^{i}G^{jkl}
       -(\nabla_i F_{abcd}{}^{i})
           \bigl(G_{efj}G^{efj}-G_{jkl}G^{jkl}\bigr)
\\&
       +6\,(\nabla_i F_{abcdj})
           \bigl(G^{i}{}_{ef}G^{jef}-G^{i}{}_{kl}G^{jkl}\bigr)
       -12\,(\nabla_i F_{ab}{}^{i}{}_{jk})G_{cdl}G^{jkl}
\\&
       -4\,(\nabla_i F_{abjkl})G_{cd}{}^{i}G^{jkl}
       +12\,(\nabla_i F_{abjkl})G_{cd}{}^{j}G^{ikl}
\\&
       -24\,(\nabla_i F_{ab}{}^{i}{}_{jk})
             G_c{}^{j}{}_{e}G_d{}^{ke}
       \Bigr)\Bigr]\, .
\end{split}
\end{equation}
\noindent
The tangent and normal divergences of $F_5$ have been kept separately: The linearised field equation sets their sum to zero. Equation~\eqref{eq:muv-F5GG-components} is the charge-two cubic vertex on the oriented D3-brane. It enters the real action multiplied by $\mathcal E_1$, together with its complex conjugate.

\subsection{The covariant lift of \texorpdfstring{$G_3^4$}{G3^4}}\label{sec:covariant_G34}

We now turn to the charge-four coupling $G_3^4$. Its modular coefficient $\mathcal E_2(\tau,\bar\tau)$ was determined in \S\ref{sec:G34}. What remains is to recover the kinematic contraction for general three-form polarisations. The essential ingredient is already contained in the cubic calculation from the previous subsection. The coupling $t_{12}G_3^4$ contains four copies of the same three-form vertex and the definition \eqref{eq:t12} gives
\begin{equation}
 \left.t_{12}G_3^4\right|_{\rm LC}
 =\int\mathrm d^8\theta\,
   \bigl(G_{IJK}\,\theta^t\beta^{IJK}\theta\bigr)^4\, .
\end{equation}
We can therefore use the covariant vertex $G_{ABC}B^{ABC}$ in \eqref{eq:vertexBGH} without introducing a new projector. In particular, \eqref{eq:d7-proj} determines which combination of each three-form and its Hodge dual enters \emph{each} of the four factors. The lift before carrying out the fermion integral is thus
\begin{equation}
\begin{aligned}
 \left.t_{12}G_3^4\right|_{\rm cov}
 &=16\int\mathrm d^8\theta_+\,\bigl(G_{ABC}B^{ABC}\bigr)^4\\
 &=16\int\mathrm d^8\theta_+\,
   \bigl(\mathcal G_{ijk}B^{ijk}
         +3\mathcal G_{abi}B^{abi}\bigr)^4\, .
\end{aligned}
\end{equation}
As for the cubic coupling, the overall factor converts between two tensor normalisations by evaluating them on the same non-vanishing light-cone polarisation.

The second line also shows what is gained by lifting the vertex rather than extending the index ranges of the light-cone answer. For example, a term containing both $\mathcal G_{abi}$ and $\mathcal G_{ijk}$ can contain a product of the tangent and normal volume forms when \eqref{eq:d7-proj} is expanded. Such a product vanishes on the original polarisations, which probe only two tangent and five normal directions, but need not vanish in ten dimensions. Its coefficient is fixed by the same four vertices as the contractions already visible in light-cone gauge. 

To evaluate the integral, we contract the eight spinor indices with the volume form in \eqref{eq:berezin-epsilon} and collect terms according to the number of three-forms with tangent indices. A term with a single $\mathcal G_{abi}$ and three $\mathcal G_{ijk}$ cannot occur: Its two antisymmetric tangent indices have nothing to contract with. The remaining terms give, with the normalisation of \eqref{eq:GammaQ4},
\begin{equation}\label{eq:GammaQ4-cov}
\begin{aligned}
 \left.\Gamma_4\right|_{\rm cov}
 =\frac{1}{12\pi^2}\Bigl[&
    \mathcal G_{ijk}\mathcal G_{lmn}\mathcal G^{ilm}\mathcal G^{jkn}
   -6\,\mathcal G_{ijk}\mathcal G_{abl}\mathcal G^{iab}\mathcal G^{jkl}\\
 &+6\,\mathcal G_{iab}\mathcal G^{i}{}_{cd}
       \mathcal G_{j}{}^{ac}\mathcal G^{jbd}
   -8\,\mathcal G_{ijk}\mathcal G^{i}{}_{bc}
       \mathcal G_{a}{}^{jb}\mathcal G^{akc}
 \Bigr]\, .
\end{aligned}
\end{equation}
The coupling enters \eqref{eq:effective_lagrangian} as $\mathcal E_2(\tau,\bar\tau)\left.\Gamma_4\right|_{\rm cov}$ together with its complex conjugate. Equation~\eqref{eq:GammaQ4-cov} gives the local on-shell vertex of charge four.

\subsection{CP-odd couplings}\label{sec:CP-odd_couplings}

The covariant expressions for $RG_3^2$ and $G_3^4$ contain contributions to both the DBI and the Wess--Zumino action. To distinguish them, we reverse the D3-brane orientation while keeping the ambient orientation and the external fields fixed. Both $\varepsilon_T$ and $\varepsilon_N$ then change sign. Terms containing a single volume form are therefore odd and contribute to the Wess--Zumino action, whereas terms containing their product are even and contribute to the DBI action. 
For $G_3^4$, expanding the projected three-forms in
\eqref{eq:GammaQ4-cov} gives
\begin{equation*}
 \left.\Gamma_4\right|_{\rm cov}
 =\frac{1}{96\pi^2}
  \bigl(\mathcal I_{\rm even}+\mathrm i\,\mathcal I_{\rm odd}\bigr)\, .
\end{equation*}
The subscripts denote parity under reversal of the D3-brane orientation.
The two contractions are
\begin{equation}\label{eq:G4-offshell-even}
\begin{aligned}
 \mathcal I_{\rm even}={}&-G_{ijk}G^{ijk}G_{lmn}G^{lmn}
 +6\,G_{ijk}G^{ijl}G^{kmn}G_{lmn}-4\,G_{ijk}G^{ilm}G^{j}{}_{l}{}^{n}G^{k}{}_{mn}\\
 &+2\,G_{ijk}G^{ijk}G_{abl}G^{abl}-12\,G_{ijk}G^{ijl}G_{ab}{}^{k}G^{ab}{}_{l}
 -16\,G_{ijk}G_{ab}{}^{i}G^{a}{}_{c}{}^{j}G^{bck}\\
 &+3\,G_{abi}G^{abi}G_{cdj}G^{cdj}+6\,G_{abi}G^{ab}{}_{j}G_{cd}{}^{i}G^{cdj}
 -24\,G_{abi}G^{a}{}_{c}{}^{i}G^{b}{}_{d}{}^{j}G^{cd}{}_{j}\\
 &+12\,G_{abi}G^{a}{}_{cj}G^{bdj}G^{c}{}_{d}{}^{i}
 -\varepsilon_T^{abcd}\varepsilon_N^{ijkpqr}G_{pqr}G_{ij}{}^{l}G_{abl}G_{cdk}\\
 &-\frac{4}{3}\,\varepsilon_T^{abde}\varepsilon_N^{ijkpqr}G_{pqr}G_{dei}G_{acj}G_{b}{}^{c}{}_{k}\, ,
\end{aligned}
\end{equation}
and
\begin{equation}\label{eq:G4-offshell-odd}
\begin{aligned}
 \mathcal I_{\rm odd}={}&-\frac{4}{3}\,\varepsilon_N^{ijkpqr}G_{pqr}G_{i}{}^{lm}G_{jl}{}^{n}G_{kmn}
 +2\,\varepsilon_N^{ijkpqr}G_{pqr}G_{ij}{}^{l}G_{abk}G^{ab}{}_{l}\\
 &+\frac{8}{3}\,\varepsilon_N^{ijkpqr}G_{pqr}G_{abi}G^{a}{}_{cj}G^{bc}{}_{k}
 +\varepsilon_T^{abcd}G_{ijk}G^{ijk}G_{abl}G_{cd}{}^{l}\\
 &-6\,\varepsilon_T^{abcd}G_{ijk}G^{ijl}G_{abl}G_{cd}{}^{k}
 -8\,\varepsilon_T^{abde}G_{ijk}G_{de}{}^{i}G_{ac}{}^{j}G_{b}{}^{ck}\\
 &+12\,\varepsilon_T^{abef}G_{efi}G_{acj}G_{b}{}^{dj}G^{c}{}_{d}{}^{i}\, .
\end{aligned}
\end{equation}
They arise from the same projected vertex and hence multiply the same modular function $\mathcal E_2$ before the complex conjugate is added.

\section{Conclusions}\label{sec:conclusions}

In this paper we have derived the protected bosonic couplings of the bulk Type IIB fields to the D3-brane at order $(\alpha')^2$ using the Schwinger proper-time formalism in M-theory. The central object is the one-loop amplitude of the worldvolume modes of an M5-brane wrapped on a two-torus $T^2$, with the fields of compactified eleven-dimensional supergravity as external states. In the limit of vanishing torus volume, we obtain the corresponding D3-brane couplings in light-cone kinematics, with the $\mathrm{SL}(2,\mathbb Z)$ duality of Type~IIB string theory inherited directly from the modular symmetry of $T^2$.

Our main result is the effective Lagrangian presented in \S\ref{sec:D3couplings}, which organises all protected $(\alpha')^2$ interactions according to their $\mathrm{U}(1)_{\mathrm{R}}$ charge. The couplings are expressed in a compact tensorial form in terms of the kinematic structures $t_8$, $t_{10}$, $t_{12}$ and their odd-rank counterparts $t_9$, $t_{11}$, while the full axio-dilaton dependence is captured by regularised non-holomorphic Eisenstein series $\mathcal E_w(\tau,\bar\tau)$ of the appropriate modular weight $w$. In the neutral sector we recover the curvature-squared coupling of \cite{Bachas:1999um}, together with its logarithmic modular anomaly and D-instanton expansion. 

In the charged sectors, the wrapped M5-brane computation determines the weight-one modular coefficient $\mathcal E_1$ of the charge-two interactions involving $G_3$, $F_5$ and $\mathcal P$, and the weight-two coefficient $\mathcal E_2$ of the quartic coupling $G_3^4$. Both follow from the regularised Eisenstein series $\mathcal E_0$ by the modular raising operators in \eqref{eq:defDw}. The M-theory lattice sum thus derives the modular functions previously inferred from duality and D-instanton arguments, with the relations among them taking the form expected from supersymmetry \cite{Green:2000ke}. A distinct contribution arises in the neutral three- and four-field sectors when the vertices insert equal, non-zero numbers of holomorphic and antiholomorphic torus momenta. The resulting terms, collected in $\Gamma_{\rm a}$, have constant coefficients and are separately $\mathrm{SL}(2,\mathbb Z)$ invariant. At fixed Einstein-frame fields they scale as $\tau_2^0$, as appropriate to annulus order, although the calculation does not determine the full annulus amplitude. Finally, lifting the individual vertices before performing the fermionic zero-mode integral yields the covariant on-shell expressions for $RG_3^2$, $(\nabla F_5)G_3^2$ and $G_3^4$, including their CP-odd contributions. This distinction matters: The wrapped loop fixes the modular coefficients, but its light-cone contractions alone cannot distinguish ten-dimensional couplings that agree on the retained polarisations.

A second main result is structural. We have shown that the wrapped M5-brane zero-mode constraint implies a sharp bound on the maximal $\mathrm{U}(1)_{\mathrm{R}}$ charge violation of a protected D3-brane coupling, Eq.~\eqref{eq:MUVD3}. This bound is the natural worldvolume analogue of the familiar bulk bound on maximally $\mathrm{U}(1)_{\mathrm{R}}$-violating interactions \cite{Boels:2012zr,Boels:2013jua, Wang:2015jna,Green:2019rhz}, with the shift in its form tracing directly to the fact that the M5-brane background leaves eight, rather than sixteen, fermionic zero modes. The couplings saturating this bound define a distinguished maximally $\mathrm{U}(1)_{\mathrm{R}}$-violating sector, whose role is expected to be especially rigid from the viewpoint of supersymmetry. In particular, because these interactions lie at the endpoint of the allowed charge range, their coefficients cannot mix with more highly charged protected couplings at the same derivative order. This identifies the MUV sector as the most sharply constrained part of the protected D3-brane effective action and suggests a direct analogue of the simplifications familiar from the bulk Type IIB theory.

An important technical ingredient underlying these results is the explicit computation of the index tensors $t_8,\ldots, t_{12}$ and their torus-index variants. We computed them systematically by adapting the algorithmic strategy of \cite{Peeters:2005tb}: Both sides of the decomposition ansatz are contracted against randomly chosen numerical tensors of the appropriate symmetry type, yielding an overdetermined linear system from which we determine the rational coefficients of the decomposition.

The formalism developed here opens several natural directions. First, the most immediate is to extend the present analysis beyond the purely bosonic sector by incorporating external fermions and studying the full supersymmetric completion of the protected D3-brane action. It would also be very interesting to extend the present analysis beyond the leading low-energy truncation and to determine the next orders in the derivative expansion directly from the same M-theory amplitude. In the bulk sector, it has been demonstrated in \cite{Green:1999pu} that the two-loop four-graviton amplitude of eleven-dimensional supergravity compactified on $T^2$ can be rewritten as an integral over the moduli space of an auxiliary torus, leading to an exact expression for the $D^4R^4$ interaction, i.e., the order $(\alpha')^5$ correction in the Type II expansion. It would be natural to develop the analogous higher-loop worldvolume computation in the M5-brane background in order to access higher-derivative D-brane couplings beyond the $(\alpha')^2$ order considered here.

Secondly, the computation should have an immediate Type~IIA interpretation. In our duality frame, the same wrapped M5-brane describes a D3-brane in Type~IIB and a D4-brane in Type~IIA.
The D-instanton sectors of the former are mapped to worldlines of D-particles bound to the latter, or equivalently to KK excitations of the compactified M5-brane \cite{Bachas:1999um}. In the weakly coupled Type~IIA limit these instanton sectors disappear, leaving the perturbative D4-brane couplings. Thus the Type~IIA D4-brane version of our higher-derivative terms should be obtainable by taking the corresponding limit of the same M-theory amplitude, without an essentially new calculation. It would be interesting to investigate whether these couplings admit a similarly compact representation in terms of supertraces over Lorentz generators as the bulk Type~IIA interactions of \cite{Herderschee:2026ygp}.

The modular dependence of the D3-brane couplings makes them suitable for direct tests of S-duality, in particular in holographic settings where the D3-brane can be treated as a probe. A more immediate application concerns the metastability of anti-D3-branes at the tip of a warped throat \cite{Kachru:2002gs}. In the five-brane description, the metastable state corresponds to a local minimum of the potential for an NS5-brane wrapping a two-sphere inside the three-sphere at the tip. Curvature and flux couplings at order $(\alpha')^2$ can shift this minimum appreciably when the throat is supported by a modest number of flux quanta \cite{Hebecker:2022zme,Schreyer:2022len,Schreyer:2024pml}. This regime is of particular interest in compactifications containing strongly warped throats \cite{Demirtas:2020ffz}, where the D3-tadpole restricts the fluxes available for the uplift. Explicit constructions of candidate de Sitter vacua in this setting have recently been obtained in \cite{McAllister:2024lnt,Compagnin:2026pwm}. In forthcoming work \cite{Compagnin:2027V1}, we will use the couplings derived here and in the companion paper \cite{Compagnin:2026V1} to determine their contribution to the polarisation potential and assess how they modify the range of fluxes for which the metastable minimum persists.

\subsection*{Acknowledgements}
We thank James T. Liu, Ruben Minasian, Raffaele Savelli, Jaroslav Scheinpflug, Congkao Wen, Liam McAllister, Byron Chen and Xi Yin for helpful discussions. The research of AS and FC is supported by NSF grant PHY-2309456.

\subsection*{AI disclosure}
The authors used Codex, GPT-5.6, GPT-6.1, GPT-6.2 and Claude Opus 5.5 for assisted coding and text editing. All code and text have been subsequently edited and verified by the authors who take full responsibility for the published results.

\appendix

\addtocontents{toc}{\protect\setcounter{tocdepth}{1}}

\section{Conventions and useful identities}\label{app:conventions}

In this appendix we collect the gamma-matrix conventions used in the light-cone analysis and record a number of identities that simplify the fermionic zero-mode integrals appearing in the kinematic factors. Our main aim is to make transparent two structural facts that will be used repeatedly in the main text: First, the reduction of fermionic traces to $\mathrm{SO}(8)$ tensor structures, and second, the vanishing of couplings with an unbalanced number of $z$ and $\bar z$ indices.

A basis for Cliff$(9)$, normal to the light-cone gauge, can be taken accordingly by block-decomposing the $16 \times 16$ matrices as \cite{Green:2012oqa}
\begin{equation}\label{eq:defGamma}
    \Gamma^i  =\begin{bmatrix}
        0 & \gamma^i_{a\dot{a}} \\
        \gamma^i_{\dot{b}b} & 0
    \end{bmatrix}\, , \quad i=2,\ldots ,9\; , \qquad \Gamma^{10}  =\begin{bmatrix}
        \mathds{1}_{ab} & 0 \\
        0 & -\mathds{1}_{\dot{a}\dot{b}}
    \end{bmatrix}
\end{equation}
where the $8\times 8$ real matrices are given by 
\begin{equation}
    \begin{split}
        \gamma^2 & = \tau \times \tau \times \tau \hspace{2cm}
        \gamma^3 = 1 \times \sigma_1 \times \tau \\
        \gamma^4 & = 1 \times \sigma_3 \times \tau \hspace{1.9cm}
        \gamma^5 = \sigma_1 \times \tau \times 1 \\
        \gamma^6 & = \sigma_3 \times \tau \times 1 \hspace{1.9cm}
        \gamma^7 = \tau \times 1 \times \sigma_1 \\
        \gamma^8 & = \tau \times 1 \times \sigma_3 \hspace{1.9cm}
        \gamma^9 = 1 \times 1 \times 1 
    \end{split}
\end{equation}
where $\tau = \mathrm{i}\sigma_2$. 
In addition, there is the $\mathrm{SO}(8)$ chirality operator
\begin{equation}
    \Gamma^{10}=\prod_{i=2}^9\Gamma^i = \begin{bmatrix}
            \mathds{1}_8 & 0\\
            0 & -\mathds{1}_8
        \end{bmatrix} \, .
\end{equation}
The $\mathrm{SO}(8)$ $\gamma$-matrices $\gamma^i_{a\dot a}$, $i=2,\dots,9$, satisfy
\begin{equation}
    \gamma^i_{a\dot a}\gamma^j_{\dot a b}
    +\gamma^j_{a\dot a}\gamma^i_{\dot a b}
    =2\delta^{ij}\delta_{ab}\, ,\quad i,j=2,\dots,9
\end{equation}
together with the analogous relation on dotted indices, or in shorthand notation
\begin{equation}
    \gamma^i(\gamma^j)^T+\gamma^j(\gamma^i)^T=2\delta^{ij}\mathds{1}_8\, ,\quad i,j=2,\dots,9\, .
\end{equation}
The $\Gamma$-matrices of $\mathrm{SO}(9)$ then satisfy by definition
\begin{equation}
    \{\Gamma^I, \Gamma^J\} = 2 \delta^{IJ}\, ,\quad I,J=2,\dots,10\, .
\end{equation}
We define the higher-rank gamma matrices by antisymmetrisation
\begin{equation}
\Gamma^{IJ}\equiv \Gamma^{[I}\Gamma^{J]}
    =\frac12[\Gamma^I,\Gamma^J]\; ,
    \qquad
    \Gamma^{IJK}\equiv \Gamma^{[I}\Gamma^J\Gamma^{K]}
    =\frac12\{\Gamma^{IJ},\Gamma^K\}\, .
\end{equation}
and similarly for higher ranks. In the present basis, even-rank $\Gamma$-matrices with indices $2,\cdots,9$ are block diagonal, whereas odd-rank ones are block off-diagonal; each index $10$ exchanges the two.\\
A useful property is obtained by transposition. Since all $\Gamma^I$ are symmetric in the present basis, one has the general identity
\begin{equation}
    \big(\Gamma^{I_1\cdots I_p}\big)^T
    =
    (-1)^{\frac{p(p-1)}{2}}\Gamma^{I_1\cdots I_p}.
\end{equation}
In particular,
\begin{equation}
    (\Gamma^{IJ})^T=-\Gamma^{IJ},
    \qquad
    (\Gamma^{IJK})^T=-\Gamma^{IJK}.
\end{equation}
Thus both rank-two and rank-three antisymmetrised gamma matrices are antisymmetric. At the level of the non-vanishing $8\times 8$ blocks this implies
\begin{equation}
    (\gamma^{ij}_{ab})^T=-\gamma^{ij}_{ab},
    \qquad
    (\gamma^{ij}_{\dot a\dot b})^T=-\gamma^{ij}_{\dot a\dot b},
    \qquad
    (\gamma^{ijk}_{a\dot b})^T=-\gamma^{ijk}_{\dot b a}.
\end{equation}

Since the torus lies along the $9$th and $10$th directions, we define
\begin{equation}
    \Gamma^z\coloneqq \Gamma^9+\mathrm{i}\Gamma^{10},
    \qquad
    \Gamma^{\bar z}\coloneqq \Gamma^9-\mathrm{i}\Gamma^{10}\, .
\end{equation}
Because $\Gamma^9$ is off-diagonal but $\Gamma^{10}$ is diagonal due to \eqref{eq:defGamma}, $\Gamma^z$ and $\Gamma^{\bar z}$ are not purely off-diagonal. Rather, one obtains
\begin{equation}
    \Gamma^z
    =
    \begin{pmatrix}
        \mathrm{i}\,\mathds{1}_8 & \gamma^9_{a\dot a}\\
        \gamma^9_{\dot b b} & -\mathrm{i}\,\mathds{1}_8
    \end{pmatrix}\; ,
    \qquad
    \Gamma^{\bar z}
    =
    \begin{pmatrix}
        -\mathrm{i}\,\mathds{1}_8 & \gamma^9_{a\dot a}\\
        \gamma^9_{\dot b b} & \mathrm{i}\,\mathds{1}_8
    \end{pmatrix}\, .
\end{equation}

The above matrices satisfy the useful identity:
\begin{equation}
    \Gamma^*\Gamma^{zij}\Gamma^* = -D_{i'}^iD_{j'}^j\Gamma^{zi'j'},\quad i,j = 2,3,\dots,9\, ,
\end{equation}
where the $D$-matrices act as $+1$ along tangent directions and $-1$ along normal directions.

\section{Vertex operators for the 11D superparticle}\label{app:VO}

We now review the light-cone vertex operators of the eleven-dimensional superparticle, following \cite{Green:1999by}.\footnote{The corresponding supermembrane vertex operators were derived in \cite{Dasgupta:2000df,Plefka:2000gv}.} We first fix our convention for the graviton wavefunction by expanding the superparticle action to first order in the metric perturbation, and give the corresponding cubic graviton interaction in eleven-dimensional supergravity. We then illustrate how light-cone supersymmetry constrains the fermionic terms in the vertex operators, following \cite{Green:1999by}. The overall normalisation of the Schwinger amplitude is fixed separately in App.~\ref{app:normstramp}.

\subsection{Linearised couplings from the superparticle action}

The discussion of normalisation is most naturally phrased in the first-quantised worldline formalism, where a vertex operator arises from the linear coupling of the particle to a weak background field. This is the direct worldline analogue of the familiar construction in string theory, where integrated vertex operators are obtained by expanding the worldsheet $\sigma$-model in a weak background and reading off the first-order deformation of the worldsheet action, see e.g. \cite{Green:2012oqa}. In both cases the vertex operator is therefore the first-quantised representative of a linearised coupling to a spacetime background field. The main difference is that the worldline analysis is simpler kinematically, since there is only a single proper-time modulus and a single set of worldline fields, whereas in string theory one must also account for the left- and right-moving worldsheet sectors and, in a BRST formulation, the corresponding ghost structure.

For the metric, the bosonic part of the superparticle action \eqref{eq:spaction} should be interpreted as
\begin{equation}
    S_{\mathrm{pp}}[X;g] = \frac12\int \mathrm{d}\tau \, g_{IJ}(X)\dot X^I \dot X^J\, ,
\end{equation}
where $I,J=2,\dots,10$ label the nine directions transverse to the light cone. To extract the graviton vertex operator, one expands the metric around flat space,
\begin{equation}
    g_{IJ}(X)=\delta_{IJ}+\delta g_{IJ}(X)\; ,
    \qquad
    \delta g_{IJ}(X)=\lambda_h\,h_{IJ}\,\mathrm{e}^{-\mathrm{i}k\cdot X}\, ,
\end{equation}
so that the action splits as
\begin{equation}
    S_{\mathrm{pp}} = S_0+\delta S_{\mathrm{pp}}+\mathcal{O}(h^2)\, ,
\end{equation}
with
\begin{equation}
    S_0 = \frac{1}{2}\int \mathrm{d}\tau \,\delta_{IJ}\dot X^I \dot X^J\,  ,\qquad \delta S_{\mathrm{pp}} = \dfrac{\lambda_h}{2}\int \mathrm{d}\tau \,
    h_{IJ}\,\dot X^I \dot X^J \,\mathrm{e}^{-\mathrm{i}k\cdot X(\tau)}\,  .
\end{equation}
The corresponding worldline insertion is obtained from the Euclidean path integral by expanding
\begin{equation}
    \mathrm{e}^{-S_{\mathrm{pp}}} = \mathrm{e}^{-S_0}
    \Bigl(1-\delta S_{\mathrm{pp}}+\mathcal{O}(h^2)\Bigr)\, .
\end{equation}
It follows that the integrated graviton vertex operator is
\begin{equation}
    V_h  = -\delta S_{\mathrm{pp}}
    = -\dfrac{\lambda_h}{2}\int \mathrm{d}\tau \,
    h_{IJ}\,\dot X^I \dot X^J \,\mathrm{e}^{-\mathrm{i}k\cdot X(\tau)}\,  .
\end{equation}
For a specified metric perturbation, the minus sign in the insertion is already included in $V_h=-\delta S_{\rm pp}$. To write its bosonic prefactor as $h_{IJ}\dot X^I\dot X^J$, as in \eqref{eq:UR11D}, we therefore use the convention
\begin{equation}
    \lambda_h=-2 \, .
\end{equation}
For the superparticle, however, this argument determines only the leading bosonic part of the graviton coupling. The full light-cone graviton, gravitino and three-form vertices require the supersymmetric completion of these linearised couplings, so that the resulting operators furnish the correct representation of the linearised eleven-dimensional supergravity multiplet. In practice, one must therefore supplement the bosonic coupling derived above by the appropriate fermionic terms, fixed by supersymmetry and by consistency with the light-cone superparticle formalism as studied in \cite{Green:1999by}.

\subsection{The cubic graviton interaction in eleven dimensions}\label{sec:h3}

The relevant cubic interaction is obtained from the Einstein-Hilbert term in the bosonic eleven-dimensional supergravity action,
\begin{equation}\label{eq:EH-11D}
    S_{\mathrm{EH}} = -\frac{1}{2\kappa_{11}^2} \int \mathrm{d}^{11}x\,\sqrt{-g}\,R\, .
\end{equation}
We use Lorentzian signature in \eqref{eq:EH-11D}, set $\kappa_{11}=1$ and turn off the three-form background. In the metric convention of the preceding subsection we expand
\begin{equation}\label{eq:g-expand}
    g_{\mu\nu} = \eta_{\mu\nu} -  2h_{\mu\nu}\, ,
\end{equation}
where $\mu,\nu=0,\dots,10$, and keep terms up to cubic order in $h_{\mu\nu}$.
It is convenient to use
\begin{equation}\label{eq:EH-GammaGamma}
    \sqrt{-g}\,R
    =
    \sqrt{-g}\,g^{\mu\nu}
    \Big(
        \Gamma^{\rho}{}_{\mu\lambda}\Gamma^{\lambda}{}_{\nu\rho}
        -
        \Gamma^{\rho}{}_{\mu\nu}\Gamma^{\lambda}{}_{\rho\lambda}
    \Big)
    +
    \partial_\mu(\cdots)\, ,
\end{equation}
where the total derivative may be dropped for the local cubic vertex. Expanding
\eqref{eq:EH-GammaGamma} in powers of $h_{\mu\nu}$ requires
\begin{equation}\label{eq:g-inv-expand}
    g^{\mu\nu} = \eta^{\mu\nu} + 2 h^{\mu\nu} + \mathcal O(h^2)\, ,
\end{equation}
and the Christoffel symbols
\begin{equation}\label{eq:Gamma1}
    \Gamma^{(1)\rho}{}_{\mu\nu}
    =
    -\partial_\mu h^{\rho}{}_{\nu}
        -
        \partial_\nu h^{\rho}{}_{\mu}
        +
        \partial^\rho h_{\mu\nu}
    \, ,
\end{equation}
\begin{equation}\label{eq:Gamma2}
    \Gamma^{(2)\rho}{}_{\mu\nu}
    =
    -2\,
    h^{\rho\sigma}
    \Big(
        \partial_\mu h_{\sigma\nu}
        +
        \partial_\nu h_{\sigma\mu}
        -
        \partial_\sigma h_{\mu\nu}
    \Big)\, .
\end{equation}
Substituting these expressions into \eqref{eq:EH-GammaGamma}, the cubic Lagrangian is
\begin{equation}\label{eq:L3-before-gauge}
\begin{split}
    \mathcal L_3
    ={}&
    -\frac{1}{2}
    \Big[
        \bigl(2h^{\mu\nu}-h^\sigma{}_\sigma\eta^{\mu\nu}\bigr)
        \Big(
            \Gamma^{(1)\rho}{}_{\mu\lambda}\Gamma^{(1)\lambda}{}_{\nu\rho}
            -
            \Gamma^{(1)\rho}{}_{\mu\nu}\Gamma^{(1)\lambda}{}_{\rho\lambda}
        \Big)
        \\
        &\qquad\qquad
        +\eta^{\mu\nu}\Bigl(
            2\Gamma^{(1)\rho}{}_{\mu\lambda}\Gamma^{(2)\lambda}{}_{\nu\rho}
            -\Gamma^{(1)\rho}{}_{\mu\nu}\Gamma^{(2)\lambda}{}_{\rho\lambda}
            -\Gamma^{(2)\rho}{}_{\mu\nu}\Gamma^{(1)\lambda}{}_{\rho\lambda}
        \Bigr)
    \Big].
\end{split}
\end{equation}

We impose the light-cone gauge condition
\begin{equation}\label{eq:lc-gauge-h}
    h_{+\mu}=0\, .
\end{equation}
For the following calculation we restrict to external graviton waves whose only
non-zero components are $h_{IJ}$, with $I,J=2,\dots,10$, satisfying
\begin{equation}\label{eq:TT-gauge}
    \partial^I h_{IJ}=0\, ,\qquad h^I{}_I=0\, .
\end{equation}
On these states the cubic Einstein-Hilbert interaction reduces to
\begin{equation}\label{eq:L3-GGK}
    \mathcal L_3^{\mathrm{phys}}
    = h^{KL}\,\partial_K h^{IJ}\,\partial_L h_{IJ}
      -2h^{JL}\,\partial_K h_{IJ}\,\partial_L h^{IK}\, .
\end{equation}
Here we have dropped total derivatives and terms proportional to the free graviton equation of motion.

The on-shell three-graviton amplitude is obtained by substituting three plane waves
\begin{equation}
    h_{IJ}(x) = \sum_{r=1}^{3} h^{(r)}_{IJ}\,\mathrm{e}^{\mathrm{i} k_{r}\cdot x}
\end{equation}
into~\eqref{eq:L3-GGK} and extracting the trilinear part. Each transverse derivative
$\partial_{K}$ contributes a factor $\mathrm{i} k_{K}$ (from the assigned graviton). Summing over all $3!=6$ assignments
$(a,b,c)$ of the three gravitons to the three field positions, the kinematic amplitude (stripped of the overall momentum-conserving delta function) is
\begin{equation}\label{eq:AFT-general}
    \mathcal{A}_{3}^{\mathrm{FT}}
    =
    \sum_{\mathrm{perm}(a,b,c)}
    \Bigl[-k_{bK}k_{cL}\,h_a^{KL}\,(h_b\cdot h_c) +2k_{bK}k_{cL}\,h_a^{JL}\,h_{b\,IJ}\,h_c^{IK} \Bigr]\, ,
\end{equation}
where $(h_{b}\cdot h_{c})\coloneqq h_{b}^{IJ}h_{c\,IJ}$.

We now turn to the worldline computation. Since supersymmetry fixes the relative coefficients inside the graviton, gravitino and three-form vertices, the graviton vertex may be written in the form
\begin{equation}\label{eq:Uh-lambda}
    V_h[h,k]
    =
    \lambda\,U_h[h,k]\,
    \mathrm{e}^{-\mathrm{i}k\cdot X},
\end{equation}
with
\begin{equation}\label{eq:Uh-core}
    U_h[h,k]
    =
    h_{IJ}
    \Bigl(
        p^I p^J
        -2p^I\mathcal R^{JM}k_M
        +2\mathcal R^{IL}\mathcal R^{JM}k_Lk_M
    \Bigr)\, ,
\end{equation}
where $p^I=\dot X^I$ is the transverse momentum operator, $I,J=2,\dots,10$, and
\begin{equation}
    \mathcal R^{IJ}=\frac14\,\Theta\Gamma^{IJ}\Theta
\end{equation}
is the fermion bilinear entering the graviton vertex. The coefficient $\lambda$
has been introduced to test independently the unit normalisation obtained
from the linear metric coupling in the preceding subsection. To this end,
we compare two descriptions of the same three-graviton process. In
\eqref{eq:AFT-general} all three gravitons enter through the cubic
Einstein-Hilbert interaction. In the worldline description one graviton
enters through the vertex operator, while the other two are the incoming
and outgoing one-graviton states.

To compare with the worldline vertex, we evaluate the matrix element of
$V_h[h_2,k_2]$ between one-graviton states,
\begin{equation}\label{eq:A3-def}
    \mathcal A_3^{(\lambda)}
    \coloneqq
    \langle h_1,-k_1 \vert
    V_h[h_2,k_2]
    \vert h_3,k_3\rangle.
\end{equation}
We take the one-graviton state to be
\begin{equation}\label{eq:graviton-state}
    \vert h_r,k_r\rangle
    =
    h^{(r)}_{IJ}\,
    \mathrm{e}^{-\mathrm{i}k_r\cdot X}\,
    \vert IJ\rangle,
\end{equation}
where $\vert IJ\rangle$ denotes the symmetric traceless $\mathrm{SO}(9)$ tensor state.
Here $k_r$ labels the Fourier wave; with $p_I=-\mathrm{i}\partial_I$ its momentum eigenvalue is $-k_{rI}$. We use all-incoming Fourier labels in \eqref{eq:A3-def}.
For the transverse external states selected above, the polarisations and momenta satisfy
\begin{equation}\label{eq:onshell-graviton}
    h^{(r)}_{IJ}=h^{(r)}_{JI}\; ,
    \qquad
    h^{(r)}{}^I{}_I=0\; ,
    \qquad
    k_r^I h^{(r)}_{IJ}=0\; ,
    \qquad
    k_r^2=0\, .
\end{equation}
Acting on momentum eigenstates, the orbital operator $p^I$ simply returns the
transverse momentum,
\begin{equation}\label{eq:p-on-state}
    p^I \vert h_3,k_3\rangle = -k_3^I \vert h_3,k_3\rangle,
\end{equation}
while the plane-wave factor enforces momentum conservation,
\begin{equation}\label{eq:plane-wave-delta}
    \langle h_1,-k_1 \vert
    \mathrm{e}^{-\mathrm{i}k_2\cdot X}
    \vert h_3,k_3\rangle
    =
    (2\pi)^9\delta^{(9)}(k_1+k_2+k_3)\,
    \langle h_1\vert h_3\rangle\, .
\end{equation}

To check the normalisation of the graviton vertex, it suffices to choose
polarisations for which only its bosonic term contributes. We take both
indices of $h_1$ and $h_3$ orthogonal to the scattering momenta and to
the indices of $h_2$. The spin rotations in \eqref{eq:Uh-core} then act
in directions orthogonal to $\vert h_3\rangle$ and hence annihilate it.
The orbital term, by contrast, can be non-zero for complex on-shell
momenta. With the polarisation norm
$\langle h_1\vert h_3\rangle=h_1\cdot h_3$, the worldline matrix
element is
\begin{equation}
    \mathcal A_3^{(\lambda)}
    =\lambda\,h_2^{IJ}k_{3I}k_{3J}(h_1\cdot h_3)\, .
\end{equation}
For the same polarisations, only the first contraction in
\eqref{eq:AFT-general} survives. The two assignments that exchange
$h_1$ and $h_3$ contribute equally, giving
\begin{equation}
    \mathcal A_3^{\rm FT}=2h_2^{IJ}k_{3I}k_{3J}(h_1\cdot h_3)\, .
\end{equation}
The relative factor of two is fixed by the free graviton normalisation.
Since $k_2^+=0$, the incoming and outgoing particles have the same
light-cone momentum $P^+$. Converting the two external states to
relativistic normalisation gives a factor $2P^+$, while converting the
proper-time insertion to light-cone time gives
$\mathrm d\tau=\mathrm d x^+/P^+$. The field-theory amplitude is
therefore to be compared with twice the worldline matrix element:
\begin{equation}
    \mathcal A_3^{\rm FT}=2\mathcal A_3^{(\lambda)}
    \qquad\Longrightarrow\qquad \lambda=1\, .
\end{equation}
This independently confirms the overall coefficient obtained from the
linear metric coupling. The relative coefficients of the fermionic terms
are instead constrained by supersymmetry, as we now discuss.

\subsection{Supersymmetric completion of the vertex operators}

The linear metric coupling fixes the bosonic term in the graviton vertex. We now show how its fermionic terms are related to the gravitino vertex by the light-cone supersymmetry transformations of the superparticle and of the external supergravity wavefunctions \cite{Green:1999by}.

To see this, recall that the free light-cone superparticle carries two sets of supersymmetries. In the notation of \S\ref{sec:sp11D}, the linearly realised half acts as
\begin{equation}\label{eq:lin-susy-worldline-rewrite}
    \delta X^I=0,
    \qquad
    \delta \Theta=\sqrt{p^+}\,\eta,
\end{equation}
while the non-linearly realised half acts as
\begin{equation}\label{eq:nlin-susy-worldline-rewrite}
    \widetilde\delta X^I
    =
    -\frac{2}{\sqrt{p^+}}\,
    \epsilon\,\Gamma^I\Theta,
    \qquad
    \widetilde\delta\Theta
    =
    \frac{\mathrm i}{\sqrt{p^+}}\,
    \dot X^I\Gamma^I\epsilon.
\end{equation}
The light-cone vertex operators are required to furnish a representation of this supersymmetry algebra. Concretely, the graviton vertex must transform into the gravitino vertex under the linear supersymmetries,
\begin{equation}
    \delta V_h = V_\psi(\delta\psi)\, ,
\end{equation}
while the gravitino vertex must transform into the graviton and three-form vertices,
\begin{equation}
    \delta V_\psi
    =
    V_h(\delta h)+V_{C_3}(\delta C_3)\, ,
\end{equation}
and the non-linearly realised supersymmetries fix the $\widetilde\psi_I$-dependent terms in $V_\psi$. More explicitly, $\delta\psi$, $\delta h$, and $\delta C_3$ denote the linearised spacetime supersymmetry variations of the eleven-dimensional supergravity wavefunctions. In this way, supersymmetry determines the relative coefficients inside and between all three vertex operators. These relations hold for the integrated vertices, up to worldline total derivatives and with the longitudinal terms treated as in \cite{Green:1999by}.

Let us illustrate this computation for the transverse graviton polarisation $h_{IJ}$. The most general ansatz compatible with these requirements is
\begin{equation}\label{eq:graviton-ansatz-derivation}
    U_h
    =
    h_{IJ}
    \left(
        a\,\dot X^I\dot X^J
        + b\,\dot X^I\mathcal R^{JM}k_M
        + c\,\mathcal R^{IL}\mathcal R^{JM}k_Lk_M
    \right).
\end{equation}
The bosonic coupling gives $a=1$. To determine $b$ and $c$ in the gravitino wavefunction convention of \eqref{eq:UPsi11D}, we compare the linear variation of $V_h$ with $V_\psi(\delta\psi)$.
Since $\delta X^I=0$, the variation acts only on the fermion bilinears. Using
\begin{equation}
    \delta \mathcal R^{IJ} = \frac14\,
    \delta(\Theta\Gamma^{IJ}\Theta)
    = \frac12\,\sqrt{p^+}\,\eta\Gamma^{IJ}\Theta,
\end{equation}
one obtains
\begin{equation}
\begin{split}
    \delta U_h
    ={}&
    h_{IJ}
    \left[
        b\,\dot X^I\,\delta\mathcal R^{JM}k_M
        + c\,\delta\mathcal R^{IL}\,\mathcal R^{JM}k_Lk_M
        + c\,\mathcal R^{IL}\,\delta\mathcal R^{JM}k_Lk_M
    \right]
    \\
    ={}&
    \sqrt{p^+}\,
    h_{IJ}
    \left[
        \frac{b}{2}\,\dot X^I\,\eta\Gamma^{JM}\Theta\,k_M
        + c\,\eta\Gamma^{IL}\Theta\,\mathcal R^{JM}k_Lk_M
    \right].
\end{split}
\end{equation}
Rearranging the second term using the antisymmetry of $\Gamma^{IJ}$, together with the
on-shell conditions $k^I h_{IJ}=0$ and $h^I{}_I=0$, one finds that the result can be written
in the form
\begin{equation}
    \delta V_h
    = -k_{[L}h_{I]J}\,
    \eta\Gamma^{LI}\sqrt{p^+}\,\Theta\,
    \Bigl( \dfrac{b}{2}\dot X^J +c\mathcal R^{JM}k_M \Bigr)\,
    \mathrm{e}^{-\mathrm{i}k\cdot X}\, .
\end{equation}
Comparing with the term proportional to $\psi_I$ in \eqref{eq:UPsi11D} gives $b=-2$ and $c=2$. A point worth stressing is that the linear supersymmetry variation of the graviton vertex does not, by itself, determine the full gravitino vertex, nor does it fix the overall normalisation of $U_h$. What it determines is the \emph{part} of the gravitino vertex proportional to the wavefunction $\psi_I$, together with the corresponding operator structure on the worldline. The reason is that, in the frame $k^+=0$, the linearly realised supersymmetry acts non-trivially only on the transverse gravitino polarisation $\psi_I$, whereas the companion polarisation $\tilde\psi_I$ enters only through the non-linearly realised supersymmetry.

\section{Normalisation from string amplitudes}\label{app:normstramp}

We now determine the overall normalisation $\mathcal N_\Gamma$ of the M-theory Schwinger representation \eqref{eq:afact} by matching to the known D3-brane two-graviton coupling obtained from string theory \cite{Garousi:1996ad,Garousi:1998fg, Hashimoto:1996kf,Hashimoto:1996bf}. The point is that the Schwinger computation fixes the tensorial structure of the protected amplitudes, but leaves unfixed the universal measure factor multiplying the one-loop worldline integral. Since this factor is independent of the particular external states, it may be determined once and for all by comparing the simplest non-trivial amplitude in the two formalisms. The natural choice is the neutral $R^2$ coupling, for which both the M-theory Schwinger representation and the string theory result are known explicitly \cite{Bachas:1999um}.

More precisely, we compare our M-theory expression for the parity-even two-graviton coupling with the D3-brane curvature-squared term derived by Bachas, Bain and Green in \cite{Bachas:1999um} from the string amplitudes of \cite{Garousi:1996ad,Garousi:1998fg, Hashimoto:1996kf,Hashimoto:1996bf}. Since both computations are background-field computations, the comparison must be performed on the same class of on-shell backgrounds. It is sufficient to work on a D3-brane embedding in a Ricci-flat ambient space, since the overall factor $\mathcal N_\Gamma$ is universal and therefore independent of this choice of background. In this setting, the curvature-squared action simplifies considerably and the comparison becomes completely unambiguous.

On the M-theory side we take the $R^2$ term of \eqref{eq:GammaQ0} with the normalisation $\mathcal{N}_\Gamma$ left unfixed. Its coefficient function $\mathcal{E}_0$, given in \eqref{eq:E0}, starts at weak coupling with the term $\tau_2 \pi / 6$. This term is of order of the disk amplitude and is the only one that can be compared with a tree-level computation in string theory. The Schwinger time computation gives
\begin{equation}\label{eq:Gamma-schwinger-norm}
    \Gamma_{\mathrm{Schwinger}} = \frac{\tau_2}{24576\pi}\, \mathcal N_\Gamma\, t_8\,R^2\, .
\end{equation}
On the string-theory side, the two-graviton disk amplitude with Dirichlet boundary conditions as a curvature-squared term is well known, for example from \cite{Bachas:1999um}. For a D3-brane in a Ricci-flat background, and with the tension and the $(\alpha')^2$ factors stripped off as in \eqref{eq:effective_lagrangian}, the parity-even part of this term reads 
\begin{equation}\label{eq:Gamma-string-norm}
    \Gamma_{\mathrm{string}}
    =
    \frac{\tau_2\pi^2}{48}
    \Bigl[
        -\,R_{\alpha\beta\gamma\delta}^2
        + R_{\alpha\beta cd}^2
        + 2\bigl(\hat R_{\alpha\beta}^2-\hat R_{ab}^2\bigr)
    \Bigr],
\end{equation}
where $\alpha,\beta,\ldots$ denote tangent indices along the D3-brane worldvolume and $a,b,\ldots$ denote normal-bundle indices. Here we use the standard shorthand
\begin{equation}
    \hat R_{\alpha\beta}\coloneqq R^{\gamma}{}_{\alpha\gamma\beta},
    \qquad
    \hat R_{ab}\coloneqq R^{\alpha}{}_{a\alpha b}.
\end{equation}

To compare \eqref{eq:Gamma-schwinger-norm} and \eqref{eq:Gamma-string-norm}, we need the reduction of $t_8R^2$ to the same Ricci-flat background for which
\begin{equation}
    R_{ij} = 0 \implies \hat{R}_{ij} = - R^a{}_{iaj}\, .
\end{equation}

In this background, the full singlet decomposition of the $t_8$ tensor defined in \eqref{eq:t8SO7}, contracted with two Riemann tensors, is given in \eqref{eq:t8R2decomp}.
Up to terms proportional to the ambient Ricci tensor, and after discarding the Gauss--Bonnet density, the curvature-squared structure reduces to \eqref{eq:t8R2-compare}.

The omitted Gauss--Bonnet combination is irrelevant for the present matching for two related reasons. First, at quadratic order it is a total derivative and therefore does not contribute to the elastic two-graviton amplitude. Secondly, in the D-brane effective action its coefficient is fixed to vanish by the Type IIA/K3 argument of \cite{Bachas:1999um}, which uses the BPS mass formula for wrapped D4-branes to set the Gauss--Bonnet ambiguity to zero. We may therefore consistently drop it in the present comparison.

Substituting \eqref{eq:t8R2-compare} into \eqref{eq:Gamma-schwinger-norm} gives
\begin{equation}
    \Gamma_{\mathrm{Schwinger}}
    =
    \frac{\tau_2}{24576\pi}\,
    \mathcal N_\Gamma\,
    32768
    \Bigl[
        R_{\alpha\beta\gamma\delta}^2
        - R_{\alpha\beta cd}^2
        - 2\bigl(\hat R_{\alpha\beta}^2-\hat R_{ab}^2\bigr)
    \Bigr].
\end{equation}
Matching this with \eqref{eq:Gamma-string-norm} then fixes the universal normalisation to be
\begin{equation}\label{eq:Ngamma-final}
    \mathcal N_\Gamma
    =
    -\,\frac{\pi^3}{64}
    =
    -\left(\frac{\pi}{4}\right)^3.
\end{equation}
This is the desired result. It fixes the overall measure factor of the M-theory Schwinger formalism by direct comparison with the known string-theory two-graviton amplitude, and therefore determines the normalisation of all subsequent protected couplings computed in the same framework. Since $\mathcal{N}_\Gamma$ multiplies the measure of the worldline integral and does not depend on the external states, this comparison is the only input from string perturbation theory in our results. The relative coefficients of all other couplings in \S\ref{sec:D3couplings}, the terms of the functions $\mathcal{E}_w$ beyond the order of the disk, including their D-instanton series, and the constant coefficients in $\Gamma_{\rm a}$ are then predictions of the M-theory computation. For the $R^2$ coupling itself, the terms of $\mathcal{E}_0$ beyond the disk agree with \cite{Bachas:1999um}, as discussed in \S\ref{sec:R2}, which provides a check that is independent of the matching performed here.

\section{Double Poisson resummation and Schwinger integral}\label{app:poissonresum}

In this appendix we evaluate the torus lattice sums that appear in the master formula \eqref{eq:afact} by means of a double Poisson resummation, thereby rewriting the Schwinger integral \eqref{eq:ILM} in the dual winding lattice. Since only a small number of such sums enter the examples discussed in the main text, it is convenient to keep the derivation general only up to the point where the resummed Gaussian integral is obtained, and then to record explicitly the cases that will be needed later.

We begin with the lattice sum \eqref{eq:SLMseries} which we can rewrite as
\begin{equation}\label{eq:SLM}
    S_{L,M}(T) \coloneqq \dfrac{\pi^{L+M}}{(v_0\tau_2)^{(L+M)/2}}\mathcal{S}_{L,M}(T)\, ,
\end{equation}
where
\begin{equation}
    \mathcal S_{L,M}(T)
    \coloneqq
    \sum_{(m,n)\in\mathbb Z^2}
    \, z^L\, \bar{z}^M\;
    \mathrm{e}^{-a\,|z|^2}
\end{equation}
in terms of
\begin{equation}
    z \coloneqq m - \tau n\;,\qquad \bar z \coloneqq m -\bar \tau n\; ,
    \qquad
    a\coloneqq \frac{2\pi^2 T}{v_0\tau_2}\, .
\end{equation}
This means that the Schwinger integral we need to compute for every coupling will read
\begin{equation}
    I_{L,M} \coloneqq \dfrac{\pi^{L+M}}{(v_0\tau_2)^{(L+M)/2}}\mathcal{I}_{L,M},
\end{equation}
with
\begin{equation}
    \mathcal{I}_{L,M} \coloneqq \int_0^\infty \mathrm{d}T\,T^{P-N/2-3}\mathcal{S}_{L,M}(T).
\end{equation}
Using the Poisson formula in two dimensions, one finds
\begin{equation}
    \mathcal{S}_{L,M}(T) = \sum_{(\hat m,\hat n)\in\mathbb{Z}^2} \int \mathrm{d}m\mathrm{d}n\,\, z^L\, \bar{z}^M\; \mathrm{e}^{-a |z|^2 + 2\pi \mathrm{i} (\hat m m + \hat n n)}\, .
\end{equation}
It is convenient to define the dual-lattice combination
\begin{equation}
    p \coloneqq \hat n + \tau \hat m\; , \qquad \bar p \coloneqq \hat n + \bar \tau \hat m\, .
\end{equation}
for which
\begin{equation}
    \exp\big[2\pi \mathrm{i} (\hat m m + \hat n n)\big] = \exp\bigg[\dfrac{\pi}{\tau_2}(\bar z p -  z \bar p)\bigg]\, .
\end{equation}

The Jacobian of the change of basis from $(m,n)\to (z,\bar z)$ reads
\begin{equation}
    \mathrm{d}m\,\mathrm{d}n = \dfrac{\mathrm{d}z\,\mathrm{d}\bar z}{|\tau-\bar \tau|} = \dfrac{\,\mathrm{d}z\,\mathrm{d}\bar z}{2\tau_2\, },
\end{equation}
so that the integral we need to evaluate becomes
\begin{equation}
    \dfrac{1}{2\tau_2}\int \,\mathrm{d}z\,\mathrm{d}\bar z\,\exp\bigg[-a|z|^2 + \alpha z +\beta \bar z\bigg]\, ,
\end{equation}
with definitions
\begin{equation}
    \alpha \coloneqq -\dfrac{\pi \bar p}{\tau_2}\;,\qquad \beta \coloneqq \dfrac{\pi p}{\tau_2}\, .
\end{equation}
Completing the square:
\begin{equation}
    -a|z|^2+\alpha z +\beta\bar z = -a\bigg(z-\dfrac{\beta}{a}\bigg)\bigg(\bar z - \dfrac{\alpha}{a}\bigg)+\dfrac{\alpha\beta}{a},
\end{equation}
therefore by shifting $z$ and $\bar z$ in the measure we simplify
\begin{equation}
    \dfrac{\mathrm{e}^{\alpha\beta/a}}{2\tau_2}\int \,\mathrm{d}z \,\mathrm{d}\bar z \mathrm{e}^{-a|z|^2} = \dfrac{\pi}{\tau_2a}\mathrm{e}^{\alpha\beta/a}
\end{equation}

The Gaussian integral may then be generated by differentiation with respect to auxiliary sources,
\begin{equation}
    \mathcal S_{L,M}(T)
    =
    \frac{\pi}{a\tau_2}
    \sum_{(\hat m,\hat n)\in\mathbb Z^2}
    \left.
    \partial_\alpha^L\partial_\beta^M
    \exp\!\left(\frac{\alpha\beta}{a}\right)
    \right|_{\alpha=-\pi\bar p/\tau_2,\;\beta=\pi p/\tau_2}\, ,
\end{equation}
which makes the resummation completely explicit. Since
\begin{equation}
    \frac{\alpha\beta}{a}
    =
    -\,\frac{v_0}{2\tau_2 T}\,|p|^2\, ,
\end{equation}
every resummed series is of the form
\begin{equation}
    \mathcal{S}_{L,M}(T)
    = \sum_{Q}
    s_{L,M}^{(Q)}\,
    T^{-1-L-Q}\!
    \sum_{(\hat m,\hat n)\in\mathbb Z^2}
    p^{\,L-M}|p|^{2Q}
    \exp\!\left(
        -\frac{v_0}{2\tau_2 T}|p|^2
    \right)\, .
\end{equation}
The only cases needed in the main text are
\begin{align}
    \mathcal{S}_{0,0}(T)
    &= \frac{v_0}{2\pi T}
    \sum_{(\hat m,\hat n)\in\mathbb Z^2}
    \exp\!\left(
        -\frac{v_0}{2\tau_2 T}|p|^2
    \right)\, ,\\[0.5em]
    \mathcal{S}_{2,0}(T)
    &= \frac{v_0^3}{8 \pi^3 T^3}
    \sum_{(\hat m,\hat n)\in\mathbb Z^2}
    p^2
    \exp\!\left(
        -\frac{ v_0}{2\tau_2 T}|p|^2
    \right)\, ,\\[0.5em]
    \mathcal{S}_{4,0}(T)
    &= \frac{v_0^5}{32\pi^5 T^5}
    \sum_{(\hat m,\hat n)\in\mathbb Z^2}
    p^4
    \exp\!\left(
        -\frac{ v_0}{2\tau_2 T}|p|^2
    \right)\, ,\\[0.5em]
    \mathcal{S}_{1,1}(T)
    &= \frac{v_0^2}{4 \pi^3 T^2}\sum_{(\hat m,\hat n)\in \mathbb{Z}^2}\left[\tau_2 - \frac{v_0|p|^2}{2T}\right] \exp\!\left(-\frac{ v_0}{2\tau_2 T}|p|^2\right),\\[0.5em]
    \mathcal{S}_{2,2}(T)
    &= \frac{v_0^3}{4\pi^5 T^3}\sum_{(\hat m,\hat n)\in\mathbb Z^2} \left[\tau_2^2-\frac{v_0\tau_2|p|^2}{T} + \frac{v_0^2|p|^4}{8T^2}\right]\exp\!\left(-\frac{ v_0}{2\tau_2 T}|p|^2\right)\,  ,\\[0.5em]
    \mathcal{S}_{3,1}(T)
    &= \frac{v_0^4}{16 \pi^5 T^4}\sum_{(\hat m,\hat n)\in\mathbb{Z}^2} p^2 \left[3\tau_2 - \frac{v_0|p|^2}{2T}\right]\exp\!\left(-\frac{ v_0}{2\tau_2 T}|p|^2\right)\,  .
\end{align}

We now define the regulated Schwinger integrals
\begin{equation}\label{eq:ILM-clean}
    \mathcal{I}_{L,M}(\epsilon)
    \coloneqq
    \int_0^\infty \mathrm dT\,
    T^{P-\frac{N}{2}-3+\epsilon}\,
    \mathcal{S}_{L,M}(T)\, .
\end{equation}
The regulator $\epsilon$ is introduced uniformly, although in practice it is only needed in the neutral case. Using the relation
\begin{equation}\label{eq:PLMN-relation}
    2+\frac{N}{2}+\frac{L+M}{2}-P=0\, ,
\end{equation}
together with
\begin{equation}
    w\coloneqq \frac{M-L}{2}\, ,
\end{equation}
each term at fixed $Q$ in $I_{L,M}$ reduces to an elementary $\Gamma$-function integral. Specifically, we find
\begin{equation}
    \mathcal{I}_{L,M}(\epsilon) = \sum_Q s_{L,M}^{(Q)} \int_0^\infty \mathrm{d}T\,T^{w-Q-2+\epsilon}\sum_{(\hat m,\hat n)\in\mathbb{Z}^2}\exp\!\left(\frac{-v_0}{2\tau_2 T}|p|^2\right) p^{L-M}|p|^{2Q}\, ,
\end{equation}
which for $M\neq L$ or $M=L=0$ evaluates\footnote{We treat the case $M=L>0$ below.} to 
\begin{equation}
    \hspace*{-.4cm} \mathcal{I}_{L,M}(\epsilon) = \sum_{Q}s_{L,M}^{(Q)}\frac{\Gamma(1+Q-w-\epsilon)}{\Gamma(1-\epsilon+|w|)}\bigg(\frac{v_0}{2\tau_2}\bigg)^{w-Q}\left(\dfrac{v_0}{2\pi}\right)^{-1} \left[2 \left(\dfrac{v_0}{2\pi}\right)^\epsilon E^*_{w}(1-\epsilon, \tau,\bar \tau)\right].\hspace*{-.3cm}
\end{equation}
Note the additional gamma function in the denominator: Making use of \eqref{eq:eisser_comp} we reconstructed the completed modular function $E^*(s,\tau,\bar \tau)$.

After removing the isolated zero-winding term $(\hat m,\hat n)=(0,0)$, which is the local ultraviolet contribution discussed in the main text, the remaining lattice sum is recognised as the completed Eisenstein series of weight $w$; for $L>M$ the weight is negative and the result is the complex conjugate of the positive weight function evaluated at $s=1-\epsilon$. In the present paper we only need the resulting finite combinations, which are most conveniently expressed in terms of the regularised functions $\mathcal E_w(\tau,\bar\tau)$ introduced in \eqref{eq:curlyE}. For the weights relevant to the present computation, we obtain
\begin{align}
    I_{0,0}(\epsilon) &=
        -\frac{1}{\epsilon}
        +\frac{\pi}{3}\tau_2
        +2\mathcal D_0
        +\gamma_E-\log 2
        -\log(\tau_2 v_0)
        +\mathcal O(\epsilon)\, ,\\[0.5em]
    {I}_{2,0}
    &=
    \overline{\mathcal{E}_1(\tau,\bar \tau)}\, ,\\[0.5em]
    {I}_{4,0}
    &=
    \frac{1}{2}\overline{\mathcal{E}_2(\tau,\bar \tau)}\, ,\\[0.5em]
    {I}_{3,1}
    &=
    \frac{1}{2}\overline{\mathcal{E}_1(\tau,\bar \tau)}\, .
\end{align}

A few remarks are in order. First, the simple pole appears only in ${I}_{0,0}$. This is expected: The completed Eisenstein series \eqref{eq:eisser_comp} has a simple pole at $s=1$ only in the neutral sector, and in the present language this is the contribution associated with the zero-weight coefficient $\theta_0(\epsilon)$. Secondly, for $|w|>0$ the corresponding completed series is regular at $s=1$, so no pole is generated. Finally, the subtraction of the $(\hat m,\hat n)=(0,0)$ term is not an ad hoc manipulation: It isolates the purely local ultraviolet contribution of the resummed Schwinger integral, which is treated separately in the main text and, in the examples of interest, either drops out or is absorbed into the local counterterm $C_{\mathcal O_w}$.

It remains to evaluate $I_{1,1}$ and $I_{2,2}$. Like $I_{0,0}$, these
moments have weight zero, but the conjugate pairs of torus momenta
introduce the polynomials in the winding sum displayed above.
Each factor can be obtained by differentiating the original momentum
Gaussian with respect to proper time: 
\begin{equation}
    \partial_T e^{-2T p_zp_{\bar z}}=-2p_zp_{\bar z}e^{-2T p_zp_{\bar z}}\,.
\end{equation}
Thus both moments follow from the same lattice sum $S_{0,0}(T)$.
As above, we remove its zero-winding contribution and define
\begin{equation}
     F(T)  \coloneqq  S_{0,0}(T)-\frac{v_0}{2\pi T}\, .
\end{equation}
At small $T$ all non-zero windings are exponentially suppressed, so $F(0)=0$.
At large $T$ only the zero \emph{momentum} state survives in $S_{0,0}$,
so $F(\infty)=1$. These same limits give $TF'(T)\to0$ at both ends.

For $I_{1,1}$ the proper-time measure is $\mathrm dT$, while for $I_{2,2}$
it is $T\,\mathrm dT$. Differentiating once or twice as above gives
convergent integrals after the winding subtraction:
\begin{equation}
\begin{split}
\label{eq:appD-positive-diagonal}
    I_{1,1}&=-\frac12\int_0^\infty F'(T)\,\mathrm dT
          =-\frac12\big[F(T)\big]_0^\infty=-\frac12\, ,\\
    I_{2,2}&=\frac14\int_0^\infty T F''(T)\,\mathrm dT
          =\frac14\big[TF'(T)-F(T)\big]_0^\infty=-\frac14\,  .
\end{split}
\end{equation}
The constants depend only on the two endpoint values, not on the shape
of the torus. This also explains why setting $\epsilon=0$ at fixed winding
gives the wrong answer: Every non-zero winding term vanishes at the upper
endpoint, whereas their sum tends to one.

We also make the following observation: Since the integrals $I_{1,1}$ and $I_{2,2}$ contain, respectively, one and two powers of $p_zp_{\bar z}$, these insertions supply a factor of the regulator. Therefore, only the residue of the simple pole of the neutral lattice sum survives. Equivalently, 
\begin{equation}\label{eq:relI11I22E0}
    I_{1,1}=2I_{2,2}=-\Delta_\tau\mathcal E_0 = -\frac{1}{2}\, ,
\end{equation}
where
\begin{equation}
    \Delta_\tau
    = 4\,\bar{D}_1 D_0
    = 4\,D_{-1}\bar{D}_0
    = 4\tau_2^2\,\partial_\tau\partial_{\bar{\tau}}\, ,
\end{equation}
and thus annihilates the harmonic term $\log|\eta(\tau)|^4$ and maps $-\frac12\log\tau_2$ to $\frac12$.
Since $\mathcal{E}_1 = 2D_0\mathcal{E}_0$, it follows from \eqref{eq:relI11I22E0} that
\begin{equation}\label{eq:nnE0E1}
    \Delta_\tau\mathcal{E}_0 = 2\bar{D}_1\mathcal{E}_1 = \frac{1}{2}\, .
\end{equation}
To see how this is consistent with the lowering relation \eqref{eq:raiselower} at $s=1$, we must take the limit before discarding the pole of the neutral Eisenstein series.
Setting $w=1$ and $s=1-\epsilon$ in \eqref{eq:raiselower}, we find
\begin{equation}
\begin{split}
    2\bar{D}_1 E_1^*(1-\epsilon,\tau,\bar{\tau})
    &= -(1-\epsilon)\epsilon\,E_0^*(1-\epsilon,\tau,\bar{\tau}) \\[0.5em]
    &= -(1-\epsilon)\epsilon
       \left[-\frac{1}{2\epsilon}+\mathcal{O}(1)\right]\\[0.5em]
    & = \frac{1}{2}+\mathcal{O}(\epsilon)\, .
\end{split}
\end{equation}
Since $E_1^*$ is regular at $s=1$ and
$\mathcal{E}_1=2D_0\mathcal{E}_0$, this gives \eqref{eq:nnE0E1}.
The constant is therefore fixed by the residue of the neutral series
and is unaffected by an additive constant in $\mathcal{E}_0$.
Thus, within the wrapped M5-brane calculation, the finite values of $I_{1,1}$ and $I_{2,2}$ are determined by the same residue that gives rise to the logarithmic term in $\mathcal E_0$. In particular, they are insensitive to an additive constant in $\mathcal E_0$ and receive no D-instanton contributions.

\section{Light-cone tensor decompositions}\label{app:decompLC} 

\subsection{The algorithm}\label{app:algorithm}

The strategy we use is a finite-dimensional algebraic version of the tensor-integration methods used in related higher-dimensional superspace computations, see for example \cite{Peeters:2005tb}. One first constructs a complete ansatz for the allowed $\mathrm{SO}(2)\times\mathrm{SO}(5)$-invariant tensor structures. The unknown coefficients in this ansatz are then fixed by evaluating both sides on sufficiently many test tensors with the required symmetry properties. This converts the tensor identity into an overdetermined linear system, from which we reconstruct the rational coefficients of the decomposition. The use of exact arithmetic is important, since the final decompositions contain small rational coefficients and many cancellations that would be obscured in a purely floating-point computation.

We now describe the procedure in more detail. The tensors $t_N$ defined in \eqref{eq:defTtensor} are built from four fermion bilinears. Schematically, each such tensor can be written as
\begin{equation}
    t_N(X_1,\ldots,X_4)
    =
    \varepsilon_{a_1\cdots a_8}
    (M_1\cdot X_1)_{a_1a_2}
    (M_2\cdot X_2)_{a_3a_4}
    (M_3\cdot X_3)_{a_5a_6}
    (M_4\cdot X_4)_{a_7a_8}\, .
\end{equation}
Here $X_k$ denotes an antisymmetric tensor argument of the appropriate rank, while $M_k$ is the corresponding projected gamma-matrix block. The integer $N$ is the total number of vector indices carried by the four slots. For example, $t_8$ contains four rank-two slots, $t_{10}$ contains two rank-two and two rank-three slots, and $t_{12}$ contains four rank-three slots, recall \eqref{eq:t8full}, \eqref{eq:t10full} and \eqref{eq:t12full}.

For each tensor under consideration, we generate a basis of candidate invariant contractions. For even total rank this basis is built from products of $\delta_{ij}$ and $D_{ij}$, and, for the variants with torus indices, products with one factor $i\epsilon_{ij}$ of the tangent directions. For parity-odd structures, such as those associated with $t_9$ and $t_{11}$, one also includes $\varepsilon_{i_1\cdots i_n}$. The basis is then reduced by imposing the intrinsic antisymmetries of the slots, the exchange symmetries among identical slots, and the selection rule that tensors with an unbalanced number of $z$ and $\bar z$ indices vanish. The result is a finite list of candidate singlets,
\begin{equation}
    f_1,\ldots,f_{\mathcal N},
\end{equation}
and the desired decomposition is written as
\begin{equation}
    t_N
    =
    \frac{1}{\Lambda}
    \sum_{r=1}^{\mathcal N} c_r\, f_r,
    \qquad
    c_r\in\mathbb Z\, .
\end{equation}
Here $\Lambda$ is a common integer denominator chosen so that the coefficients $c_r$ are integral.

For each slot we choose a random integer-valued antisymmetric tensor with the index symmetries of $X_k$. Evaluating both sides of the decomposition on these tensors gives a linear constraint on the coefficients $c_r$. For complex torus components, the explicit factors of $\mathrm i$ are included in the basis tensors. Repeating this procedure for sufficiently many independent configurations gives an overdetermined linear system from which we reconstruct the rational coefficients.

Several checks are built into the computation. First, the rank of the coefficient matrix is required to equal the dimension of the reduced invariant basis, ensuring that the test tensors distinguish all candidate singlets. Secondly, the solution is verified on additional random integer-valued tensors that were not used in constructing the system. Thirdly, tensors related by complex conjugation, for example by exchanging $z\leftrightarrow \bar z$, are checked to give conjugate decompositions. Finally, tensor structures that are predicted to vanish by the $z,\bar z$ selection rule are evaluated directly and found to vanish identically.

The resulting decompositions are much sparser than the size of the invariant basis would suggest. This sparseness is a useful consistency check: It reflects the strong algebraic restrictions imposed by the M5-brane projector, the fermionic zero-mode saturation, and the nilpotency of the complex torus gamma matrices. In particular, configurations in which the holomorphic and anti-holomorphic torus indices are not globally balanced vanish, in agreement with the selection rule derived in \S\ref{sec:MUV}. The non-vanishing decompositions are the kinematic input for the effective action in \S\ref{sec:D3couplings}.

\subsection{Explicit light-cone tensor decompositions}\label{app:kinematic-decompositions}

The Schwinger calculation determines the contractions in \eqref{eq:GammaQ0}--\eqref{eq:GammaQ4} only on the external states of the light-cone calculation. For each t-tensor $t_N$ we choose a basis of contractions independently. The choice is arbitrary, but the value of the tensor on these states is not. The choices do not specify a common non-linear basis: Using the full field equations to eliminate a Ricci tensor in an $R^2$ term, for example, also shifts couplings of the curvature to two three-forms.

We give the contractions without their coefficients in the action, which are those of \eqref{eq:GammaQ0}-\eqref{eq:GammaQ4}. As before, Greek indices are tangent and Latin indices are normal, with volume forms normalised as $\epsilon_{23} = \epsilon_{45678} = +1$. The final $9$ in $F_5$ is fixed and not summed. For the MUV couplings, we have checked that each representation equals the fermion trace on the eight zero-modes for arbitrary polarisations and momenta along these directions, without field equations or momentum conservation. For $RG_3^2$ and $G_3^4$, the corresponding ten-dimensional on-shell contractions are given in \S\ref{sec:covariant_MUV}. Gauge fixing in the light-cone states reproduces the decompositions given below up to field equations and worldvolume total derivatives, and, for the couplings with a curvature tensor, up to terms linear in the Ricci tensor.

The tangent and normal indices are real, but the torus components are taken in the complex basis $\Gamma^{z,\bar z}=\Gamma^9\pm\mathrm i\Gamma^{10}$ of \eqref{eq:gammaz}. In a $z,\bar z$ pair the part antisymmetric in $9,10$ thus carries a factor of $\mathrm i$. The M5 projection \eqref{eq:M5-projectorLC} relates the orientation of the $9,10$ plane to that of the $2,3$ plane, giving rise to $\mathrm i\epsilon^{\alpha\beta}$. For example, one term inside the brackets in \eqref{eq:lc-fields-1} is
\begin{equation}
  4\mathrm i\,\epsilon^{\alpha\beta}
  (\partial_a G_{\alpha bc})(\partial^a\bar G_{\beta}{}^{bc})
  =-8\,\epsilon^{\alpha\beta}
  (\partial_a F_{\alpha bc})(\partial^a H_{\beta}{}^{bc})\,,
\end{equation}
where we used $G_3=(F_3-\tau H_3)/\sqrt{\tau_2}$ at constant $\tau$. Antisymmetry removes both the $F_3F_3$ and the $H_3H_3$ terms, leaving a real coupling between the RR and NSNS three-forms. Neutral contractions are real or occur in conjugate pairs; the charged sectors enter the action together with their complex conjugates as in \eqref{eq:effective_lagrangian}.
The factor $\mathrm i\epsilon^{\alpha\beta}$ alone does not distinguish the DBI and WZ sectors: it is the behaviour of the full contraction under reversal of the brane orientation that matters. For example, the $R F_3 H_3$ term in \eqref{eq:lc-fields-8} changes sign and contributes to the CP-odd WZ action, whereas the $(\partial F_5)F_3 H_3$ term in \eqref{eq:lc-fields-10} also contains the normal volume tensor and is CP-even, contributing to the DBI action. The terms with $\mathrm{i}\epsilon^{\alpha\beta}$ in the couplings $|\nabla G_3|^2, |\nabla \mathcal{P}|^2, \mathcal{P}^2\nabla\overline{\mathcal{P}}$ and $\mathcal{P}G_3\nabla \overline{G}_3$ are of a different kind. 
When the neutral and charge-two contributions are combined using $\mathcal E_1=2D_0\mathcal E_0$, the corresponding light-cone terms combine into a worldvolume total derivative. This cancellation concerns the restricted expressions; it does not exclude a ten-dimensional mixed RR--NSNS coupling.

\subsection{Neutral sector: \texorpdfstring{$Q_{\mathrm{IIB}}=0$}{Q=0}}

\noindent We begin the neutral sector of \eqref{eq:GammaQ0} with the curvature contraction whose two-graviton reduction is given in \eqref{eq:t8R2-compare}.
\begin{equation}
\begin{split}
 &t_{8}\,R^2 = 8192\,\bigl[
-5R_{\alpha \beta}{}^{\alpha \beta}\,R_{\gamma \delta}{}^{\gamma \delta}
-8R_{\alpha \beta}{}^{\alpha \beta}\,R_{\gamma a}{}^{\gamma a}
-2R_{\alpha \beta}{}^{\alpha \beta}\,R_{a b}{}^{a b}
+24R_{\alpha \beta}{}^{\alpha}{}_{\gamma}\,R^{\beta}{}_{\delta}{}^{\gamma \delta}\\
 &\quad{}
+16R_{\alpha \beta}{}^{\alpha}{}_{\gamma}\,R^{\beta}{}_{a}{}^{\gamma a}
-16R_{\alpha \beta}{}^{\alpha}{}_{a}\,R^{\beta}{}_{\gamma}{}^{\gamma a}
-10R_{\alpha \beta \gamma \delta}\,R^{\alpha \beta \gamma \delta}
+12R_{\alpha \beta \gamma \delta}\,R^{\alpha \gamma \beta \delta}\\
 &\quad{}
-16R_{\alpha \beta \gamma a}\,R^{\alpha \beta \gamma a}
+16R_{\alpha \beta \gamma a}\,R^{\alpha \gamma \beta a}
-4R_{\alpha \beta a b}\,R^{\alpha \beta a b}
-R_{a b}{}^{a b}\,R_{c d}{}^{c d}
+8R_{a b}{}^{a}{}_{c}\,R^{b}{}_{d}{}^{c d}\\
 &\quad{}
-2R_{a b c d}\,R^{a b c d}
+4R_{a b c d}\,R^{a c b d}\bigr]\,.\label{eq:appE-t8R2}
\end{split}
\end{equation}

\noindent The first of the four $|\nabla G_3|^2$ contractions places both torus indices on $\beta$ bilinears in the three-form vertices \eqref{eq:UG3}.
\begin{equation}
\begin{split}
 &t_{10,\beta \beta}^{z \bar z}\,|\nabla G_3|^2 = 8192\,\bigl[
-2\partial_{\alpha}G^{\alpha}{}_{\beta a}\,\partial_{b}\bar G^{\beta a b}
+6\partial_{\alpha}G^{\alpha}{}_{\beta a}\,\partial_{\gamma}\bar G^{\beta \gamma a}
+8\partial_{\alpha}G_{\beta \gamma a}\,\partial^{\alpha}\bar G^{\beta \gamma a}\\
 &\quad{}
-8\partial_{\alpha}G_{\beta \gamma a}\,\partial^{\beta}\bar G^{\alpha \gamma a}
-2\partial_{a}G_{\alpha}{}^{a}{}_{b}\,\partial_{c}\bar G^{\alpha b c}
-4\partial_{a}G_{\alpha b c}\,\partial^{a}\bar G^{\alpha b c}
+8\partial_{a}G_{\alpha b c}\,\partial^{b}\bar G^{\alpha a c} \\
 &\quad{}
-2\partial_{a}G_{\alpha}{}^{a}{}_{b}\,\partial_{\beta}\bar G^{\alpha \beta b}
-\mathrm i\,\partial_{\alpha}G^{\alpha}{}_{\beta a}\,\partial^{\beta}\bar G_{\gamma \delta}{}^{a}\,\epsilon^{\gamma \delta}
+2\mathrm i\,\partial_{\alpha}G^{\alpha}{}_{\beta a}\,\partial_{\gamma}\bar G^{\beta}{}_{\delta}{}^{a}\,\epsilon^{\gamma \delta} \\
 &\quad{}
-2\mathrm i\,\partial_{\alpha}G^{\alpha}{}_{a b}\,\partial^{a}\bar G_{\beta \gamma}{}^{b}\,\epsilon^{\beta \gamma}
-2\mathrm i\,\partial_{\alpha}G_{\beta \gamma a}\,\partial_{b}\bar G^{\beta a b}\,\epsilon^{\alpha \gamma}
-4\mathrm i\,\partial_{\alpha}G_{\beta \gamma a}\,\partial^{\alpha}\bar G^{\beta}{}_{\delta}{}^{a}\,\epsilon^{\gamma \delta} \\
 &\quad{}
+4\mathrm i\,\partial_{\alpha}G_{\beta \gamma a}\,\partial^{\beta}\bar G^{\alpha}{}_{\delta}{}^{a}\,\epsilon^{\gamma \delta}
+2\mathrm i\,\partial_{\alpha}G_{\beta \gamma a}\,\partial_{\delta}\bar G^{\beta \delta a}\,\epsilon^{\alpha \gamma}
+4\mathrm i\,\partial_{\alpha}G_{\beta a b}\,\partial^{a}\bar G^{\alpha}{}_{\gamma}{}^{b}\,\epsilon^{\beta \gamma} \\
 &\quad{}
+2\mathrm i\,\partial_{a}G_{\alpha}{}^{a}{}_{b}\,\partial_{c}\bar G_{\beta}{}^{b c}\,\epsilon^{\alpha \beta}
+4\mathrm i\,\partial_{a}G_{\alpha b c}\,\partial^{a}\bar G_{\beta}{}^{b c}\,\epsilon^{\alpha \beta}
-8\mathrm i\,\partial_{a}G_{\alpha b c}\,\partial^{b}\bar G_{\beta}{}^{a c}\,\epsilon^{\alpha \beta} \\
 &\quad{}
+4\mathrm i\,\partial_{a}G_{\alpha \beta b}\,\partial^{a}\bar G^{\alpha}{}_{\gamma}{}^{b}\,\epsilon^{\beta \gamma}
-4\mathrm i\,\partial_{a}G_{\alpha \beta b}\,\partial^{b}\bar G^{\alpha}{}_{\gamma}{}^{a}\,\epsilon^{\beta \gamma}
-\mathrm i\,\partial_{a}G_{\alpha}{}^{a}{}_{b}\,\partial^{\alpha}\bar G_{\beta \gamma}{}^{b}\,\epsilon^{\beta \gamma} \\
 &\quad{}
-2\mathrm i\,\partial_{a}G_{\alpha}{}^{a}{}_{b}\,\partial_{\beta}\bar G^{\alpha}{}_{\gamma}{}^{b}\,\epsilon^{\beta \gamma}
+2\mathrm i\,\partial_{a}G_{\alpha}{}^{a}{}_{b}\,\partial_{\beta}\bar G^{\beta}{}_{\gamma}{}^{b}\,\epsilon^{\alpha \gamma}\bigr]\,.\label{eq:lc-fields-1}
\end{split}
\end{equation}

\noindent In the first mixed contraction, $\bar z$ lies on the $\alpha$ bilinear and $z$ on the $\beta$ bilinear.
\begin{equation}
\begin{split}
 &t_{10,\alpha \beta}^{\bar z z}\,|\nabla G_3|^2 = 24576\,\bigl[
2\partial_{\alpha}G^{\alpha}{}_{\beta a}\,\partial_{\gamma}\bar G^{\beta \gamma a}
+4\partial_{\alpha}G_{\beta \gamma a}\,\partial^{\beta}\bar G^{\alpha \gamma a}
-2\partial_{a}G_{\alpha b c}\,\partial^{\alpha}\bar G^{a b c} \\
 &\quad{}
-2\partial_{a}G_{\alpha}{}^{a}{}_{b}\,\partial_{\beta}\bar G^{\alpha \beta b}
+\mathrm i\,\partial_{\alpha}G^{\alpha}{}_{\beta a}\,\partial^{\beta}\bar G_{\gamma \delta}{}^{a}\,\epsilon^{\gamma \delta}
-4\mathrm i\,\partial_{\alpha}G^{\alpha}{}_{\beta a}\,\partial_{\gamma}\bar G^{\beta}{}_{\delta}{}^{a}\,\epsilon^{\gamma \delta} \\
 &\quad{}
+2\mathrm i\,\partial_{\alpha}G^{\alpha}{}_{a b}\,\partial_{\beta}\bar G_{\gamma}{}^{a b}\,\epsilon^{\beta \gamma}
-4\mathrm i\,\partial_{\alpha}G_{\beta \gamma a}\,\partial^{\alpha}\bar G^{\beta}{}_{\delta}{}^{a}\,\epsilon^{\gamma \delta}
+4\mathrm i\,\partial_{\alpha}G_{\beta \gamma a}\,\partial^{\beta}\bar G^{\alpha}{}_{\delta}{}^{a}\,\epsilon^{\gamma \delta} \\
 &\quad{}
-4\mathrm i\,\partial_{\alpha}G_{\beta \gamma a}\,\partial_{\delta}\bar G^{\alpha \beta a}\,\epsilon^{\gamma \delta}
-2\mathrm i\,\partial_{\alpha}G_{\beta a b}\,\partial^{\alpha}\bar G_{\gamma}{}^{a b}\,\epsilon^{\beta \gamma}
+2\mathrm i\,\partial_{\alpha}G_{\beta a b}\,\partial_{\gamma}\bar G^{\alpha a b}\,\epsilon^{\beta \gamma} \\
 &\quad{}
+2\mathrm i\,\partial_{a}G_{\alpha b c}\,\partial_{\beta}\bar G^{a b c}\,\epsilon^{\alpha \beta}
-4\mathrm i\,\partial_{a}G_{\alpha \beta b}\,\partial^{\alpha}\bar G_{\gamma}{}^{a b}\,\epsilon^{\beta \gamma}
+4\mathrm i\,\partial_{a}G_{\alpha \beta b}\,\partial_{\gamma}\bar G^{\alpha a b}\,\epsilon^{\beta \gamma} \\
 &\quad{}
-\mathrm i\,\partial_{a}G_{\alpha}{}^{a}{}_{b}\,\partial^{\alpha}\bar G_{\beta \gamma}{}^{b}\,\epsilon^{\beta \gamma}\bigr]\,.\label{eq:lc-fields-2}
\end{split}
\end{equation}

\noindent Interchanging the two torus assignments gives the second mixed contraction.
\begin{equation}
\begin{split}
 &t_{10,\alpha \beta}^{z \bar z}\,|\nabla G_3|^2 = 24576\,\bigl[
-2\partial_{\alpha}G^{\alpha}{}_{\beta a}\,\partial_{b}\bar G^{\beta a b}
+2\partial_{\alpha}G^{\alpha}{}_{\beta a}\,\partial_{\gamma}\bar G^{\beta \gamma a} \\
 &\quad{}
+4\partial_{\alpha}G_{\beta \gamma a}\,\partial^{\beta}\bar G^{\alpha \gamma a} 
-2\partial_{\alpha}G_{a b c}\,\partial^{a}\bar G^{\alpha b c}
-\mathrm i\,\partial_{\alpha}G_{\beta \gamma a}\,\partial_{b}\bar G^{\alpha a b}\,\epsilon^{\beta \gamma}\\
&\quad{}
-4\mathrm i\,\partial_{\alpha}G_{\beta \gamma a}\,\partial^{\alpha}\bar G^{\beta}{}_{\delta}{}^{a}\,\epsilon^{\gamma \delta} 
+4\mathrm i\,\partial_{\alpha}G_{\beta \gamma a}\,\partial^{\beta}\bar G^{\alpha}{}_{\delta}{}^{a}\,\epsilon^{\gamma \delta} \\
 &\quad{}
-4\mathrm i\,\partial_{\alpha}G_{\beta \gamma a}\,\partial^{\beta}\bar G^{\gamma}{}_{\delta}{}^{a}\,\epsilon^{\alpha \delta}
+\mathrm i\,\partial_{\alpha}G_{\beta \gamma a}\,\partial_{\delta}\bar G^{\alpha \delta a}\,\epsilon^{\beta \gamma}
-4\mathrm i\,\partial_{\alpha}G_{\beta \gamma a}\,\partial_{\delta}\bar G^{\beta \delta a}\,\epsilon^{\alpha \gamma} \\
 &\quad{}
-2\mathrm i\,\partial_{\alpha}G_{\beta a b}\,\partial^{\alpha}\bar G_{\gamma}{}^{a b}\,\epsilon^{\beta \gamma}
+2\mathrm i\,\partial_{\alpha}G_{\beta a b}\,\partial^{\beta}\bar G_{\gamma}{}^{a b}\,\epsilon^{\alpha \gamma}
-2\mathrm i\,\partial_{\alpha}G_{\beta a b}\,\partial_{\gamma}\bar G^{\gamma a b}\,\epsilon^{\alpha \beta} \\
 &\quad{}
-4\mathrm i\,\partial_{\alpha}G_{\beta a b}\,\partial^{a}\bar G^{\alpha}{}_{\gamma}{}^{b}\,\epsilon^{\beta \gamma}
+4\mathrm i\,\partial_{\alpha}G_{\beta a b}\,\partial^{a}\bar G^{\beta}{}_{\gamma}{}^{b}\,\epsilon^{\alpha \gamma}
+2\mathrm i\,\partial_{\alpha}G_{a b c}\,\partial^{a}\bar G_{\beta}{}^{b c}\,\epsilon^{\alpha \beta}\bigr]\,.\label{eq:lc-fields-3}
\end{split}
\end{equation}

\noindent The fourth contraction has both torus indices on $\alpha$ bilinears, completing the combination in \eqref{eq:GammaQ0}.
\begin{equation}
\begin{split}
 t_{10,\alpha \alpha}^{z \bar z}\,|\nabla G_3|^2 = & 24576\,\bigl[
3\partial_{\alpha}G_{\beta \gamma a}\,\partial^{\alpha}\bar G^{\beta \gamma a}
-\partial_{\alpha}G_{a b c}\,\partial^{\alpha}\bar G^{a b c}
\\
 &\quad{}
-3\mathrm i\,\partial_{\alpha}G_{\beta \gamma a}\,\partial_{\delta}\bar G^{\beta \gamma a}\,\epsilon^{\alpha \delta}
+\mathrm i\,\partial_{\alpha}G_{a b c}\,\partial_{\beta}\bar G^{a b c}\,\epsilon^{\alpha \beta}\bigr]\,.\label{eq:lc-fields-4}
\end{split}
\end{equation}

\noindent Two differentiated five-form insertions from \eqref{eq:UF5} give a $t_{10}$ contraction without torus indices on the bilinears.
\begin{align}
 &t_{10}\,(\nabla F_5)^2 = 12288\,\bigl[
27\partial_{\alpha}F^{\alpha}{}_{\beta a b 9}\,\partial_{\gamma}F^{\beta \gamma a b}{}_{9}
+27\partial_{\alpha}F_{\beta \gamma a b 9}\,\partial^{\alpha}F^{\beta \gamma a b}{}_{9}
-27\partial_{\alpha}F_{\beta \gamma a b 9}\,\partial^{\beta}F^{\alpha \gamma a b}{}_{9}\nonumber\\
 &\quad{}
-\partial_{\alpha}F_{\beta a b c 9}\,\partial^{\alpha}F^{\beta a b c}{}_{9}
+\partial_{\alpha}F_{\beta a b c 9}\,\partial^{\beta}F^{\alpha a b c}{}_{9}
+12\partial_{\alpha}F_{\beta a b c 9}\,\partial^{a}F^{\alpha \beta b c}{}_{9}
+9\partial_{a}F^{a}{}_{b c d 9}\,\partial_{e}F^{b c d e}{}_{9}\nonumber\\
 &\quad{}
+6\partial_{a}F_{b c d e 9}\,\partial^{a}F^{b c d e}{}_{9}
-6\partial_{a}F_{b c d e 9}\,\partial^{b}F^{a c d e}{}_{9}
-3\partial_{a}F_{\alpha \beta}{}^{a}{}_{b 9}\,\partial_{c}F^{\alpha \beta b c}{}_{9}
-6\partial_{a}F_{\alpha \beta b c 9}\,\partial^{a}F^{\alpha \beta b c}{}_{9}\nonumber\\
 &\quad{}
+12\partial_{a}F_{\alpha \beta b c 9}\,\partial^{b}F^{\alpha \beta a c}{}_{9}\bigr]\,.\label{eq:lc-fields-5}
\end{align}

\noindent With one curvature and one differentiated five-form, the $t_9$ contraction contains the volume form of the five retained normal directions.
\begin{equation}
\begin{split}
 &t_{9}\,R\,(\nabla F_5) = 4096\,\bigl[
R_{\alpha \beta}{}^{\alpha \beta}\,\partial_{a}F_{b c d e 9}\,\epsilon^{a b c d e}
+2R_{\alpha \beta a b}\,\partial^{\alpha}F^{\beta}{}_{c d e 9}\,\epsilon^{a b c d e}\\
 &\quad{}
-6R_{\alpha \beta a b}\,\partial_{c}F^{\alpha \beta}{}_{d e 9}\,\epsilon^{a b c d e} 
+2R_{\alpha a}{}^{\alpha a}\,\partial_{b}F_{c d e f 9}\,\epsilon^{b c d e f}
-2R_{\alpha a}{}^{\alpha}{}_{b}\,\partial^{a}F_{c d e f 9}\,\epsilon^{b c d e f}\\
 &\quad{}
+8R_{\alpha a}{}^{\alpha}{}_{b}\,\partial_{c}F^{a}{}_{d e f 9}\,\epsilon^{b c d e f} 
+R_{\alpha a b c}\,\partial^{\alpha}F^{a}{}_{d e f 9}\,\epsilon^{b c d e f}
-2R_{\alpha a b c}\,\partial^{\alpha}F^{b}{}_{d e f 9}\,\epsilon^{a c d e f}\\
 &\quad{}
-R_{\alpha a b c}\,\partial^{a}F^{\alpha}{}_{d e f 9}\,\epsilon^{b c d e f}
+2R_{\alpha a b c}\,\partial^{b}F^{\alpha}{}_{d e f 9}\,\epsilon^{a c d e f}
-6R_{\alpha a b c}\,\partial_{d}F^{\alpha a}{}_{e f 9}\,\epsilon^{b c d e f}\\
 &\quad{}
+12R_{\alpha a b c}\,\partial_{d}F^{\alpha b}{}_{e f 9}\,\epsilon^{a c d e f}
+9R_{\alpha a b c}\,\partial_{d}F^{\alpha d}{}_{e f 9}\,\epsilon^{a b c e f}
+R_{a b}{}^{a b}\,\partial_{c}F_{d e f g 9}\,\epsilon^{c d e f g}\\
 &\quad{}
-2R_{a b}{}^{a}{}_{c}\,\partial^{b}F_{d e f g 9}\,\epsilon^{c d e f g} 
+8R_{a b}{}^{a}{}_{c}\,\partial_{d}F^{b}{}_{e f g 9}\,\epsilon^{c d e f g}
-4R_{a b c d}\,\partial^{a}F^{c}{}_{e f g 9}\,\epsilon^{b d e f g}\\
 &\quad{}
+12R_{a b c d}\,\partial_{e}F^{a c}{}_{f g 9}\,\epsilon^{b d e f g} 
+9R_{a b c d}\,\partial_{e}F^{a e}{}_{f g 9}\,\epsilon^{b c d f g}\bigr]\,.\label{eq:lc-fields-6}
\end{split}
\end{equation}

\noindent The quadratic axio-dilaton term from \eqref{eq:UP} involves only tangent derivatives on the retained states.
\begin{equation}
\begin{split}
 t_{8}^{z z \bar z \bar z}\,|\nabla\mathcal P|^2 = & 16384\,\bigl[
-\partial_{\alpha}\mathcal P^{\alpha}\,\partial_{\beta}\bar{\mathcal P}^{\beta}
+\partial_{\alpha}\mathcal P_{\beta}\,\partial^{\alpha}\bar{\mathcal P}^{\beta}
+\partial_{\alpha}\mathcal P_{\beta}\,\partial^{\beta}\bar{\mathcal P}^{\alpha}\\
 &\quad{}
+\mathrm i\,\partial_{\alpha}\mathcal P^{\alpha}\,\partial_{\beta}\bar{\mathcal P}_{\gamma}\,\epsilon^{\beta \gamma}
-2\mathrm i\,\partial_{\alpha}\mathcal P_{\beta}\,\partial^{\alpha}\bar{\mathcal P}_{\gamma}\,\epsilon^{\beta \gamma}
-\mathrm i\,\partial_{\alpha}\mathcal P_{\beta}\,\partial_{\gamma}\bar{\mathcal P}^{\gamma}\,\epsilon^{\alpha \beta}\bigr]\,.\label{eq:lc-fields-7}
\end{split}
\end{equation}

\noindent At cubic order the neutral curvature coupling pairs $G_3$ with $\bar G_3$.
\begin{equation}
\begin{split}
 &\delta\,t_{10,\beta \beta}^{z \bar z}\,R|G_3|^2 = 32768\,\bigl[
-G_{\alpha \beta a}\,\bar G^{\alpha \beta a}\,R_{b c}{}^{b c}
+4G_{\alpha \beta a}\,\bar G^{\alpha \beta}{}_{b}\,R^{a}{}_{c}{}^{b c}\\
 &\quad{}
+4G_{\alpha \beta a}\,\bar G^{\alpha}{}_{\gamma b}\,R^{\beta \gamma a b}
+G_{\alpha \beta a}\,\bar G^{\alpha \beta a}\,R_{\gamma \delta}{}^{\gamma \delta}
+\mathrm i\,G_{\alpha \beta a}\,\bar G^{\alpha}{}_{\gamma}{}^{a}\,R_{b c}{}^{b c}\,\epsilon^{\beta \gamma}\\
 &\quad{}
-4\mathrm i\,G_{\alpha \beta a}\,\bar G^{\alpha}{}_{\gamma b}\,R^{a}{}_{c}{}^{b c}\,\epsilon^{\beta \gamma}
+2\mathrm i\,G_{\alpha \beta a}\,\bar G^{\alpha \beta}{}_{b}\,R_{\gamma \delta}{}^{a b}\,\epsilon^{\gamma \delta}
-\mathrm i\,G_{\alpha \beta a}\,\bar G^{\alpha}{}_{\gamma}{}^{a}\,R_{\delta \mu}{}^{\delta \mu}\,\epsilon^{\beta \gamma}\bigr]\,.\label{eq:lc-fields-8}
\end{split}
\end{equation}

\noindent For the coupling of the same three-form pair to $F_5$, we first provide the contraction in which the derivative acts on $F_5$.
\begin{align}
 &\delta\,t_{11,\beta \beta}^{z \bar z}\,|G_3|^2(\nabla F_5) = 16384\,\bigl[
-G_{\alpha \beta a}\,\bar G^{\alpha \beta a}\,\partial_{b}F_{c d e f 9}\,\epsilon^{b c d e f}
-3G_{\alpha \beta a}\,\bar G^{\alpha \beta}{}_{b}\,\partial_{c}F^{a}{}_{d e f 9}\,\epsilon^{b c d e f}\nonumber\\
 &\quad{}
-3G_{\alpha \beta a}\,\bar G^{\alpha \beta}{}_{b}\,\partial_{c}F^{b}{}_{d e f 9}\,\epsilon^{a c d e f}
-G_{\alpha \beta a}\,\bar G^{\alpha a}{}_{b}\,\partial^{\beta}F_{c d e f 9}\,\epsilon^{b c d e f}
+G_{\alpha \beta a}\,\bar G^{\alpha a}{}_{b}\,\partial_{c}F^{\beta}{}_{d e f 9}\,\epsilon^{b c d e f}\nonumber\\
 &\quad{}
-4G_{\alpha \beta a}\,\bar G^{\alpha}{}_{b c}\,\partial^{\beta}F^{b}{}_{d e f 9}\,\epsilon^{a c d e f}
+G_{\alpha \beta a}\,\bar G^{\alpha}{}_{b c}\,\partial^{b}F^{\beta}{}_{d e f 9}\,\epsilon^{a c d e f}
-3G_{\alpha \beta a}\,\bar G^{\alpha}{}_{b c}\,\partial_{d}F^{\beta b}{}_{e f 9}\,\epsilon^{a c d e f}\nonumber\\
 &\quad{}
-G_{\alpha \beta a}\,\bar G^{\alpha}{}_{\gamma b}\,\partial^{\beta}F^{\gamma}{}_{c d e 9}\,\epsilon^{a b c d e}
+G_{\alpha \beta a}\,\bar G^{\alpha}{}_{\gamma b}\,\partial^{\gamma}F^{\beta}{}_{c d e 9}\,\epsilon^{a b c d e}
+6G_{\alpha \beta a}\,\bar G^{\alpha}{}_{\gamma b}\,\partial_{c}F^{\beta \gamma}{}_{d e 9}\,\epsilon^{a b c d e}\nonumber\\
 &\quad{}
-G_{\alpha a b}\,\bar G^{\alpha a b}\,\partial_{c}F_{d e f g 9}\,\epsilon^{c d e f g}
+G_{\alpha a b}\,\bar G^{\alpha a}{}_{c}\,\partial^{b}F_{d e f g 9}\,\epsilon^{c d e f g}
+G_{\alpha a b}\,\bar G^{\alpha a}{}_{c}\,\partial^{c}F_{d e f g 9}\,\epsilon^{b d e f g}\nonumber\\
 &\quad{}
-4G_{\alpha a b}\,\bar G^{\alpha a}{}_{c}\,\partial_{d}F^{b}{}_{e f g 9}\,\epsilon^{c d e f g}
-4G_{\alpha a b}\,\bar G^{\alpha a}{}_{c}\,\partial_{d}F^{c}{}_{e f g 9}\,\epsilon^{b d e f g}
-4G_{\alpha a b}\,\bar G^{\alpha}{}_{c d}\,\partial^{a}F^{c}{}_{e f g 9}\,\epsilon^{b d e f g}\nonumber\\
 &\quad{}
+4G_{\alpha a b}\,\bar G^{\alpha}{}_{c d}\,\partial^{c}F^{a}{}_{e f g 9}\,\epsilon^{b d e f g}
-12G_{\alpha a b}\,\bar G^{\alpha}{}_{c d}\,\partial_{e}F^{a c}{}_{f g 9}\,\epsilon^{b d e f g}
-G_{\alpha a b}\,\bar G^{\alpha}{}_{\beta}{}^{a}\,\partial^{\beta}F_{c d e f 9}\,\epsilon^{b c d e f}\nonumber\\
 &\quad{}
+G_{\alpha a b}\,\bar G^{\alpha}{}_{\beta}{}^{a}\,\partial_{c}F^{\beta}{}_{d e f 9}\,\epsilon^{b c d e f}
+4G_{\alpha a b}\,\bar G^{\alpha}{}_{\beta c}\,\partial^{\beta}F^{a}{}_{d e f 9}\,\epsilon^{b c d e f}
-G_{\alpha a b}\,\bar G^{\alpha}{}_{\beta c}\,\partial^{a}F^{\beta}{}_{d e f 9}\,\epsilon^{b c d e f}\nonumber\\
 &\quad{}
+3G_{\alpha a b}\,\bar G^{\alpha}{}_{\beta c}\,\partial_{d}F^{\beta a}{}_{e f 9}\,\epsilon^{b c d e f}
+\mathrm i\,G_{\alpha \beta a}\,\bar G^{\alpha}{}_{\gamma}{}^{a}\,\partial_{b}F_{c d e f 9}\,\epsilon^{\beta \gamma}\,\epsilon^{b c d e f}\nonumber\\
 &\quad{}
+3\mathrm i\,G_{\alpha \beta a}\,\bar G^{\alpha}{}_{\gamma b}\,\partial_{c}F^{a}{}_{d e f 9}\,\epsilon^{\beta \gamma}\,\epsilon^{b c d e f}
+3\mathrm i\,G_{\alpha \beta a}\,\bar G^{\alpha}{}_{\gamma b}\,\partial_{c}F^{b}{}_{d e f 9}\,\epsilon^{\beta \gamma}\,\epsilon^{a c d e f}\nonumber\\
 &\quad{}
-\mathrm i\,G_{\alpha \beta a}\,\bar G^{\alpha \beta}{}_{b}\,\partial_{\gamma}F_{\delta c d e 9}\,\epsilon^{\gamma \delta}\,\epsilon^{a b c d e}
+3\mathrm i\,G_{\alpha \beta a}\,\bar G^{\alpha \beta}{}_{b}\,\partial_{c}F_{\gamma \delta d e 9}\,\epsilon^{\gamma \delta}\,\epsilon^{a b c d e}\bigr]\,.\label{eq:lc-fields-10}
\end{align}

\noindent When the derivative acts on $G_3$, both torus indices can lie on $\beta$ bilinears.
\begin{align}
 &\delta\,t_{11,\beta \beta}^{z \bar z}\,F_5\,(\nabla G_3)\,\bar G_3 = 16384\,\bigl[
6F_{\alpha a b c 9}\,\bar G^{\alpha a}{}_{d}\,\partial_{e}G^{b}{}_{f g}\,\epsilon^{c d e f g}
+3F_{\alpha a b c 9}\,\bar G^{\alpha a}{}_{d}\,\partial_{e}G^{d}{}_{f g}\,\epsilon^{b c e f g}\nonumber\\
 &\quad{}
-3F_{\alpha a b c 9}\,\bar G^{\alpha a}{}_{d}\,\partial_{e}G^{e}{}_{f g}\,\epsilon^{b c d f g}
+3F_{\alpha a b c 9}\,\bar G^{\alpha}{}_{d e}\,\partial^{d}G^{a}{}_{f g}\,\epsilon^{b c e f g}
-F_{\alpha a b c 9}\,\bar G^{\alpha}{}_{d e}\,\partial^{d}G^{e}{}_{f g}\,\epsilon^{a b c f g}\nonumber\\
 &\quad{}
-6F_{\alpha a b c 9}\,\bar G^{\alpha}{}_{d e}\,\partial_{f}G^{a d}{}_{g}\,\epsilon^{b c e f g}
-2F_{\alpha a b c 9}\,\bar G^{\alpha}{}_{d e}\,\partial_{f}G^{d e}{}_{g}\,\epsilon^{a b c f g}
+2F_{\alpha a b c 9}\,\bar G^{\alpha}{}_{d e}\,\partial_{f}G^{d f}{}_{g}\,\epsilon^{a b c e g}\nonumber\\
 &\quad{}
-3F_{\alpha a b c 9}\,\bar G^{\alpha}{}_{\beta}{}^{a}\,\partial_{d}G^{\beta}{}_{e f}\,\epsilon^{b c d e f}
+3F_{\alpha a b c 9}\,\bar G^{\alpha}{}_{\beta d}\,\partial^{\beta}G^{a}{}_{e f}\,\epsilon^{b c d e f}
-F_{\alpha a b c 9}\,\bar G^{\alpha}{}_{\beta d}\,\partial^{\beta}G^{d}{}_{e f}\,\epsilon^{a b c e f}\nonumber\\
 &\quad{}
+6F_{\alpha a b c 9}\,\bar G^{\alpha}{}_{\beta d}\,\partial_{e}G^{\beta a}{}_{f}\,\epsilon^{b c d e f}
-2F_{\alpha a b c 9}\,\bar G^{\alpha}{}_{\beta d}\,\partial_{e}G^{\beta d}{}_{f}\,\epsilon^{a b c e f}
+F_{\alpha a b c 9}\,\bar G^{\alpha}{}_{\beta d}\,\partial_{e}G^{\beta e}{}_{f}\,\epsilon^{a b c d f}\nonumber\\
 &\quad{}
-3F_{\alpha a b c 9}\,\bar G^{\alpha a}{}_{d}\,\partial_{\beta}G^{\beta}{}_{e f}\,\epsilon^{b c d e f}
-2F_{\alpha a b c 9}\,\bar G^{\alpha}{}_{d e}\,\partial_{\beta}G^{\beta d}{}_{f}\,\epsilon^{a b c e f}
+F_{\alpha a b c 9}\,\bar G^{\alpha}{}_{\beta d}\,\partial_{\gamma}G^{\beta \gamma}{}_{e}\,\epsilon^{a b c d e}\nonumber\\
 &\quad{}
-3\mathrm i\,F_{\alpha a b c 9}\,\bar G^{\alpha}{}_{\beta}{}^{a}\,\partial_{d}G_{\gamma e f}\,\epsilon^{\beta \gamma}\,\epsilon^{b c d e f}
+3\mathrm i\,F_{\alpha a b c 9}\,\bar G^{\alpha}{}_{\beta d}\,\partial_{e}G_{\gamma}{}^{a}{}_{f}\,\epsilon^{\beta \gamma}\,\epsilon^{b c d e f}\nonumber\\
 &\quad{}
-\mathrm i\,F_{\alpha a b c 9}\,\bar G^{\alpha}{}_{\beta d}\,\partial_{e}G_{\gamma}{}^{d}{}_{f}\,\epsilon^{\beta \gamma}\,\epsilon^{a b c e f}
-\mathrm i\,F_{\alpha a b c 9}\,\bar G^{\alpha}{}_{\beta d}\,\partial_{\gamma}G^{\beta}{}_{\delta e}\,\epsilon^{\gamma \delta}\,\epsilon^{a b c d e}\bigr]\,.\label{eq:lc-fields-12}
\end{align}

\noindent The other contraction with a differentiated $G_3$ places one torus index on an $\alpha$ bilinear.
\begin{equation}
\begin{split}
 &\delta\,t_{11,\alpha \beta}^{z \bar z}\,F_5\,(\nabla G_3)\,\bar G_3 = 24576\,\bigl[
-3F_{\alpha a b c 9}\,\bar G^{\alpha}{}_{\beta d}\,\partial^{\beta}G^{a}{}_{e f}\,\epsilon^{b c d e f} \\
 &\quad{}
+F_{\alpha a b c 9}\,\bar G^{\alpha}{}_{\beta d}\,\partial_{\gamma}G_{\delta \mu e}\,\epsilon^{\beta \gamma}\,\epsilon^{\delta \mu}\,\epsilon^{a b c d e}
-3\mathrm i\,F_{\alpha a b c 9}\,\bar G^{\alpha}{}_{\beta d}\,\partial_{\gamma}G^{a}{}_{e f}\,\epsilon^{\beta \gamma}\,\epsilon^{b c d e f} \\
 &\quad{}
-\mathrm i\,F_{\alpha a b c 9}\,\bar G^{\alpha}{}_{\beta d}\,\partial^{\beta}G_{\gamma \delta e}\,\epsilon^{\gamma \delta}\,\epsilon^{a b c d e}\bigr]\,.\label{eq:lc-fields-13}
\end{split}
\end{equation}

\noindent For a derivative on $\bar G_3$, the term with two torus-indexed $\beta$ bilinears reads as follows.
\begin{align}
 &\delta\,t_{11,\beta \beta}^{z \bar z}\,F_5\,G_3\,(\nabla \bar G_3) = 8192\,\bigl[
12F_{\alpha a b c 9}\,G^{\alpha a}{}_{d}\,\partial_{e}\bar G^{b}{}_{f g}\,\epsilon^{c d e f g}
+6F_{\alpha a b c 9}\,G^{\alpha a}{}_{d}\,\partial_{e}\bar G^{d}{}_{f g}\,\epsilon^{b c e f g}\nonumber\\
 &\quad{}
-6F_{\alpha a b c 9}\,G^{\alpha a}{}_{d}\,\partial_{e}\bar G^{e}{}_{f g}\,\epsilon^{b c d f g}
+6F_{\alpha a b c 9}\,G^{\alpha}{}_{d e}\,\partial^{d}\bar G^{a}{}_{f g}\,\epsilon^{b c e f g}
-2F_{\alpha a b c 9}\,G^{\alpha}{}_{d e}\,\partial^{d}\bar G^{e}{}_{f g}\,\epsilon^{a b c f g}\nonumber\\
 &\quad{}
-12F_{\alpha a b c 9}\,G^{\alpha}{}_{d e}\,\partial_{f}\bar G^{a d}{}_{g}\,\epsilon^{b c e f g}
-4F_{\alpha a b c 9}\,G^{\alpha}{}_{d e}\,\partial_{f}\bar G^{d e}{}_{g}\,\epsilon^{a b c f g}
+4F_{\alpha a b c 9}\,G^{\alpha}{}_{d e}\,\partial_{f}\bar G^{d f}{}_{g}\,\epsilon^{a b c e g}\nonumber\\
 &\quad{}
-6F_{\alpha a b c 9}\,G^{\alpha}{}_{\beta}{}^{a}\,\partial_{d}\bar G^{\beta}{}_{e f}\,\epsilon^{b c d e f}
+6F_{\alpha a b c 9}\,G^{\alpha}{}_{\beta d}\,\partial^{\beta}\bar G^{a}{}_{e f}\,\epsilon^{b c d e f}
-2F_{\alpha a b c 9}\,G^{\alpha}{}_{\beta d}\,\partial^{\beta}\bar G^{d}{}_{e f}\,\epsilon^{a b c e f}\nonumber\\
 &\quad{}
+12F_{\alpha a b c 9}\,G^{\alpha}{}_{\beta d}\,\partial_{e}\bar G^{\beta a}{}_{f}\,\epsilon^{b c d e f}
-4F_{\alpha a b c 9}\,G^{\alpha}{}_{\beta d}\,\partial_{e}\bar G^{\beta d}{}_{f}\,\epsilon^{a b c e f}
+2F_{\alpha a b c 9}\,G^{\alpha}{}_{\beta d}\,\partial_{e}\bar G^{\beta e}{}_{f}\,\epsilon^{a b c d f}\nonumber\\
 &\quad{}
-6F_{\alpha a b c 9}\,G^{\alpha a}{}_{d}\,\partial_{\beta}\bar G^{\beta}{}_{e f}\,\epsilon^{b c d e f}
-4F_{\alpha a b c 9}\,G^{\alpha}{}_{d e}\,\partial_{\beta}\bar G^{\beta d}{}_{f}\,\epsilon^{a b c e f}
+2F_{\alpha a b c 9}\,G^{\alpha}{}_{\beta d}\,\partial_{\gamma}\bar G^{\beta \gamma}{}_{e}\,\epsilon^{a b c d e}\nonumber\\
 &\quad{}
-3\mathrm i\,F_{\alpha \beta a b 9}\,G^{\alpha \beta}{}_{c}\,\partial_{d}\bar G_{\gamma \delta e}\,\epsilon^{\gamma \delta}\,\epsilon^{a b c d e}
+6\mathrm i\,F_{\alpha \beta a b 9}\,G^{\alpha}{}_{\gamma c}\,\partial_{d}\bar G^{\beta}{}_{\delta e}\,\epsilon^{\gamma \delta}\,\epsilon^{a b c d e}\nonumber\\
 &\quad{}
+6\mathrm i\,F_{\alpha a b c 9}\,G^{\alpha}{}_{\beta}{}^{a}\,\partial_{d}\bar G_{\gamma e f}\,\epsilon^{\beta \gamma}\,\epsilon^{b c d e f}
-6\mathrm i\,F_{\alpha a b c 9}\,G^{\alpha}{}_{\beta d}\,\partial_{e}\bar G_{\gamma}{}^{a}{}_{f}\,\epsilon^{\beta \gamma}\,\epsilon^{b c d e f}\nonumber\\
 &\quad{}
+2\mathrm i\,F_{\alpha a b c 9}\,G^{\alpha}{}_{\beta d}\,\partial_{e}\bar G_{\gamma}{}^{d}{}_{f}\,\epsilon^{\beta \gamma}\,\epsilon^{a b c e f}
+2\mathrm i\,F_{\alpha a b c 9}\,G^{\alpha}{}_{\beta d}\,\partial_{\gamma}\bar G^{\beta}{}_{\delta e}\,\epsilon^{\gamma \delta}\,\epsilon^{a b c d e}\bigr]\,.\label{eq:lc-fields-14}
\end{align}

\noindent In the mixed contraction with differentiated $\bar G_3$, the $\alpha$ bilinear carries $\bar z$ rather than $z$.
\begin{equation}
\begin{split}
 &\delta\,t_{11,\alpha \beta}^{\bar z z}\,F_5\,G_3\,(\nabla \bar G_3) = 24576\,\bigl[
-3F_{\alpha a b c 9}\,G^{\alpha}{}_{\beta d}\,\partial^{\beta}\bar G^{a}{}_{e f}\,\epsilon^{b c d e f} \\
 &\quad{}
+F_{\alpha a b c 9}\,G^{\alpha}{}_{\beta d}\,\partial_{\gamma}\bar G_{\delta \mu e}\,\epsilon^{\beta \gamma}\,\epsilon^{\delta \mu}\,\epsilon^{a b c d e}
+3\mathrm i\,F_{\alpha a b c 9}\,G^{\alpha}{}_{\beta d}\,\partial_{\gamma}\bar G^{a}{}_{e f}\,\epsilon^{\beta \gamma}\,\epsilon^{b c d e f} \\
 &\quad{}
+\mathrm i\,F_{\alpha a b c 9}\,G^{\alpha}{}_{\beta d}\,\partial^{\beta}\bar G_{\gamma \delta e}\,\epsilon^{\gamma \delta}\,\epsilon^{a b c d e}\bigr]\,.\label{eq:lc-fields-15}
\end{split}
\end{equation}

\noindent The cubic term built solely from five-forms has one differentiated insertion and two undifferentiated ones.
\begin{equation}
\begin{split}
 &\hspace*{-.3cm}\delta\,t_{11}\,F_5^2\,(\nabla F_5) = 12288\,\bigl[
9F_{\alpha \beta a b 9}\,F^{\alpha a b}{}_{c 9}\,\partial_{d}F^{\beta}{}_{e f g 9}\,\epsilon^{c d e f g}\\
 &\quad{}
-9F_{\alpha \beta a b 9}\,F^{\alpha a}{}_{c d 9}\,\partial^{\beta}F^{b}{}_{e f g 9}\,\epsilon^{c d e f g} \\
 &\quad{}
-18F_{\alpha \beta a b 9}\,F^{\alpha a}{}_{c d 9}\,\partial^{\beta}F^{c}{}_{e f g 9}\,\epsilon^{b d e f g}
+9F_{\alpha \beta a b 9}\,F^{\alpha a}{}_{c d 9}\,\partial^{b}F^{\beta}{}_{e f g 9}\,\epsilon^{c d e f g} \\
 &\quad{}
-36F_{\alpha \beta a b 9}\,F^{\alpha a}{}_{c d 9}\,\partial_{e}F^{\beta b}{}_{f g 9}\,\epsilon^{c d e f g}
-18F_{\alpha \beta a b 9}\,F^{\alpha a}{}_{c d 9}\,\partial_{e}F^{\beta c}{}_{f g 9}\,\epsilon^{b d e f g} \\
 &\quad{}
-9F_{\alpha \beta a b 9}\,F^{\alpha}{}_{c d e 9}\,\partial^{\beta}F^{a b}{}_{f g 9}\,\epsilon^{c d e f g}
-27F_{\alpha \beta a b 9}\,F^{\alpha}{}_{c d e 9}\,\partial^{\beta}F^{a c}{}_{f g 9}\,\epsilon^{b d e f g} \\
 &\quad{}
+12F_{\alpha \beta a b 9}\,F^{\alpha}{}_{c d e 9}\,\partial^{a}F^{\beta b}{}_{f g 9}\,\epsilon^{c d e f g}
+9F_{\alpha \beta a b 9}\,F^{\alpha}{}_{c d e 9}\,\partial^{a}F^{\beta c}{}_{f g 9}\,\epsilon^{b d e f g} \\
 &\quad{}
+18F_{\alpha \beta a b 9}\,F^{\alpha}{}_{c d e 9}\,\partial_{f}F^{\beta a b}{}_{g 9}\,\epsilon^{c d e f g}
+6F_{\alpha \beta a b 9}\,F^{\alpha}{}_{c d e 9}\,\partial_{f}F^{\beta a f}{}_{g 9}\,\epsilon^{b c d e g} \\
 &\quad{}
+9F_{\alpha \beta a b 9}\,F^{\alpha}{}_{c d e 9}\,\partial_{f}F^{\beta c d}{}_{g 9}\,\epsilon^{a b e f g}
+9F_{\alpha \beta a b 9}\,F^{\alpha}{}_{c d e 9}\,\partial_{f}F^{\beta c f}{}_{g 9}\,\epsilon^{a b d e g} \\
 &\quad{}
-6F_{\alpha \beta a b 9}\,F^{\alpha}{}_{c d e 9}\,\partial_{\gamma}F^{\beta \gamma a}{}_{f 9}\,\epsilon^{b c d e f}
-9F_{\alpha \beta a b 9}\,F^{\alpha}{}_{c d e 9}\,\partial_{\gamma}F^{\beta \gamma c}{}_{f 9}\,\epsilon^{a b d e f} \\
 &\quad{}
+F_{\alpha a b c 9}\,F^{\alpha a b c}{}_{9}\,\partial_{d}F_{e f g h 9}\,\epsilon^{d e f g h}
+18F_{\alpha a b c 9}\,F^{\alpha a b}{}_{d 9}\,\partial_{e}F^{c}{}_{f g h 9}\,\epsilon^{d e f g h} \\
 &\quad{}
+9F_{\alpha a b c 9}\,F^{\alpha a}{}_{d e 9}\,\partial^{b}F^{c}{}_{f g h 9}\,\epsilon^{d e f g h}
+18F_{\alpha a b c 9}\,F^{\alpha a}{}_{d e 9}\,\partial^{b}F^{d}{}_{f g h 9}\,\epsilon^{c e f g h} \\
 &\quad{}
+9F_{\alpha a b c 9}\,F^{\alpha a}{}_{d e 9}\,\partial_{f}F^{b c}{}_{g h 9}\,\epsilon^{d e f g h}
+54F_{\alpha a b c 9}\,F^{\alpha a}{}_{d e 9}\,\partial_{f}F^{b d}{}_{g h 9}\,\epsilon^{c e f g h} \\
 &\quad{}
-9F_{\alpha a b c 9}\,F^{\alpha}{}_{d e f 9}\,\partial^{a}F^{b c}{}_{g h 9}\,\epsilon^{d e f g h}
-27F_{\alpha a b c 9}\,F^{\alpha}{}_{d e f 9}\,\partial^{a}F^{b d}{}_{g h 9}\,\epsilon^{c e f g h} \\
 &\quad{}
+7F_{\alpha a b c 9}\,F^{\alpha}{}_{d e f 9}\,\partial_{g}F^{a b c}{}_{h 9}\,\epsilon^{d e f g h}
+27F_{\alpha a b c 9}\,F^{\alpha}{}_{d e f 9}\,\partial_{g}F^{a b d}{}_{h 9}\,\epsilon^{c e f g h} \\
 &\quad{}
+6F_{\alpha a b c 9}\,F^{\alpha}{}_{d e f 9}\,\partial_{g}F^{a b g}{}_{h 9}\,\epsilon^{c d e f h}
+6F_{\alpha a b c 9}\,F^{\alpha}{}_{d e f 9}\,\partial_{\beta}F^{\beta a b}{}_{g 9}\,\epsilon^{c d e f g}\bigr]\,.\label{eq:lc-fields-16}
\end{split}
\end{equation}

\noindent The remaining neutral cubic couples the curvature to two undifferentiated five-forms.
\begin{equation}
    \begin{split}
 \delta\,t_{10}\,R\,F_5^2 =&  24576\,\bigl[
6F_{\alpha \beta a b 9}\,F^{\alpha \beta a b}{}_{9}\,R_{\gamma \delta}{}^{\gamma \delta}
-12F_{\alpha \beta a b 9}\,F^{\alpha}{}_{\gamma}{}^{a b}{}_{9}\,R^{\beta}{}_{\delta}{}^{\gamma \delta} \\
 &
+3F_{\alpha a b c 9}\,F^{\alpha a b c}{}_{9}\,R_{d e}{}^{d e}
-12F_{\alpha a b c 9}\,F^{\alpha a b}{}_{d 9}\,R^{c}{}_{e}{}^{d e}
-6F_{\alpha a b c 9}\,F^{\alpha a}{}_{d e 9}\,R^{b c d e} \\
 &
+12F_{\alpha a b c 9}\,F^{\alpha a}{}_{d e 9}\,R^{b d c e} 
-F_{\alpha a b c 9}\,F^{\alpha a b c}{}_{9}\,R_{\beta \gamma}{}^{\beta \gamma}\bigr]\,.\label{eq:lc-fields-17}
 \end{split}
\end{equation}

\noindent The neutral quartics all contain the three Gaussian pairings denoted by $\eta$; the first has two $G_3$ and two $\bar G_3$ insertions.
\begin{equation}
    \begin{split}
 \eta\,t_{12,\beta \beta \beta \beta}^{z \bar z z \bar z}\,|G_3|^4 = &262144\,\bigl[
-G_{\alpha \beta a}\,G^{\alpha \beta a}\,\bar G_{\gamma \delta b}\,\bar G^{\gamma \delta b}
+2G_{\alpha \beta a}\,G_{\gamma \delta}{}^{a}\,\bar G^{\alpha \beta}{}_{b}\,\bar G^{\gamma \delta b} \\
 &\quad{}
+2G_{\alpha \beta a}\,G_{\gamma \delta}{}^{a}\,\bar G^{\alpha \gamma}{}_{b}\,\bar G^{\beta \delta b}
+2\mathrm i\,G_{\alpha \beta a}\,G^{\alpha}{}_{\gamma}{}^{a}\,\bar G^{\beta}{}_{\delta b}\,\bar G^{\delta}{}_{\mu}{}^{b}\,\epsilon^{\gamma \mu}\\
 &\quad{}
-2\mathrm i\,G_{\alpha \beta a}\,G_{\gamma \delta}{}^{a}\,\bar G^{\alpha \beta}{}_{b}\,\bar G^{\gamma}{}_{\mu}{}^{b}\,\epsilon^{\delta \mu} 
-2\mathrm i\,G_{\alpha \beta a}\,G_{\gamma \delta}{}^{a}\,\bar G^{\alpha \gamma}{}_{b}\,\bar G^{\beta}{}_{\mu}{}^{b}\,\epsilon^{\delta \mu}\bigr]\,.\label{eq:lc-fields-21}
\end{split}
\end{equation}

\noindent The mixed quartic retains one $G_3\bar G_3$ pair and contains two five-forms.
\begin{equation}
\begin{split}
 &\eta\,t_{12,\beta \beta}^{z \bar z}\,F_5^2|G_3|^2 = 98304\,\bigl[
F_{\alpha a b c 9}\,F^{\alpha a b c}{}_{9}\,G_{\beta \gamma d}\,\bar G^{\beta \gamma d}
-6F_{\alpha a b c 9}\,F^{\alpha a b}{}_{d 9}\,G_{\beta \gamma}{}^{c}\,\bar G^{\beta \gamma d} \\
 &\quad{}
+2F_{\alpha a b c 9}\,F_{\beta}{}^{a b c}{}_{9}\,G^{\alpha}{}_{\gamma d}\,\bar G^{\beta \gamma d}
-6F_{\alpha a b c 9}\,F_{\beta}{}^{a b}{}_{d 9}\,G^{\alpha}{}_{\gamma}{}^{c}\,\bar G^{\beta \gamma d}\\
 &\quad{}
-6F_{\alpha a b c 9}\,F_{\beta}{}^{a b}{}_{d 9}\,G^{\alpha}{}_{\gamma}{}^{d}\,\bar G^{\beta \gamma c} 
-\mathrm i\,F_{\alpha a b c 9}\,F^{\alpha a b c}{}_{9}\,G_{\beta \gamma d}\,\bar G^{\beta}{}_{\delta}{}^{d}\,\epsilon^{\gamma \delta}\\
 &\quad{}
+6\mathrm i\,F_{\alpha a b c 9}\,F^{\alpha a b}{}_{d 9}\,G_{\beta \gamma}{}^{c}\,\bar G^{\beta}{}_{\delta}{}^{d}\,\epsilon^{\gamma \delta} 
-2\mathrm i\,F_{\alpha a b c 9}\,F_{\beta}{}^{a b c}{}_{9}\,G^{\alpha}{}_{\gamma d}\,\bar G^{\beta}{}_{\delta}{}^{d}\,\epsilon^{\gamma \delta}\\
 &\quad{}
+6\mathrm i\,F_{\alpha a b c 9}\,F_{\beta}{}^{a b}{}_{d 9}\,G^{\alpha}{}_{\gamma}{}^{c}\,\bar G^{\beta}{}_{\delta}{}^{d}\,\epsilon^{\gamma \delta} 
+6\mathrm i\,F_{\alpha a b c 9}\,F_{\beta}{}^{a b}{}_{d 9}\,G^{\alpha}{}_{\gamma}{}^{d}\,\bar G^{\beta}{}_{\delta}{}^{c}\,\epsilon^{\gamma \delta}\bigr]\,.\label{eq:lc-fields-24}
\end{split}
\end{equation}

\noindent With four five-form insertions there are no torus indices on $t_{12}$, although each five-form still carries its fixed electric index $9$.
\begin{equation}
\begin{split}
 &\eta\,t_{12}\,F_5^4 = 221184\,\bigl[
-2F_{\alpha a b c 9}\,F^{\alpha a b c}{}_{9}\,F_{\beta d e f 9}\,F^{\beta d e f}{}_{9}\\
 &\quad{}
+9F_{\alpha a b c 9}\,F^{\alpha a b}{}_{d 9}\,F_{\beta}{}^{c}{}_{e f 9}\,F^{\beta d e f}{}_{9} 
+9F_{\alpha a b c 9}\,F^{\alpha a}{}_{d e 9}\,F_{\beta}{}^{b c}{}_{f 9}\,F^{\beta d e f}{}_{9}\\
 &\quad{}
-4F_{\alpha a b c 9}\,F^{\alpha}{}_{d e f 9}\,F_{\beta}{}^{a b c}{}_{9}\,F^{\beta d e f}{}_{9} 
+9F_{\alpha a b c 9}\,F^{\alpha}{}_{d e f 9}\,F_{\beta}{}^{a b d}{}_{9}\,F^{\beta c e f}{}_{9}\bigr]\,.\label{eq:lc-fields-26}
\end{split}
\end{equation}
\subsection{Charge-two sector: \texorpdfstring{$Q_{\mathrm{IIB}}=2$}{Q=2}}

\noindent The charge-two sector of \eqref{eq:GammaQ2} begins with two contractions of three $G_3$ insertions and one $\bar G_3$, the first with an explicit tangent metric $\delta$.
\begin{align}
 &\delta\,t_{12}^{z \bar z}\,|G_3|^2G_3^2 = 98304\,\bigl[
-6G_{\alpha \beta a}\,G^{a}{}_{b c}\,G^{b c}{}_{d}\,\bar G^{\alpha \beta d}
+G_{\alpha \beta a}\,G_{b c d}\,G^{b c d}\,\bar G^{\alpha \beta a}\nonumber\\
 &\quad{}
-12G_{\alpha \beta a}\,G^{\alpha}{}_{\gamma b}\,G^{a b}{}_{c}\,\bar G^{\beta \gamma c}
-3G_{\alpha \beta a}\,G^{\alpha \beta a}\,G_{\gamma \delta b}\,\bar G^{\gamma \delta b}
+6G_{\alpha \beta a}\,G^{\alpha \beta}{}_{b}\,G_{\gamma \delta}{}^{a}\,\bar G^{\gamma \delta b}\nonumber\\
 &\quad{}
+6\mathrm i\,G_{\alpha \beta a}\,G^{a}{}_{b c}\,G^{b c}{}_{d}\,\bar G^{\alpha}{}_{\gamma}{}^{d}\,\epsilon^{\beta \gamma}
-\mathrm i\,G_{\alpha \beta a}\,G_{b c d}\,G^{b c d}\,\bar G^{\alpha}{}_{\gamma}{}^{a}\,\epsilon^{\beta \gamma}
+6\mathrm i\,G_{\alpha \beta a}\,G_{\gamma \delta b}\,G^{a b}{}_{c}\,\bar G^{\alpha \beta c}\,\epsilon^{\gamma \delta}\nonumber\\
 &\quad{}
+3\mathrm i\,G_{\alpha \beta a}\,G^{\alpha \beta a}\,G_{\gamma \delta b}\,\bar G^{\gamma}{}_{\mu}{}^{b}\,\epsilon^{\delta \mu}
-6\mathrm i\,G_{\alpha \beta a}\,G^{\alpha \beta}{}_{b}\,G_{\gamma \delta}{}^{a}\,\bar G^{\gamma}{}_{\mu}{}^{b}\,\epsilon^{\delta \mu}\bigr]\,.\label{eq:lc-fields-27}
\end{align}

\noindent The second contraction of the same fields uses $t_{12}$ without fixed torus indices.
\begin{equation}
\begin{split}
 &t_{12}\,|G_3|^2G_3^2 = 221184\,\bigl[
3G_{\alpha \beta a}\,G^{\alpha \beta a}\,G_{b c d}\,\bar G^{b c d}
-18G_{\alpha \beta a}\,G^{\alpha \beta}{}_{b}\,G^{a}{}_{c d}\,\bar G^{b c d} \\
 &\quad{}
-18G_{\alpha \beta a}\,G^{a}{}_{b c}\,G^{b c}{}_{d}\,\bar G^{\alpha \beta d}
+3G_{\alpha \beta a}\,G_{b c d}\,G^{b c d}\,\bar G^{\alpha \beta a}
-9G_{\alpha \beta a}\,G^{\alpha \beta a}\,G_{\gamma b c}\,\bar G^{\gamma b c} \\
 &\quad{}
-18G_{\alpha \beta a}\,G^{\alpha \beta}{}_{b}\,G_{\gamma}{}^{a}{}_{c}\,\bar G^{\gamma b c}
+18G_{\alpha \beta a}\,G^{\alpha}{}_{\gamma}{}^{a}\,G^{\beta}{}_{b c}\,\bar G^{\gamma b c}
+36G_{\alpha \beta a}\,G^{\alpha}{}_{\gamma b}\,G^{\beta a}{}_{c}\,\bar G^{\gamma b c} \\
 &\quad{}
+36G_{\alpha \beta a}\,G^{\alpha a}{}_{b}\,G_{\gamma}{}^{b}{}_{c}\,\bar G^{\beta \gamma c}
-18G_{\alpha \beta a}\,G^{\alpha}{}_{b c}\,G_{\gamma}{}^{b c}\,\bar G^{\beta \gamma a}
+18G_{\alpha \beta a}\,G_{\gamma}{}^{a}{}_{b}\,G^{\gamma b}{}_{c}\,\bar G^{\alpha \beta c} \\
 &\quad{}
-9G_{\alpha \beta a}\,G_{\gamma b c}\,G^{\gamma b c}\,\bar G^{\alpha \beta a}
-36G_{\alpha \beta a}\,G^{\alpha \beta a}\,G_{\gamma \delta b}\,\bar G^{\gamma \delta b}
-9G_{\alpha \beta a}\,G^{\alpha \beta}{}_{b}\,G_{\gamma \delta}{}^{a}\,\bar G^{\gamma \delta b} \\
 &\quad{}
+108G_{\alpha \beta a}\,G^{\alpha}{}_{\gamma}{}^{a}\,G^{\beta}{}_{\delta b}\,\bar G^{\gamma \delta b}
-2G_{a b c}\,G^{a b c}\,G_{d e f}\,\bar G^{d e f}
+9G_{a b c}\,G^{a b}{}_{d}\,G^{c}{}_{e f}\,\bar G^{d e f}\bigr]\,.\label{eq:lc-fields-28}
\end{split}
\end{equation}

\noindent Unlike the neutral curvature coupling in \eqref{eq:lc-fields-8}, $RG_3^2$ contains two $G_3$ insertions and saturates the three-field charge bound \eqref{eq:MUVD3}.
\begin{align}
 &t_{10}\,R\,G_3^2 = 24576\,\bigl[
-3G_{\alpha \beta a}\,G^{\alpha \beta a}\,R_{b c}{}^{b c}
+12G_{\alpha \beta a}\,G^{\alpha \beta}{}_{b}\,R^{a}{}_{c}{}^{b c}
+12G_{\alpha \beta a}\,G^{a}{}_{b c}\,R^{\alpha \beta b c}\nonumber\\
 &\quad{}
+12G_{\alpha \beta a}\,G^{\alpha \beta a}\,R_{\gamma b}{}^{\gamma b}
-24G_{\alpha \beta a}\,G^{\alpha}{}_{\gamma}{}^{a}\,R^{\beta}{}_{b}{}^{\gamma b}
+24G_{\alpha \beta a}\,G^{\alpha}{}_{\gamma b}\,R^{\beta \gamma a b}
-24G_{\alpha \beta a}\,G^{\alpha}{}_{\gamma b}\,R^{\beta a \gamma b}\nonumber\\
 &\quad{}
+24G_{\alpha \beta a}\,G^{\alpha}{}_{\gamma b}\,R^{\beta b \gamma a}
-48G_{\alpha \beta a}\,G^{\alpha a}{}_{b}\,R^{\beta}{}_{\gamma}{}^{\gamma b}
-48G_{\alpha \beta a}\,G_{\gamma}{}^{a}{}_{b}\,R^{\alpha \gamma \beta b}
+21G_{\alpha \beta a}\,G^{\alpha \beta a}\,R_{\gamma \delta}{}^{\gamma \delta}\nonumber\\
 &\quad{}
-72G_{\alpha \beta a}\,G^{\alpha}{}_{\gamma}{}^{a}\,R^{\beta}{}_{\delta}{}^{\gamma \delta}
-6G_{\alpha \beta a}\,G_{\gamma \delta}{}^{a}\,R^{\alpha \beta \gamma \delta}
+36G_{\alpha \beta a}\,G_{\gamma \delta}{}^{a}\,R^{\alpha \gamma \beta \delta}
+6G_{\alpha a b}\,G^{\alpha a b}\,R_{\beta \gamma}{}^{\beta \gamma}\nonumber\\
 &\quad{}
-12G_{\alpha a b}\,G_{\beta}{}^{a b}\,R^{\alpha}{}_{\gamma}{}^{\beta \gamma}
+3G_{a b c}\,G^{a b c}\,R_{d e}{}^{d e}
-12G_{a b c}\,G^{a b}{}_{d}\,R^{c}{}_{e}{}^{d e}
-6G_{a b c}\,G^{a}{}_{d e}\,R^{b c d e}\nonumber\\
 &\quad{}
+12G_{a b c}\,G^{a}{}_{d e}\,R^{b d c e}
-G_{a b c}\,G^{a b c}\,R_{\alpha \beta}{}^{\alpha \beta}\bigr]\,.\label{eq:appE-t10RGG}
\end{align}

\noindent Pairing the two $G_3$ insertions with a differentiated five-form gives the charged $t_{11}$ contraction.
\begin{align}
 &t_{11}\,(\nabla F_5)\,G_3^2 = 12288\,\bigl[
-3G_{\alpha \beta a}\,G^{\alpha \beta a}\,\partial_{b}F_{c d e f 9}\,\epsilon^{b c d e f}
-18G_{\alpha \beta a}\,G^{\alpha \beta}{}_{b}\,\partial_{c}F^{a}{}_{d e f 9}\,\epsilon^{b c d e f}\nonumber\\
 &\quad{}
-12G_{\alpha \beta a}\,G^{\alpha a}{}_{b}\,\partial^{\beta}F_{c d e f 9}\,\epsilon^{b c d e f}
+12G_{\alpha \beta a}\,G^{\alpha a}{}_{b}\,\partial_{c}F^{\beta}{}_{d e f 9}\,\epsilon^{b c d e f}\nonumber\\
 &\quad{}
-24G_{\alpha \beta a}\,G^{\alpha}{}_{b c}\,\partial^{\beta}F^{a}{}_{d e f 9}\,\epsilon^{b c d e f}
+6G_{\alpha \beta a}\,G^{\alpha}{}_{b c}\,\partial^{a}F^{\beta}{}_{d e f 9}\,\epsilon^{b c d e f}\nonumber\\
 &\quad{}
-18G_{\alpha \beta a}\,G^{\alpha}{}_{b c}\,\partial_{d}F^{\beta a}{}_{e f 9}\,\epsilon^{b c d e f}
-6G_{\alpha \beta a}\,G^{a}{}_{b c}\,\partial^{\alpha}F^{\beta}{}_{d e f 9}\,\epsilon^{b c d e f}\nonumber\\
 &\quad{}
+18G_{\alpha \beta a}\,G^{a}{}_{b c}\,\partial_{d}F^{\alpha \beta}{}_{e f 9}\,\epsilon^{b c d e f}
+6G_{\alpha \beta a}\,G_{b c d}\,\partial_{e}F^{\alpha \beta a}{}_{f 9}\,\epsilon^{b c d e f}\nonumber\\
 &\quad{}
-18G_{\alpha \beta a}\,G_{b c d}\,\partial_{e}F^{\alpha \beta b}{}_{f 9}\,\epsilon^{a c d e f}
+36G_{\alpha \beta a}\,G^{\alpha}{}_{\gamma b}\,\partial_{c}F^{\beta \gamma}{}_{d e 9}\,\epsilon^{a b c d e}\nonumber\\
 &\quad{}
-6G_{\alpha a b}\,G^{\alpha a b}\,\partial_{c}F_{d e f g 9}\,\epsilon^{c d e f g}
+12G_{\alpha a b}\,G^{\alpha a}{}_{c}\,\partial^{b}F_{d e f g 9}\,\epsilon^{c d e f g}
-48G_{\alpha a b}\,G^{\alpha a}{}_{c}\,\partial_{d}F^{b}{}_{e f g 9}\,\epsilon^{c d e f g}\nonumber\\
 &\quad{}
-24G_{\alpha a b}\,G^{\alpha}{}_{c d}\,\partial^{a}F^{b}{}_{e f g 9}\,\epsilon^{c d e f g}
-36G_{\alpha a b}\,G^{\alpha}{}_{c d}\,\partial_{e}F^{a b}{}_{f g 9}\,\epsilon^{c d e f g}\nonumber\\
 &\quad{}
+12G_{\alpha a b}\,G^{a b}{}_{c}\,\partial^{\alpha}F_{d e f g 9}\,\epsilon^{c d e f g}
-12G_{\alpha a b}\,G^{a b}{}_{c}\,\partial_{d}F^{\alpha}{}_{e f g 9}\,\epsilon^{c d e f g}\nonumber\\
 &\quad{}
+24G_{\alpha a b}\,G^{a}{}_{c d}\,\partial^{\alpha}F^{b}{}_{e f g 9}\,\epsilon^{c d e f g}
-6G_{\alpha a b}\,G^{a}{}_{c d}\,\partial^{b}F^{\alpha}{}_{e f g 9}\,\epsilon^{c d e f g}\nonumber\\
 &\quad{}
+18G_{\alpha a b}\,G^{a}{}_{c d}\,\partial_{e}F^{\alpha b}{}_{f g 9}\,\epsilon^{c d e f g}
-2G_{a b c}\,G^{a b c}\,\partial_{d}F_{e f g h 9}\,\epsilon^{d e f g h}
+12G_{a b c}\,G^{a b}{}_{d}\,\partial^{c}F_{e f g h 9}\,\epsilon^{d e f g h}\nonumber\\
 &\quad{}
-21G_{a b c}\,G^{a b}{}_{d}\,\partial_{e}F^{c}{}_{f g h 9}\,\epsilon^{d e f g h}
-24G_{a b c}\,G^{a}{}_{d e}\,\partial^{b}F^{c}{}_{f g h 9}\,\epsilon^{d e f g h}\nonumber\\
 &\quad{}
-45G_{a b c}\,G^{a}{}_{d e}\,\partial_{f}F^{b c}{}_{g h 9}\,\epsilon^{d e f g h}
+36G_{a b c}\,G^{a}{}_{d e}\,\partial_{f}F^{b d}{}_{g h 9}\,\epsilon^{c e f g h}\nonumber\\
 &\quad{}
+36G_{a b c}\,G^{a}{}_{d e}\,\partial_{f}F^{b f}{}_{g h 9}\,\epsilon^{c d e g h}
-2G_{a b c}\,G_{d e f}\,\partial_{g}F^{a b c}{}_{h 9}\,\epsilon^{d e f g h}
+9G_{a b c}\,G_{d e f}\,\partial_{g}F^{a b d}{}_{h 9}\,\epsilon^{c e f g h}\nonumber\\
 &\quad{}
-36G_{a b c}\,G^{a}{}_{d e}\,\partial_{\alpha}F^{\alpha b}{}_{f g 9}\,\epsilon^{c d e f g}\bigr]\,.\label{eq:lc-fields-30}
\end{align}

\noindent Two undifferentiated five-forms can instead couple to $G_3^2$ through $t_{12}$.
\begin{align}
 &\delta\,t_{12}\,F_5^2\,G_3^2 = 73728\,\bigl[
-27F_{\alpha \beta a b 9}\,F^{\alpha \beta a b}{}_{9}\,G_{\gamma \delta c}\,G^{\gamma \delta c}
+18F_{\alpha \beta a b 9}\,F^{\alpha \beta a}{}_{c 9}\,G_{\gamma \delta}{}^{b}\,G^{\gamma \delta c}\nonumber\\
 &\quad{}
+54F_{\alpha \beta a b 9}\,F^{\alpha}{}_{\gamma}{}^{a b}{}_{9}\,G^{\beta}{}_{\delta c}\,G^{\gamma \delta c}
-36F_{\alpha \beta a b 9}\,F^{\alpha}{}_{\gamma}{}^{a}{}_{c 9}\,G^{\beta}{}_{\delta}{}^{b}\,G^{\gamma \delta c}
-4F_{\alpha a b c 9}\,F^{\alpha a b c}{}_{9}\,G_{d e f}\,G^{d e f}\nonumber\\
 &\quad{}
+27F_{\alpha a b c 9}\,F^{\alpha a b}{}_{d 9}\,G^{c}{}_{e f}\,G^{d e f}
-9F_{\alpha a b c 9}\,F^{\alpha a}{}_{d e 9}\,G^{b c}{}_{f}\,G^{d e f}
-2F_{\alpha a b c 9}\,F^{\alpha}{}_{d e f 9}\,G^{a b c}\,G^{d e f}\nonumber\\
 &\quad{}
+9F_{\alpha a b c 9}\,F^{\alpha}{}_{d e f 9}\,G^{a b d}\,G^{c e f}
+3F_{\alpha a b c 9}\,F^{\alpha a b c}{}_{9}\,G_{\beta \gamma d}\,G^{\beta \gamma d}\nonumber\\
 &\quad{}
-18F_{\alpha a b c 9}\,F^{\alpha a b}{}_{d 9}\,G_{\beta \gamma}{}^{c}\,G^{\beta \gamma d}\bigr]\,.\label{eq:lc-fields-31}
\end{align}

\noindent In the quartic $|\mathcal P|^2G_3^2$ term the axio-dilaton pair is neutral, so both units of charge come from the three-forms.
\begin{equation}
\begin{split}
 t_{10,\alpha \alpha}^{z \bar z}\,|\mathcal P|^2G_3^2 = & 24576\,\bigl[
3G_{\alpha \beta a}\,G^{\alpha \beta a}\,\mathcal P_{\gamma}\,\bar{\mathcal P}^{\gamma}
-G_{a b c}\,G^{a b c}\,\mathcal P_{\alpha}\,\bar{\mathcal P}^{\alpha}\\
 &\quad{}
-3\mathrm i\,G_{\alpha \beta a}\,G^{\alpha \beta a}\,\mathcal P_{\gamma}\,\bar{\mathcal P}_{\delta}\,\epsilon^{\gamma \delta}
+\mathrm i\,G_{a b c}\,G^{a b c}\,\mathcal P_{\alpha}\,\bar{\mathcal P}_{\beta}\,\epsilon^{\alpha \beta}\bigr]\,.\label{eq:lc-fields-33}
\end{split}
\end{equation}

\noindent The purely axio-dilaton cubic contains two $\mathcal P$ insertions and a derivative of $\bar{\mathcal P}$.
\begin{equation}
\begin{split}
 t_{8}^{z z \bar z \bar z}\,\mathcal P^2\,(\nabla \bar{\mathcal P}) = &16384\,\bigl[
-\mathcal P_{\alpha}\,\mathcal P^{\alpha}\,\partial_{\beta}\bar{\mathcal P}^{\beta}
+2\mathcal P_{\alpha}\,\mathcal P_{\beta}\,\partial^{\alpha}\bar{\mathcal P}^{\beta}\\
 &\quad{}
+\mathrm i\,\mathcal P_{\alpha}\,\mathcal P^{\alpha}\,\partial_{\beta}\bar{\mathcal P}_{\gamma}\,\epsilon^{\beta \gamma}
-2\mathrm i\,\mathcal P_{\alpha}\,\mathcal P_{\beta}\,\partial^{\alpha}\bar{\mathcal P}_{\gamma}\,\epsilon^{\beta \gamma}\bigr]\,.\label{eq:lc-fields-46}
\end{split}
\end{equation}

\noindent For $\mathcal P G_3(\nabla\bar G_3)$, the first contraction places the torus indices on different types of bilinear.
\begin{equation}
\begin{split}
 &t_{10,\alpha \beta}^{z \bar z}\,\mathcal P\,G_3\,(\nabla \bar G_3) = 24576\,\bigl[
-2G_{\alpha \beta a}\,\mathcal P^{\alpha}\,\partial_{b}\bar G^{\beta a b}
+2G_{\alpha \beta a}\,\mathcal P^{\alpha}\,\partial_{\gamma}\bar G^{\beta \gamma a}\\
 &\quad{}
-4G_{\alpha \beta a}\,\mathcal P_{\gamma}\,\partial^{\alpha}\bar G^{\beta \gamma a} 
-2G_{a b c}\,\mathcal P_{\alpha}\,\partial^{a}\bar G^{\alpha b c}
-\mathrm i\,G_{\alpha \beta a}\,\mathcal P_{\gamma}\,\partial_{b}\bar G^{\gamma a b}\,\epsilon^{\alpha \beta}\\
 &\quad{}
-4\mathrm i\,G_{\alpha \beta a}\,\mathcal P_{\gamma}\,\partial^{\alpha}\bar G^{\beta}{}_{\delta}{}^{a}\,\epsilon^{\gamma \delta} 
+4\mathrm i\,G_{\alpha \beta a}\,\mathcal P_{\gamma}\,\partial^{\alpha}\bar G^{\gamma}{}_{\delta}{}^{a}\,\epsilon^{\beta \delta}
-4\mathrm i\,G_{\alpha \beta a}\,\mathcal P_{\gamma}\,\partial^{\gamma}\bar G^{\alpha}{}_{\delta}{}^{a}\,\epsilon^{\beta \delta}\\
 &\quad{}
+4\mathrm i\,G_{\alpha \beta a}\,\mathcal P_{\gamma}\,\partial_{\delta}\bar G^{\alpha \delta a}\,\epsilon^{\beta \gamma}
+\mathrm i\,G_{\alpha \beta a}\,\mathcal P_{\gamma}\,\partial_{\delta}\bar G^{\gamma \delta a}\,\epsilon^{\alpha \beta}
+2\mathrm i\,G_{\alpha a b}\,\mathcal P_{\beta}\,\partial^{\alpha}\bar G_{\gamma}{}^{a b}\,\epsilon^{\beta \gamma}\\
 &\quad{}
-2\mathrm i\,G_{\alpha a b}\,\mathcal P_{\beta}\,\partial^{\beta}\bar G_{\gamma}{}^{a b}\,\epsilon^{\alpha \gamma} 
+2\mathrm i\,G_{\alpha a b}\,\mathcal P_{\beta}\,\partial_{\gamma}\bar G^{\gamma a b}\,\epsilon^{\alpha \beta}
+4\mathrm i\,G_{\alpha a b}\,\mathcal P_{\beta}\,\partial^{a}\bar G^{\alpha}{}_{\gamma}{}^{b}\,\epsilon^{\beta \gamma}\\
 &\quad{}
-4\mathrm i\,G_{\alpha a b}\,\mathcal P_{\beta}\,\partial^{a}\bar G^{\beta}{}_{\gamma}{}^{b}\,\epsilon^{\alpha \gamma} 
+2\mathrm i\,G_{a b c}\,\mathcal P_{\alpha}\,\partial^{a}\bar G_{\beta}{}^{b c}\,\epsilon^{\alpha \beta}\bigr]\,.\label{eq:lc-fields-48}
\end{split}
\end{equation}

\noindent The second contraction of $\mathcal P G_3(\nabla\bar G_3)$ places both torus indices on $\alpha$ bilinears.
\begin{equation}
\begin{split}
 t_{10,\alpha \alpha}^{z \bar z}\,\mathcal P\,G_3\,(\nabla \bar G_3) = & 24576\,\bigl[
3G_{\alpha \beta a}\,\mathcal P_{\gamma}\,\partial^{\gamma}\bar G^{\alpha \beta a}
-G_{a b c}\,\mathcal P_{\alpha}\,\partial^{\alpha}\bar G^{a b c}\\
 &\quad{}
-3\mathrm i\,G_{\alpha \beta a}\,\mathcal P_{\gamma}\,\partial_{\delta}\bar G^{\alpha \beta a}\,\epsilon^{\gamma \delta}
+\mathrm i\,G_{a b c}\,\mathcal P_{\alpha}\,\partial_{\beta}\bar G^{a b c}\,\epsilon^{\alpha \beta}\bigr]\,.\label{eq:lc-fields-50}
\end{split}
\end{equation}

\noindent In the last charge-two quartic, $G_3\bar G_3$ is neutral and $\mathcal P$ supplies the charge.
\begin{equation}
\begin{split}
 &\delta\,t_{11,\alpha \beta}^{z \bar z}\,\mathcal P|G_3|^2 F_5 = 24576\,\bigl[
-3F_{\alpha a b c 9}\,G^{a}{}_{d e}\,\bar G^{\alpha}{}_{\beta f}\,\mathcal P^{\beta}\,\epsilon^{b c d e f} \\
 &\quad{}
-F_{\alpha a b c 9}\,G_{\beta \gamma d}\,\bar G^{\alpha}{}_{\delta e}\,\mathcal P_{\mu}\,\epsilon^{\beta \gamma}\,\epsilon^{\delta \mu}\,\epsilon^{a b c d e}
-3\mathrm i\,F_{\alpha a b c 9}\,G^{a}{}_{d e}\,\bar G^{\alpha}{}_{\beta f}\,\mathcal P_{\gamma}\,\epsilon^{\beta \gamma}\,\epsilon^{b c d e f} \\
 &\quad{}
+\mathrm i\,F_{\alpha a b c 9}\,G_{\beta \gamma d}\,\bar G^{\alpha}{}_{\delta e}\,\mathcal P^{\delta}\,\epsilon^{\beta \gamma}\,\epsilon^{a b c d e}\bigr]\,.\label{eq:lc-fields-52}
\end{split}
\end{equation}

\subsection{Charge-four sector: \texorpdfstring{$Q_{\mathrm{IIB}}=4$}{Q=4}}

\noindent The charge-four sector of \eqref{eq:GammaQ4} consists of a single $t_{12}$ contraction of four $G_3$ insertions; its complex conjugate has charge $-4$.
\begin{align}
 &t_{12}\,G_3^4 = 221184\,\bigl[
6G_{\alpha \beta a}\,G^{\alpha \beta a}\,G_{b c d}\,G^{b c d}
-36G_{\alpha \beta a}\,G^{\alpha \beta}{}_{b}\,G^{a}{}_{c d}\,G^{b c d}
-18G_{\alpha \beta a}\,G^{\alpha \beta a}\,G_{\gamma b c}\,G^{\gamma b c}\nonumber\\
 &\quad{}
-36G_{\alpha \beta a}\,G^{\alpha \beta}{}_{b}\,G_{\gamma}{}^{a}{}_{c}\,G^{\gamma b c}
+36G_{\alpha \beta a}\,G^{\alpha}{}_{\gamma}{}^{a}\,G^{\beta}{}_{b c}\,G^{\gamma b c}
+72G_{\alpha \beta a}\,G^{\alpha}{}_{\gamma b}\,G^{\beta a}{}_{c}\,G^{\gamma b c}\nonumber\\
 &\quad{}
-36G_{\alpha \beta a}\,G^{\alpha \beta a}\,G_{\gamma \delta b}\,G^{\gamma \delta b}
-9G_{\alpha \beta a}\,G^{\alpha \beta}{}_{b}\,G_{\gamma \delta}{}^{a}\,G^{\gamma \delta b}
+108G_{\alpha \beta a}\,G^{\alpha}{}_{\gamma}{}^{a}\,G^{\beta}{}_{\delta b}\,G^{\gamma \delta b}\nonumber\\
 &\quad{}
-2G_{a b c}\,G^{a b c}\,G_{d e f}\,G^{d e f}
+9G_{a b c}\,G^{a b}{}_{d}\,G^{c}{}_{e f}\,G^{d e f}\bigr]\,.\label{eq:appE-t12G4}
\end{align}

\bibliographystyle{JHEP}
\bibliography{references}

@article{Strassler:1992zr,
    author = "Strassler, Matthew J.",
    title = "{Field theory without Feynman diagrams: One loop effective actions}",
    eprint = "hep-ph/9205205",
    archivePrefix = "arXiv",
    reportNumber = "SLAC-PUB-5757",
    doi = "10.1016/0550-3213(92)90098-V",
    journal = "Nucl. Phys. B",
    volume = "385",
    pages = "145--184",
    year = "1992"
}

@article{Green:2019rhz,
    author = "Green, Michael B. and Wen, Congkao",
    title = "{Modular Forms and $SL(2, {\mathbb Z})$-covariance of type IIB superstring theory}",
    eprint = "1904.13394",
    archivePrefix = "arXiv",
    primaryClass = "hep-th",
    reportNumber = "QMUL-PH-19-07, DAMTP-2019-15",
    doi = "10.1007/JHEP06(2019)087",
    journal = "JHEP",
    volume = "06",
    pages = "087",
    year = "2019"
}

@article{Berkovits:2002uc,
    author = "Berkovits, Nathan",
    title = "{Towards covariant quantization of the supermembrane}",
    eprint = "hep-th/0201151",
    archivePrefix = "arXiv",
    reportNumber = "IFT-P-002-2002",
    doi = "10.1088/1126-6708/2002/09/051",
    journal = "JHEP",
    volume = "09",
    pages = "051",
    year = "2002"
}

@article{Anguelova:2004pg,
    author = "Anguelova, Lilia and Grassi, Pietro Antonio and Vanhove, Pierre",
    title = "{Covariant one-loop amplitudes in D=11}",
    eprint = "hep-th/0408171",
    archivePrefix = "arXiv",
    reportNumber = "MCTP-04-46, YITP-04-41, SACLAY-SPHT-T-04-102, NEIP-04-04",
    doi = "10.1016/j.nuclphysb.2004.09.024",
    journal = "Nucl. Phys. B",
    volume = "702",
    pages = "269--306",
    year = "2004"
}

@article{Dasgupta:2000df,
    author = "Dasgupta, Arundhati and Nicolai, Hermann and Plefka, Jan",
    title = "{Vertex operators for the supermembrane}",
    eprint = "hep-th/0003280",
    archivePrefix = "arXiv",
    reportNumber = "AEI-2000-019",
    doi = "10.1088/1126-6708/2000/05/007",
    journal = "JHEP",
    volume = "05",
    pages = "007",
    year = "2000"
}

@article{Plefka:2000gv,
    author = "Plefka, Jan",
    editor = "Semikhatov, A. and Vasilev, M. and Zaikin, V.",
    title = "{Vertex operators for the supermembrane and background field matrix theory}",
    eprint = "hep-th/0009193",
    archivePrefix = "arXiv",
    reportNumber = "AEI-2000-056",
    doi = "10.1142/S0217751X01003780",
    journal = "Int. J. Mod. Phys. A",
    volume = "16",
    pages = "660--668",
    year = "2001"
}

@article{Bern:1991aq,
    author = "Bern, Zvi and Kosower, David A.",
    title = "{The Computation of Loop Amplitudes in Gauge Theories}",
    reportNumber = "FERMILAB-PUB-91-111-T, PITT-91-05",
    doi = "10.1016/0550-3213(92)90134-W",
    journal = "Nucl. Phys. B",
    volume = "379",
    pages = "451--561",
    year = "1992"
}

@article{Boels:2012zr,
    author = "Boels, Rutger H.",
    title = "{Maximal R-symmetry violating amplitudes in type IIB superstring theory}",
    eprint = "1204.4208",
    archivePrefix = "arXiv",
    primaryClass = "hep-th",
    doi = "10.1103/PhysRevLett.109.081602",
    journal = "Phys. Rev. Lett.",
    volume = "109",
    pages = "081602",
    year = "2012"
}

@article{Boels:2013jua,
    author = "Boels, Rutger H.",
    title = "{On the field theory expansion of superstring five point amplitudes}",
    eprint = "1304.7918",
    archivePrefix = "arXiv",
    primaryClass = "hep-th",
    doi = "10.1016/j.nuclphysb.2013.08.009",
    journal = "Nucl. Phys. B",
    volume = "876",
    pages = "215--233",
    year = "2013"
}

@article{Wang:2015jna,
    author = "Wang, Yifan and Yin, Xi",
    title = "{Constraining Higher Derivative Supergravity with Scattering Amplitudes}",
    eprint = "1502.03810",
    archivePrefix = "arXiv",
    primaryClass = "hep-th",
    reportNumber = "MIT-CTP-4644",
    doi = "10.1103/PhysRevD.92.041701",
    journal = "Phys. Rev. D",
    volume = "92",
    number = "4",
    pages = "041701",
    year = "2015"
}

@article{Bern:1990ux,
    author = "Bern, Zvi and Kosower, David A.",
    title = "{Color Decomposition of One Loop Amplitudes in Gauge Theories}",
    reportNumber = "FERMILAB-PUB-90-115-T, PITT-90-23, LA-UR-91-2548",
    doi = "10.1016/0550-3213(91)90567-H",
    journal = "Nucl. Phys. B",
    volume = "362",
    pages = "389--448",
    year = "1991"
}

@article{Bern:1990cu,
    author = "Bern, Zvi and Kosower, David A.",
    title = "{Efficient Calculation of One Loop QCD Amplitudes}",
    reportNumber = "FERMILAB-PUB-90-225-T, PITT-90-21",
    doi = "10.1103/PhysRevLett.66.1669",
    journal = "Phys. Rev. Lett.",
    volume = "66",
    pages = "1669--1672",
    year = "1991"
}

@article{Schubert:2001he,
    author = "Schubert, Christian",
    title = "{Perturbative quantum field theory in the string inspired formalism}",
    eprint = "hep-th/0101036",
    archivePrefix = "arXiv",
    reportNumber = "LAPTH-761-99",
    doi = "10.1016/S0370-1573(01)00013-8",
    journal = "Phys. Rept.",
    volume = "355",
    pages = "73--234",
    year = "2001"
}

@misc{Compagnin:2026V1,
    author       = {Compagnin, Federico and Schachner, Andreas},
    title        = {{The Complete D3-brane Action at $(\alpha')^2$ Order}},
    howpublished = {\emph{In preparation}}
}

@misc{Compagnin:2027annulus,
    author       = {Compagnin, Federico and Schachner, Andreas},
    title        = {{One-loop corrections to the D3-brane effective action}},
    howpublished = {\emph{In preparation}}
}

@misc{Compagnin:2027V1,
    author       = {Compagnin, Federico and Kim, Manki and Schachner, Andreas and Schreyer, Simon},
    title        = {{The Complete $(\alpha')^2$ Corrections to KPV}},
    howpublished = {\emph{In preparation}}
}

@article{Liu:2013dna,
    author = "Liu, James T. and Minasian, Ruben",
    title = "{Higher-derivative couplings in string theory: dualities and the B-field}",
    eprint = "1304.3137",
    archivePrefix = "arXiv",
    primaryClass = "hep-th",
    doi = "10.1016/j.nuclphysb.2013.06.002",
    journal = "Nucl. Phys. B",
    volume = "874",
    pages = "413--470",
    year = "2013"
}

@article{Herderschee:2026ygp,
    author = "Herderschee, Aidan and Ivo, Victor and Lin, Henry W. and Wang, Yifan",
    title = "{Stringy Corrections from Gravity: Predictions for BFSS and ABJM}",
    eprint = "2611.25022",
    archivePrefix = "arXiv",
    primaryClass = "hep-th",
    month = "11",
    year = "2026"
}

@article{Berkovits:2001rb,
    author = "Berkovits, Nathan",
    title = "{Covariant quantization of the superparticle using pure spinors}",
    eprint = "hep-th/0105050",
    archivePrefix = "arXiv",
    reportNumber = "IFT-P-000-2001",
    doi = "10.1088/1126-6708/2001/09/016",
    journal = "JHEP",
    volume = "09",
    pages = "016",
    year = "2001"
}

@article{Bachas:1999um,
    author = "Bachas, Constantin P. and Bain, Pascal and Green, Michael B.",
    title = "{Curvature terms in D-brane actions and their M theory origin}",
    eprint = "hep-th/9903210",
    archivePrefix = "arXiv",
    reportNumber = "LPTENS-99-07, DAMTP-1999-14",
    doi = "10.1088/1126-6708/1999/05/011",
    journal = "JHEP",
    volume = "05",
    pages = "011",
    year = "1999"
}

@article{Policastro:2006vt,
    author = "Policastro, Giuseppe and Tsimpis, Dimitrios",
    title = "{R**4, purified}",
    eprint = "hep-th/0603165",
    archivePrefix = "arXiv",
    reportNumber = "LMU-ASC-17-06, MPP-2006-30",
    doi = "10.1088/0264-9381/23/14/012",
    journal = "Class. Quant. Grav.",
    volume = "23",
    pages = "4753--4780",
    year = "2006"
}

@article{Policastro:2008hg,
    author = "Policastro, Giuseppe and Tsimpis, Dimitrios",
    title = "{A Note on the quartic effective action of type IIB superstring}",
    eprint = "0812.3138",
    archivePrefix = "arXiv",
    primaryClass = "hep-th",
    reportNumber = "LPTENS-08-69",
    doi = "10.1088/0264-9381/26/12/125001",
    journal = "Class. Quant. Grav.",
    volume = "26",
    pages = "125001",
    year = "2009"
}

@article{Liu:2019ses,
    author = "Liu, James T. and Minasian, Ruben",
    title = "{Higher-derivative couplings in string theory: five-point contact terms}",
    eprint = "1912.10974",
    archivePrefix = "arXiv",
    primaryClass = "hep-th",
    reportNumber = "IPhT-t19/168, LCTP-19-36",
    doi = "10.1016/j.nuclphysb.2021.115386",
    journal = "Nucl. Phys. B",
    volume = "967",
    pages = "115386",
    year = "2021"
}

@article{Green:2008uj,
    author = "Green, Michael B. and Russo, Jorge G. and Vanhove, Pierre",
    title = "{Low energy expansion of the four-particle genus-one amplitude in type II superstring theory}",
    eprint = "0801.0322",
    archivePrefix = "arXiv",
    primaryClass = "hep-th",
    reportNumber = "DAMTP-2007-96, SPHT-T-07-126, UB-ECM-PF-07-29",
    doi = "10.1088/1126-6708/2008/02/020",
    journal = "JHEP",
    volume = "02",
    pages = "020",
    year = "2008"
}

@article{DeGiovanni:1999hr,
    author = "De Giovanni, A. and Santambrogio, A. and Zanon, D.",
    title = "{($\alpha$')$^4$ corrections to the N=2 supersymmetric Born-Infeld action}",
    eprint = "hep-th/9907214",
    archivePrefix = "arXiv",
    reportNumber = "IFUM-644-FT, KUL-TF-99-27",
    doi = "10.1016/S0370-2693(99)01319-2",
    journal = "Phys. Lett. B",
    volume = "472",
    pages = "94--100",
    year = "2000",
    note = "[Erratum: Phys.Lett.B 478, 457--458 (2000)]"
}

@article{Shmakova:1999ai,
    author = "Shmakova, Marina",
    title = "{One loop corrections to the D3-brane action}",
    eprint = "hep-th/9906239",
    archivePrefix = "arXiv",
    reportNumber = "SLAC-PUB-8184, SU-ITP-99-32",
    doi = "10.1103/PhysRevD.62.104009",
    journal = "Phys. Rev. D",
    volume = "62",
    pages = "104009",
    year = "2000"
}

@article{Basu:2008gt,
    author = "Basu, Anirban",
    title = "{Constraining the D3-brane effective action}",
    eprint = "0808.2060",
    archivePrefix = "arXiv",
    primaryClass = "hep-th",
    doi = "10.1088/1126-6708/2008/09/124",
    journal = "JHEP",
    volume = "09",
    pages = "124",
    year = "2008"
}

@article{Green:2000ke,
    author = "Green, Michael B. and Gutperle, Michael",
    title = "{D instanton induced interactions on a D3-brane}",
    eprint = "hep-th/0002011",
    archivePrefix = "arXiv",
    reportNumber = "DAMTP-2000-6, HUTP-00-A001",
    doi = "10.1088/1126-6708/2000/02/014",
    journal = "JHEP",
    volume = "02",
    pages = "014",
    year = "2000"
}

@article{Green:1999pv,
    author = "Green, Michael B. and Vanhove, Pierre",
    title = "{The Low-energy expansion of the one loop type II superstring amplitude}",
    eprint = "hep-th/9910056",
    archivePrefix = "arXiv",
    reportNumber = "DAMTP-1999-124, CERN-TH-99-200, SACLAY-SPH-T-99-071",
    doi = "10.1103/PhysRevD.61.104011",
    journal = "Phys. Rev. D",
    volume = "61",
    pages = "104011",
    year = "2000"
}

@article{Scheinpflug:2026vaw,
    author = "Scheinpflug, Jaroslav and Wang, Yuchen and Yin, Xi",
    title = "{D-instanton Effects on a D3-brane}",
    eprint = "2602.21281",
    archivePrefix = "arXiv",
    primaryClass = "hep-th",
    month = "2",
    year = "2026"
}

@article{Lin:2015ixa,
    author = "Lin, Ying-Hsuan and Shao, Shu-Heng and Wang, Yifan and Yin, Xi",
    title = "{Higher derivative couplings in theories with sixteen supersymmetries}",
    eprint = "1503.02077",
    archivePrefix = "arXiv",
    primaryClass = "hep-th",
    reportNumber = "MIT-CTP-4648",
    doi = "10.1103/PhysRevD.92.125017",
    journal = "Phys. Rev. D",
    volume = "92",
    number = "12",
    pages = "125017",
    year = "2015"
}

@article{Green:1997me,
    author = "Green, Michael B. and Gutperle, Michael and Kwon, Hwang-hyun",
    title = "{Sixteen fermion and related terms in M theory on T**2}",
    eprint = "hep-th/9710151",
    archivePrefix = "arXiv",
    reportNumber = "DAMTP-97-109, PUPT-1733",
    doi = "10.1016/S0370-2693(97)01551-7",
    journal = "Phys. Lett. B",
    volume = "421",
    pages = "149--161",
    year = "1998"
}

@article{Green:1997tv,
    author = "Green, Michael B. and Gutperle, Michael",
    title = "{Effects of D instantons}",
    eprint = "hep-th/9701093",
    archivePrefix = "arXiv",
    reportNumber = "DAMTP-96-104",
    doi = "10.1016/S0550-3213(97)00269-1",
    journal = "Nucl. Phys. B",
    volume = "498",
    pages = "195--227",
    year = "1997"
}

@article{Green:1997as,
    author = "Green, Michael B. and Gutperle, Michael and Vanhove, Pierre",
    title = "{One loop in eleven dimensions}",
    eprint = "hep-th/9706175",
    archivePrefix = "arXiv",
    reportNumber = "DAMTP-97-58, CPTH-S-528-0697",
    doi = "10.1016/S0370-2693(97)00931-3",
    journal = "Phys. Lett. B",
    volume = "409",
    pages = "177--184",
    year = "1997"
}

@article{Green:1999by,
    author = "Green, Michael B. and Gutperle, Michael and Kwon, Hwang H.",
    title = "{Light cone quantum mechanics of the eleven-dimensional superparticle}",
    eprint = "hep-th/9907155",
    archivePrefix = "arXiv",
    reportNumber = "DAMTP-1999-92, PUPT-1880",
    doi = "10.1088/1126-6708/1999/08/012",
    journal = "JHEP",
    volume = "08",
    pages = "012",
    year = "1999"
}

@article{Brink:1981nb,
    author = "Brink, L. and Schwarz, J. H.",
    title = "{Quantum Superspace}",
    doi = "10.1016/0370-2693(81)90093-9",
    journal = "Phys. Lett. B",
    volume = "100",
    pages = "310--312",
    year = "1981"
}

@article{Green:1998by,
    author = "Green, Michael B. and Sethi, Savdeep",
    title = "{Supersymmetry constraints on type IIB supergravity}",
    eprint = "hep-th/9808061",
    archivePrefix = "arXiv",
    reportNumber = "DAMTP-98-96, IASSNS-HEP-98-70",
    doi = "10.1103/PhysRevD.59.046006",
    journal = "Phys. Rev. D",
    volume = "59",
    pages = "046006",
    year = "1999"
}

@article{Brink:1981rt,
    author = "Brink, Lars and Green, Michael B.",
    title = "{Point - Like Particles and Off-shell Supersymmetry Algebras}",
    reportNumber = "CERN-TH-3135",
    doi = "10.1016/0370-2693(81)90649-3",
    journal = "Phys. Lett. B",
    volume = "106",
    pages = "393--398",
    year = "1981"
}

@article{Garousi:1998fg,
    author = "Garousi, Mohammad R. and Myers, Robert C.",
    title = "{World volume interactions on D-branes}",
    eprint = "hep-th/9809100",
    archivePrefix = "arXiv",
    reportNumber = "UCSB-NSF-ITP-98-084, MCGILL-98-21, IPM-P-98-12",
    doi = "10.1016/S0550-3213(98)00792-5",
    journal = "Nucl. Phys. B",
    volume = "542",
    pages = "73--88",
    year = "1999"
}

@inproceedings{Bern:1992ad,
    author = "Bern, Zvi",
    title = "{String based perturbative methods for gauge theories}",
    booktitle = "{Theoretical Advanced Study Institute (TASI 92): From Black Holes and Strings to Particles}",
    eprint = "hep-ph/9304249",
    archivePrefix = "arXiv",
    reportNumber = "UCLA-93-TEP-5",
    pages = "0471--536",
    month = "6",
    year = "1992"
}

@article{Garousi:1996ad,
    author = "Garousi, Mohammad R. and Myers, Robert C.",
    title = "{Superstring scattering from D-branes}",
    eprint = "hep-th/9603194",
    archivePrefix = "arXiv",
    reportNumber = "MCGILL-96-08",
    doi = "10.1016/0550-3213(96)00316-1",
    journal = "Nucl. Phys. B",
    volume = "475",
    pages = "193--224",
    year = "1996"
}

@article{Garousi:2009dj,
    author = "Garousi, Mohammad R.",
    title = "{T-duality of Curvature terms in D-brane actions}",
    eprint = "0911.0255",
    archivePrefix = "arXiv",
    primaryClass = "hep-th",
    doi = "10.1007/JHEP02(2010)002",
    journal = "JHEP",
    volume = "02",
    pages = "002",
    year = "2010"
}

@book{Green:2012oqa,
    author = "Green, Michael B. and Schwarz, John H. and Witten, Edward",
    title = "{Superstring Theory Vol. 1}: {25th Anniversary Edition}",
    doi = "10.1017/CBO9781139248563",
    isbn = "978-1-139-53477-2, 978-1-107-02911-8",
    publisher = "Cambridge University Press",
    series = "Cambridge Monographs on Mathematical Physics",
    month = "11",
    year = "2012"
}

@article{Liu:2022bfg,
    author = "Liu, James T. and Minasian, Ruben and Savelli, Raffaele and Schachner, Andreas",
    title = "{Type IIB at eight derivatives: insights from Superstrings, Superfields and Superparticles}",
    eprint = "2205.11530",
    archivePrefix = "arXiv",
    primaryClass = "hep-th",
    doi = "10.1007/JHEP08(2022)267",
    journal = "JHEP",
    volume = "08",
    pages = "267",
    year = "2022"
}

@book {MR791406,
    AUTHOR = {Terras, Audrey},
     TITLE = {Harmonic analysis on symmetric spaces and applications. {I}},
 PUBLISHER = {Springer-Verlag, New York},
      YEAR = {1985},
     PAGES = {xiv+341},
      ISBN = {0-387-96159-3},
   MRCLASS = {22E30 (11F72 43-02 43A85)},
  MRNUMBER = {791406},
MRREVIEWER = {Stephen\ Gelbart},
       DOI = {10.1007/978-1-4612-5128-6},
       URL = {https://doi.org/10.1007/978-1-4612-5128-6},
}

@article{Dixon:1990pc,
    author = "Dixon, Lance J. and Kaplunovsky, Vadim and Louis, Jan",
    title = "{Moduli dependence of string loop corrections to gauge coupling constants}",
    reportNumber = "SLAC-PUB-5138, UTTG-36-89",
    doi = "10.1016/0550-3213(91)90490-O",
    journal = "Nucl. Phys. B",
    volume = "355",
    pages = "649--688",
    year = "1991"
}

@article{Hashimoto:1996kf,
    author = "Hashimoto, A. and Klebanov, Igor R.",
    title = "{Decay of excited D-branes}",
    eprint = "hep-th/9604065",
    archivePrefix = "arXiv",
    reportNumber = "PUPT-1612",
    doi = "10.1016/0370-2693(96)00621-1",
    journal = "Phys. Lett. B",
    volume = "381",
    pages = "437--445",
    year = "1996"
}

@article{Bischof:2020tnf,
    author = "Bischof, Andreas and Haack, Michael",
    title = "{Closed string disk amplitudes in the pure spinor formalism}",
    eprint = "2011.10392",
    archivePrefix = "arXiv",
    primaryClass = "hep-th",
    reportNumber = "LMU-ASC 45/20",
    doi = "10.1007/JHEP02(2021)206",
    journal = "JHEP",
    volume = "02",
    pages = "206",
    year = "2021"
}

@article{Bischof:2023uor,
    author = "Bischof, Andreas and Haack, Michael and Stieberger, Stephan",
    title = "{Scattering three closed strings off a Dp-brane in pure spinor formalism}",
    eprint = "2308.04175",
    archivePrefix = "arXiv",
    primaryClass = "hep-th",
    reportNumber = "MPP-2023-79, LMU-ASC 28/23",
    doi = "10.1007/JHEP10(2023)184",
    journal = "JHEP",
    volume = "10",
    pages = "184",
    year = "2023"
}

@article{Hashimoto:1996bf,
    author = "Hashimoto, Akikazu and Klebanov, Igor R.",
    editor = "Dijkgraaf, R. and Klebanov, Igor R. and Narain, K. S. and Randjbar-Daemi, S.",
    title = "{Scattering of strings from D-branes}",
    eprint = "hep-th/9611214",
    archivePrefix = "arXiv",
    reportNumber = "PUPT-1669",
    doi = "10.1016/S0920-5632(97)00074-1",
    journal = "Nucl. Phys. B Proc. Suppl.",
    volume = "55",
    pages = "118--133",
    year = "1997"
}

@misc{osullivan2018formulasnonholomorphiceisensteinseries,
      title={Formulas for non-holomorphic Eisenstein series and for the Riemann zeta function at odd integers}, 
      author={Cormac O'Sullivan},
      year={2018},
      eprint={1803.08210},
      archivePrefix={arXiv},
      primaryClass={math.NT},
      url={https://arxiv.org/abs/1803.08210}, 
}

@article{Green:2005qr,
    author = "Green, Michael B. and Peeters, Kasper and Stahn, Christian",
    title = "{Superfield integrals in high dimensions}",
    eprint = "hep-th/0506161",
    archivePrefix = "arXiv",
    reportNumber = "AEI-2005-113, DAMTP-2005-54",
    doi = "10.1088/1126-6708/2005/08/093",
    journal = "JHEP",
    volume = "08",
    pages = "093",
    year = "2005"
}

@article{Peeters:2005tb,
    author = "Peeters, Kasper and Plefka, Jan and Stern, Steffen",
    title = "{Higher-derivative gauge field terms in the M-theory action}",
    eprint = "hep-th/0507178",
    archivePrefix = "arXiv",
    reportNumber = "AEI-2005-126",
    doi = "10.1088/1126-6708/2005/08/095",
    journal = "JHEP",
    volume = "08",
    pages = "095",
    year = "2005"
}

@article{Howe:1983sra,
    author = "Howe, Paul S. and West, Peter C.",
    title = "{The Complete N=2, D=10 Supergravity}",
    reportNumber = "Print-83-0565 (KING'S COLL)",
    doi = "10.1016/0550-3213(84)90472-3",
    journal = "Nucl. Phys. B",
    volume = "238",
    pages = "181--220",
    year = "1984"
}

@book{iwaniec2002spectral,
  title={Spectral Methods of Automorphic Forms},
  author={Iwaniec, H.},
  isbn={9780821831601},
  lccn={2002027749},
  series={Graduate studies in mathematics},
  url={https://books.google.com/books?id=0yAeo4gSWfsC},
  year={2002},
  publisher={American Mathematical Society}
}

@article{Green:1999pu,
    author = "Green, Michael B. and Kwon, Hwang-h. and Vanhove, Pierre",
    title = "{Two loops in eleven-dimensions}",
    eprint = "hep-th/9910055",
    archivePrefix = "arXiv",
    reportNumber = "DAMTP-1999-120, CERN-TH-99-283, SACLAY-SPH-T-99-100",
    doi = "10.1103/PhysRevD.61.104010",
    journal = "Phys. Rev. D",
    volume = "61",
    pages = "104010",
    year = "2000"
}

@article{Green:2020eyj,
    author = "Green, Michael B. and Wen, Congkao",
    title = "{Maximal U(1)$_{Y}$-violating n-point correlators in $ \mathcal{N} $ = 4 super-Yang-Mills theory}",
    eprint = "2009.01211",
    archivePrefix = "arXiv",
    primaryClass = "hep-th",
    reportNumber = "QMUL-PH-20-23",
    doi = "10.1007/JHEP02(2021)042",
    journal = "JHEP",
    volume = "02",
    pages = "042",
    year = "2021"
}

@article{Dorigoni:2021rdo,
    author = "Dorigoni, Daniele and Green, Michael B. and Wen, Congkao",
    title = "{Exact expressions for $n$-point maximal $U(1)_Y$-violating integrated correlators in $SU(N)$ $\mathcal{N}=4$ SYM}",
    eprint = "2109.08086",
    archivePrefix = "arXiv",
    primaryClass = "hep-th",
    reportNumber = "QMUL-PH-21-39, DCPT-21/17",
    doi = "10.1007/JHEP11(2021)132",
    journal = "JHEP",
    volume = "11",
    pages = "132",
    year = "2021"
}

@article{Dorigoni:2025beu,
    author = "Dorigoni, Daniele and Green, Michael B. and Wen, Congkao",
    title = "{Modular Features of Superstring Scattering Amplitudes: Generalised Eisenstein Series and Theta Lifts}",
    eprint = "2501.03996",
    archivePrefix = "arXiv",
    primaryClass = "hep-th",
    reportNumber = "QMUL-PH-25-01",
    doi = "10.1007/s00023-025-01607-6",
    journal = "Annales Henri Poincare",
    volume = "27",
    number = "7",
    pages = "2525--2587",
    year = "2026"
}

@article{Kachru:2002gs,
    author = "Kachru, Shamit and Pearson, John and Verlinde, Herman L.",
    title = "{Brane / flux annihilation and the string dual of a nonsupersymmetric field theory}",
    eprint = "hep-th/0112197",
    archivePrefix = "arXiv",
    reportNumber = "SLAC-PUB-9083, SU-ITP-01-50, PUPT-2019",
    doi = "10.1088/1126-6708/2002/06/021",
    journal = "JHEP",
    volume = "06",
    pages = "021",
    year = "2002"
}

@article{Hebecker:2022zme,
    author = "Hebecker, Arthur and Schreyer, Simon and Venken, Victoria",
    title = "{Curvature corrections to KPV: do we need deep throats?}",
    eprint = "2208.02826",
    archivePrefix = "arXiv",
    primaryClass = "hep-th",
    doi = "10.1007/JHEP10(2022)166",
    journal = "JHEP",
    volume = "10",
    pages = "166",
    year = "2022"
}

@article{Schreyer:2022len,
    author = "Schreyer, Simon and Venken, Victoria",
    title = "{{\ensuremath{\alpha}}' corrections to KPV: an uplifting story}",
    eprint = "2212.07437",
    archivePrefix = "arXiv",
    primaryClass = "hep-th",
    doi = "10.1007/JHEP07(2023)235",
    journal = "JHEP",
    volume = "07",
    pages = "235",
    year = "2023"
}

@article{Schreyer:2024pml,
    author = "Schreyer, Simon",
    title = "{Higher order corrections to KPV: The nonabelian brane stack perspective}",
    eprint = "2402.13311",
    archivePrefix = "arXiv",
    primaryClass = "hep-th",
    doi = "10.1007/JHEP07(2024)075",
    journal = "JHEP",
    volume = "07",
    pages = "075",
    year = "2024"
}

@article{Demirtas:2020ffz,
    author = "Demirtas, Mehmet and Kim, Manki and McAllister, Liam and Moritz, Jakob",
    title = "{Conifold Vacua with Small Flux Superpotential}",
    eprint = "2009.03312",
    archivePrefix = "arXiv",
    primaryClass = "hep-th",
    doi = "10.1002/prop.202000085",
    journal = "Fortsch. Phys.",
    volume = "68",
    pages = "2000085",
    year = "2020"
}

@article{McAllister:2024lnt,
    author = "McAllister, Liam and Moritz, Jakob and Nally, Richard and Schachner, Andreas",
    title = "{Candidate de Sitter vacua}",
    eprint = "2406.13751",
    archivePrefix = "arXiv",
    primaryClass = "hep-th",
    reportNumber = "CERN-TH-2024-090",
    doi = "10.1103/PhysRevD.111.086015",
    journal = "Phys. Rev. D",
    volume = "111",
    number = "8",
    pages = "086015",
    year = "2025"
}

@article{Compagnin:2026pwm,
    author = "Compagnin, Federico and MacFadden, Nate and McAllister, Liam and Moritz, Jakob and Nally, Richard and Schachner, Andreas",
    title = "{A Landscape from a Polytope: One Million Candidate de Sitter Vacua}",
    eprint = "2612.06295",
    archivePrefix = "arXiv",
    primaryClass = "hep-th",
    reportNumber = "MIT-CTP/6157",
    month = "12",
    year = "2026"
}

@article{Liu:2025uqu,
    author = "Liu, James T. and Minasian, Ruben and Savelli, Raffaele and Schachner, Andreas",
    title = "{Type IIB at eight derivatives: five-point axio-dilaton couplings}",
    eprint = "2507.07934",
    archivePrefix = "arXiv",
    primaryClass = "hep-th",
    reportNumber = "LITP-25-10, LMU-ASC 19/25",
    doi = "10.1007/JHEP09(2025)158",
    journal = "JHEP",
    volume = "09",
    pages = "158",
    year = "2025"
}

@article{Klebanov:1995ni,
    author = "Klebanov, Igor R. and Thorlacius, Larus",
    title = "{The Size of p-branes}",
    eprint = "hep-th/9510200",
    archivePrefix = "arXiv",
    reportNumber = "PUPT-1574",
    doi = "10.1016/0370-2693(95)01576-0",
    journal = "Phys. Lett. B",
    volume = "371",
    pages = "51--56",
    year = "1996"
}

@article{Gubser:1996wt,
    author = "Gubser, Steven S. and Hashimoto, A. and Klebanov, Igor R. and Maldacena, Juan Martin",
    title = "{Gravitational lensing by p-branes}",
    eprint = "hep-th/9601057",
    archivePrefix = "arXiv",
    reportNumber = "PUPT-1586",
    doi = "10.1016/0550-3213(96)00182-4",
    journal = "Nucl. Phys. B",
    volume = "472",
    pages = "231--248",
    year = "1996"
}

@article{Sen:2020cef,
    author = "Sen, Ashoke",
    title = "{D-instanton Perturbation Theory}",
    eprint = "2002.04043",
    archivePrefix = "arXiv",
    primaryClass = "hep-th",
    doi = "10.1007/JHEP08(2020)075",
    journal = "JHEP",
    volume = "08",
    pages = "075",
    year = "2020"
}

@article{Sen:2021tpp,
    author = "Sen, Ashoke",
    title = "{Normalization of type IIB D-instanton amplitudes}",
    eprint = "2104.11109",
    archivePrefix = "arXiv",
    primaryClass = "hep-th",
    doi = "10.1007/JHEP12(2021)146",
    journal = "JHEP",
    volume = "12",
    pages = "146",
    year = "2021"
}

@article{Sen:2021jbr,
    author = "Sen, Ashoke",
    title = "{Multi-instanton amplitudes in type IIB string theory}",
    eprint = "2104.15110",
    archivePrefix = "arXiv",
    primaryClass = "hep-th",
    doi = "10.1007/JHEP12(2021)065",
    journal = "JHEP",
    volume = "12",
    pages = "065",
    year = "2021"
}

@article{Berman:1998va,
    author = "Berman, David",
    title = "{M5 on a torus and the three-brane}",
    eprint = "hep-th/9804115",
    archivePrefix = "arXiv",
    reportNumber = "DTP-98-23",
    doi = "10.1016/S0550-3213(98)80009-6",
    journal = "Nucl. Phys. B",
    volume = "533",
    pages = "317--332",
    year = "1998"
}

@article{Green:1997tn,
    author = "Green, Michael B. and Gutperle, Michael",
    title = "{D Particle bound states and the D instanton measure}",
    eprint = "hep-th/9711107",
    archivePrefix = "arXiv",
    reportNumber = "DAMTP-97-121, PUPT-1745",
    doi = "10.1088/1126-6708/1998/01/005",
    journal = "JHEP",
    volume = "01",
    pages = "005",
    year = "1998"
}

@article{Aganagic:1997zq,
    author = "Aganagic, Mina and Park, Jaemo and Popescu, Costin and Schwarz, John H.",
    title = "{World volume action of the M theory five-brane}",
    eprint = "hep-th/9701166",
    archivePrefix = "arXiv",
    reportNumber = "CALT-68-2093",
    doi = "10.1016/S0550-3213(97)00227-7",
    journal = "Nucl. Phys. B",
    volume = "496",
    pages = "191--214",
    year = "1997"
}

@article{Green:2013bza,
    author = "Green, Michael B. and Mafra, Carlos R. and Schlotterer, Oliver",
    title = "{Multiparticle one-loop amplitudes and S-duality in closed superstring theory}",
    eprint = "1307.3534",
    archivePrefix = "arXiv",
    primaryClass = "hep-th",
    reportNumber = "AEI-2013-219, DAMTP-2013-33",
    doi = "10.1007/JHEP10(2013)188",
    journal = "JHEP",
    volume = "10",
    pages = "188",
    year = "2013"
}

@article{Green:2003an,
    author = "Green, Michael B. and Stahn, Christian",
    title = "{D3-branes on the Coulomb branch and instantons}",
    eprint = "hep-th/0308061",
    archivePrefix = "arXiv",
    reportNumber = "DAMTP-2003-57",
    doi = "10.1088/1126-6708/2003/09/052",
    journal = "JHEP",
    volume = "09",
    pages = "052",
    year = "2003"
}

@article{Herderschee:2026completion,
    author = "Herderschee, Aidan and Ivo, Victor and Lin, Henry W. and Wang, Yifan",
    title = "{Completing the Leading Stringy Corrections to Type II Supergravity}",
    eprint = "2612.25096",
    archivePrefix = "arXiv",
    primaryClass = "hep-th",
    reportNumber = "PUPT-2669, MIT-CTP/6187",
    month = "12",
    year = "2026"
}

@article{Becker:2010ij,
    author = "Becker, Katrin and Guo, Guangyu and Robbins, Daniel",
    title = "{Higher Derivative Brane Couplings from T-Duality}",
    eprint = "1007.0441",
    archivePrefix = "arXiv",
    primaryClass = "hep-th",
    reportNumber = "MIFP-10-29",
    doi = "10.1007/JHEP09(2010)029",
    journal = "JHEP",
    volume = "09",
    pages = "029",
    year = "2010"
}

@article{BabaeiVelni:2016lpf,
    author = "Babaei Velni, Komeil",
    title = "{$T$-dual Ramond-Ramond couplings on D-branes from $S$-matrix elements}",
    eprint = "1603.00678",
    archivePrefix = "arXiv",
    primaryClass = "hep-th",
    doi = "10.1103/PhysRevD.93.066009",
    journal = "Phys. Rev. D",
    volume = "93",
    pages = "066009",
    year = "2016"
}

@article{Russo:1997mk,
    author = "Russo, J. G. and Tseytlin, Arkady A.",
    title = "{One-loop four-graviton amplitude in eleven-dimensional supergravity}",
    eprint = "hep-th/9707134",
    archivePrefix = "arXiv",
    reportNumber = "IMPERIAL-TP-96-97-53",
    doi = "10.1016/S0550-3213(97)00631-7",
    journal = "Nucl. Phys. B",
    volume = "508",
    pages = "245--259",
    year = "1997"
}

@article{Schwinger:1951nm,
    author = "Schwinger, Julian S.",
    title = "{On Gauge Invariance and Vacuum Polarization}",
    doi = "10.1103/PhysRev.82.664",
    journal = "Phys. Rev.",
    volume = "82",
    pages = "664--679",
    year = "1951"
}

@article{Green:1997di,
    author = "Green, Michael B. and Vanhove, Pierre",
    title = "{D-instantons, strings and M-theory}",
    eprint = "hep-th/9704145",
    archivePrefix = "arXiv",
    reportNumber = "DAMTP-97-31, CPTH-S501-0497",
    doi = "10.1016/S0370-2693(97)00785-5",
    journal = "Phys. Lett. B",
    volume = "408",
    pages = "122--134",
    year = "1997"
}

@article{Garousi:2010ki,
    author = "Garousi, Mohammad R.",
    title = "{Ramond-Ramond field strength couplings on D-branes}",
    eprint = "1002.0903",
    archivePrefix = "arXiv",
    primaryClass = "hep-th",
    doi = "10.1007/JHEP03(2010)126",
    journal = "JHEP",
    volume = "03",
    pages = "126",
    year = "2010"
}

@article{Garousi:2011fc,
    author = "Garousi, Mohammad R.",
    title = "{S-duality of D-brane action at order $O(\alpha'^2)$}",
    eprint = "1103.3121",
    archivePrefix = "arXiv",
    primaryClass = "hep-th",
    doi = "10.1016/j.physletb.2011.06.004",
    journal = "Phys. Lett. B",
    volume = "701",
    pages = "465--470",
    year = "2011"
}

@article{Paulos:2008tn,
    author = "Paulos, Miguel F.",
    title = "{Higher derivative terms including the Ramond-Ramond five-form}",
    eprint = "0804.0763",
    archivePrefix = "arXiv",
    primaryClass = "hep-th",
    doi = "10.1088/1126-6708/2008/10/047",
    journal = "JHEP",
    volume = "10",
    pages = "047",
    year = "2008"
}

\end{document}